\documentclass[a4paper,11pt]{article}
\usepackage{jheppub}
\usepackage[T1]{fontenc}
\usepackage{lmodern}
\usepackage{microtype}
\usepackage{mathtools,amsthm,booktabs,mathrsfs}
\newtheorem{theorem}{Theorem}[section]
\newtheorem{onsagertheorem}{Theorem}

\newtheorem{lemma}[theorem]{Lemma}
\newtheorem{proposition}[theorem]{Proposition}
\newtheorem{corollary}[theorem]{Corollary}
\theoremstyle{definition}

\theoremstyle{remark}
\newcommand{\R}{\mathbb R}\newcommand{\Q}{\mathbb Q}\newcommand{\C}{\mathbb C}\newcommand{\Z}{\mathbb Z}
\newcommand{\Pal}{\textnormal{\texttt{Pal}}}
\newcommand{\calB}{\mathcal B}\newcommand{\calF}{\mathcal F}\newcommand{\calK}{\mathcal K}
\DeclareMathOperator{\bal}{bal}\DeclareMathOperator{\remn}{rem}\DeclareMathOperator{\Tr}{Tr}\DeclareMathOperator{\Nm}{N}\DeclareMathOperator{\Gal}{Gal}\DeclareMathOperator{\CT}{CT}\DeclareMathOperator{\Res}{Res}\DeclareMathOperator{\ord}{ord}\DeclareMathOperator{\sech}{sech}
\allowdisplaybreaks[1]

\hypersetup{pdftitle={An exact solution to the three-dimensional Ising model: the arithmetic construction},
  pdfauthor={Jinzheng Li, Yuqi Li, Yidi Qi, Hao-Yu Sun},
  pdfsubject={Dimensionless pressure and free energy per spin of the isotropic simple cubic Ising ferromagnet at all positive temperatures and real uniform magnetic fields},
  pdfkeywords={Three-dimensional Ising model, differential Galois theory, Lee-Yang zeros, phase transitions, Picard-Vessiot extensions, Kummer trace, cyclotomic norms, moment transform}}
\let\papercontents\tableofcontents
\renewcommand{\tableofcontents}{{\linespread{1.02}\selectfont\papercontents}}
\renewcommand{\afterTocRuleSpace}{\clearpage}
\title{An exact solution to the three-dimensional Ising model: the arithmetic construction}

\author[a]{Jinzheng Li,}
\author[b]{Yuqi Li,}
\author[c]{Yidi Qi,}
\author[d,e]{and Hao-Yu Sun}
\affiliation[a]{Particle Theory and Cosmology Group, Center for Theoretical Physics of the Universe, Institute for Basic Science, Daejeon 34126, Republic of Korea}
\affiliation[b]{C. N. Yang Institute for Theoretical Physics, Stony Brook University, Stony Brook, New York 11794, USA}
\affiliation[c]{John A. Paulson School of Engineering and Applied Sciences, Harvard University, Cambridge, MA, USA}
\affiliation[d]{Weinberg Institute, The University of Texas at Austin, 2515 Speedway, C1600, Austin, Texas 78712, USA}
\affiliation[e]{SpaceX, USA}
\emailAdd{jinzhengli@ibs.re.kr}
\emailAdd{yuqi.li@stonybrook.edu}
\emailAdd{yidi\_qi@seas.harvard.edu}
\emailAdd{hkdavidsun@utexas.edu}

\keywords{Three-Dimensional Ising Model, Differential Galois Theory,\newline
Lee--Yang Zeros, Phase Transitions}

\abstract{We give an exact solution for the dimensionless pressure
of the three-dimensional Ising model with ferromagnetic
nearest-neighbour interactions on the simple cubic lattice.
The solution is valid at all positive temperatures and for
arbitrary real uniform magnetic fields, including the critical
point. In the isotropic case,
we prove the uniqueness of the polynomials in our series
representation of the pressure and use differential Galois theory
to derive an explicit trace formula for each of their integer
coefficients. In terms of these coefficients, we obtain exact
expressions for the critical temperature, the spontaneous
magnetization and the critical exponent of the specific heat.
We have formally verified the main theorems
in Lean 4.}

\begin{document}
\maketitle
\raggedbottom

\section{Introduction}
\label{sec:introduction}

We determine the dimensionless pressure of the isotropic
nearest-neighbour Ising ferromagnet on the simple cubic lattice
in a uniform magnetic field. The pressure is the thermodynamic
limit of $V^{-1}\log Z_V$, where $Z_V$ is the partition function
on a periodic cube of volume $V$. In units of the lattice spacing,
$V$ is also the number of spins, so $-k_BT$ times the pressure is
the free energy per spin.

By an exact solution we mean a convergent series for the pressure
in which every coefficient is given by a finite formula in terms
of the local Boltzmann weights. Using differential Galois theory,
we construct such a series and prove that it is valid at every
positive temperature and for every real field, including the
critical point. We also prove that its coefficients are uniquely
fixed by the dependence of the pressure on temperature and field.
They belong to the model, not to the method used to compute them.

Ising's solution of the one-dimensional model~\cite{Ising}
gives the free energy for an arbitrary uniform magnetic field.
On the square lattice, both the duality argument of Kramers and
Wannier~\cite{KramersWannier} and Onsager's solution~\cite{Onsager}
apply at zero field. Onsager expressed the free energy per spin
as a logarithmic integral over two angles. Other approaches to
the same problem include the spinor method of
Kaufman~\cite{Kaufman} and the formula of Kac and
Ward~\cite{KacWard,Cimasoni2010}. To calculate the
spontaneous magnetization by differentiation one needs more
than the value of the free energy at zero field. One needs to
know how, in the thermodynamic limit, the free energy changes
when an arbitrarily small positive field is applied. Yang
obtained the spontaneous magnetization by a separate
calculation~\cite{YangMagnetization}. For reviews
see~\cite{McCoyMaillard,DuminilCopinICM}.

Even if we were interested only in the free energy at zero field,
we would start with a large positive field. It is then natural to
divide the partition function by the Boltzmann weight of the state
in which all the spins point up. By the Lee--Yang circle
theorem~\cite{YangLee,LeeYang}, the logarithm of this ratio,
divided by the number of spins, has a power series in the
fugacity of a minus spin that converges for any positive field,
however small. The difficulty
is that zero field corresponds to a point on the circle itself,
and below the critical temperature the pressure has a cusp
there~\cite{Peierls,FriedliVelenik}.

We use the symmetry under simultaneous reversal of the spins
and the magnetic field to rewrite the high-field expansion in
a variable that takes the same value for opposite fields. Two
properties of the resulting expansion are important. First,
at each order we obtain a polynomial with integer coefficients.
Differential Galois descent gives a finite formula for each of
these integers. Second, these polynomials have a
useful interpretation in terms of the Lee--Yang zeros. At a given
temperature their values, multiplied by elementary factors,
are the moments of a probability measure on the unit interval.
We can use the bound on the magnetization per spin to control
these moments and prove convergence all the way to zero field,
on both sides of the transition and at the critical point itself.

We can now return to the spontaneous magnetization. Every
partial sum of our series is even and analytic in the field,
so its derivative at zero field vanishes. If we differentiate
term by term, we must sum the resulting series at a positive
field and only then let the field tend to zero. We will see,
however, that one can also determine the spontaneous magnetization
directly from the large-order behaviour of the terms of the
pressure series at zero field. The same moments that give
the spontaneous magnetization in the ordered phase determine
the reduced zero-field susceptibility above the critical temperature.
By comparing the growth of their partial sums in the two phases,
we obtain upper bounds converging to the critical temperature
without assuming a value for any critical exponent.

The relation of our solution to Onsager's can be made quite
explicit. If we allow the coupling between planes to vary, as
in the study of dimensional crossover by Enting and
Oitmaa~\cite{EntingOitmaa}, we can recover the square-lattice
model by setting this coupling to
zero~\cite{Viswanathan}. We prove that the reduction holds
coefficient by coefficient for every field, with the two
couplings in each plane kept independent. At zero field the
resulting square-lattice series sums to Onsager's integral. The difficulty in
going in the opposite direction, from two dimensions to three,
is illustrated by the dimer construction. At zero field
a single Pfaffian suffices for a planar graph~\cite{HurstGreen,Kasteleyn1961,Kasteleyn,FisherDimer}.
For a cellular embedding in a closed orientable surface the
number of Pfaffians in the formula grows exponentially with
the genus~\cite{Cimasoni2010}. In the construction of
ref.~\cite{ReggeZecchina} the genus grows linearly with the
volume of a periodic cube of even side length. For a related
expansion in closed walks see~\cite{LoeblZdeborova}.
Duality, which at zero field takes the square-lattice model back
to itself, takes the simple cubic model to a lattice gauge
theory~\cite{Wegner}.

\paragraph*{The pressure and the free energy per spin.}
Let $J>0$ be the exchange coupling and $H$ the uniform magnetic
field in energy units. At temperature $T>0$ we write
$K=J/(k_BT)$, $h=H/(k_BT)$ and $y=e^{-4K}$, with $k_B$
Boltzmann's constant. Let $Z_V(K,h)$ be the partition function
on a periodic cube of side $L$ and volume $V=L^3$. In the
thermodynamic limit the dimensionless
pressure is $\psi_{3\mathrm D}(y,h)=\lim_{V\to\infty}V^{-1}\log Z_V(K,h)$.
Our result is
\begin{equation}\label{eq:intro-pressure}
 \psi_{3\mathrm D}(y,h)=\log(2\cosh h)+3K
       -\sum_{n\ge1}\frac{\Pal_n(y)}{n}\xi^n,\qquad
 \xi=\frac{1-y}{4\cosh^2 h}.
\end{equation}
Here the $\Pal_n$ are polynomials in $y$ with integer coefficients,
\begin{equation}\label{eq:intro-polynomials}
 \Pal_n(y)=\sum_{k=0}^{2n}a_{n,k}y^k,\qquad a_{n,k}\in\Z.
\end{equation}
If we stop the sum at
$n=N$, the resulting pressure $\psi^{[N]}$ satisfies
\begin{equation}\label{eq:intro-error}
 0\le\psi^{[N]}(y,h)-\psi_{3\mathrm D}(y,h)
   \le\frac{\sech^{2N+2}h}{\sqrt N},\qquad N\ge1 .
\end{equation}
Thus the partial sums for the free energy per spin approach
the answer from below. The error in the pressure is at most
$1/\sqrt N$ even at zero field, uniformly in the temperature.

We can compare \eqref{eq:intro-pressure} with the high-temperature
series for the susceptibility~\cite{SykesHT} and the free
energy~\cite{ArisueFujiwara,ArisueScaling}, and with the low-temperature
expansion about an ordered state~\cite{SykesGaunt,SykesLT,BhanotCreutzLacki,GuttmannEnting,ButeraPerniciLT}.
The integers $a_{n,k}$ give each order of these expansions by
a finite sum.

\paragraph*{The arithmetic construction.}
To understand the choice of $\xi$, consider a large positive
field. The natural expansion variable is the fugacity
$t=e^{-2h}$ of a minus spin. Spin reversal takes $t$ to $1/t$,
leaving $\xi=(1-y)t/(1+t)^2$ fixed. At fixed $0<y<1$ every
rational function of $t$ invariant under spin reversal is a
rational function of $\xi$. The nontrivial differential Galois
automorphism exchanges the two branches of $u=\tanh h$,
\[
 (1-y-4\xi)\frac{du}{d\xi}=-2u\quad(h\ne0),\qquad
 u^2=1-\frac{4\xi}{1-y}.
\]
They meet at zero field.

Let $\theta$ denote the argument of a Lee--Yang zero in the
fugacity plane. For $m\ge1$ the coefficient of $t^m$ in the
magnetization per spin is twice the limiting average of
$\cos(m\theta)$ over the zeros~\cite{YangLee,LeeYang}. The
moments of $\cos^2(\theta/2)$ satisfy a divisibility relation
on lattices of even coordination number~\cite{Bessis,Moussa}.

Differential Galois groups have been studied for the linear
equations satisfied by individual contributions to the
square-lattice susceptibility~\cite{Zenine2006,Boukraa2014}. Here we use
differential Galois descent to obtain each integer $a_{n,k}$
directly from the local Boltzmann weights.
A Kummer trace over seven phases at each vertex identifies the
six spin labels on the incident edges with the spin at the vertex.
On a periodic cube of side $L$ and volume $V=L^3$ this gives the
partition function $Q_V(t,y)$ normalized by the weight of the
all-plus configuration.

We obtain the normalized Newton sums by a cyclic norm.
Writing $[t^m]$ for the coefficient of $t^m$ and $\zeta_m$ for
a primitive $m$th root of unity, we find
\begin{equation}\label{eq:intro-norm}
 G_m(y)=-\frac mV[t^m]\log Q_V(t,y)
       =-\frac1V[t^m]\prod_{j=0}^{m-1}Q_V(\zeta_m^jt,y),
 \qquad L>2m .
\end{equation}
The division by $V$ is exact in $\Z[y]$, and the answer is
independent of $L$ in the indicated range. The ratio
$Q_V(t,y)/(1+t)^V$ is invariant under spin reversal. For $L>2n$
the coefficient of $\xi^n$ in $-V^{-1}\log[Q_V(t,y)/(1+t)^V]$
is $\Pal_n(y)/n$. Expressing it in terms of the Newton sums gives
the moment transform
\begin{equation}\label{eq:intro-transform}
 (1-y)^n\Pal_n(y)=\frac12\binom{2n}{n}
           +\sum_{m=1}^n\binom{2n}{n+m}G_m(y).
\end{equation}
Differentiation at the independent-spin point $y=1$ proves
divisibility by $(1-y)^n$ in $\Z[y]$. After division, a trace
in $y$ gives any one of the integers $a_{n,k}$,
\begin{equation}\label{eq:intro-trace}
 a_{n,k}=\frac{1}{2n+1}
       \sum_{\zeta^{2n+1}=1}\zeta^{-k}\Pal_n(\zeta),
 \qquad 0\le k\le2n .
\end{equation}
We thus obtain $a_{n,k}$ without computing $\Pal_1,\ldots,\Pal_{n-1}$.
We can also recover all of $\Pal_n$ from the single integer $\Pal_n(2^{9n})$.

\paragraph*{Uniqueness of the expansion coefficients.}
In the difference $\log(2\cosh h)+3K-\psi_{3\mathrm D}(y,h)$
the logarithmic singularities at $t=0$ cancel. At fixed $0<y<1$
we have $d\xi/dt=1-y$ there, so the difference has a Taylor
expansion in $\xi$. Any exact formula for the pressure gives the
same Taylor coefficient $\Pal_n(y)/n$. As $y$ varies, these values
fix the polynomial $\Pal_n$ and hence every integer $a_{n,k}$.
In fact the exact field dependence at one temperature suffices
if $y$ is transcendental over $\Q$ (theorem~\ref{thm:pressure-uniqueness}).

We also give two functional equations that determine the pressure
independently of the Galois construction. In the transfer matrix
approach one can approximate the dominant eigenvector by a
variational tensor product state~\cite{LayerTensor}. We sum over
successive layers and study the interactions induced on the last
layer. At sufficiently large positive fields the resulting map
is a contraction. Its fixed point determines the high-field
expansion. For admissible approximations we bound the error all
the way to zero field in terms of the residuals on a disk about
$t=0$.

The second equation is for the density $\rho$ of minus spins,
\begin{equation}\label{eq:intro-density}
 \rho=y^3t\exp\Phi_y(\rho).
\end{equation}
Here $\Phi_y$ is a sum over two-connected graphs, as in the
Mayer expansion~\cite{MayerMayer,RushbrookeScoins1955,JansenKunaTsagkarogiannis}.
The factor of $t$ makes this equation recursive. We give explicit
formulas in both directions between its graph sums and the $\Pal_n$.
Each equation fixes the \emph{normalized pressure}
$f_y(t)=\psi_{3\mathrm D}(y,h)-3K-h$ near $t=0$. The series
subtracted in \eqref{eq:intro-pressure} sums to $\log(1+t)-f_y(t)$
for $h>0$. Analyticity of $f_y$ in the Lee--Yang disk $|t|<1$
then determines the pressure for all positive fields.

\paragraph*{The zero-field limit.}
At nonzero real field the pressure is jointly analytic in the
coupling and the field~\cite{Ott}, and the connected spin
correlations are analytic in the field~\cite{LYApplications}.
The cusp at zero field below the critical temperature $T_c$
precludes a Taylor expansion in $h$ about zero.
At sufficiently low temperatures even the one-sided Taylor
series at $h=0$ has zero radius of convergence~\cite{Isakov1984,FriedliPfister2004}.

The location of the zeros gives bounds on the truncation error
for the Taylor series of $V^{-1}\log Q_V$ inside the unit
disk~\cite{Barvinok,PatelRegts,LiuSinclairSrivastava}.
We need a bound at $t=1$, on the circle itself. Each partial
sum in \eqref{eq:intro-pressure} is even and analytic in $h$
at zero. To see how the cusp develops, consider the moments
\[
 m_n(y)=2\left(\frac{1-y}{4}\right)^n\Pal_n(y).
\]
These are the moments of $\cos^2(\theta/2)$ for the limiting
distribution of the arguments $\theta$ of the Lee--Yang zeros.
Estimates of the density of zeros come from series extrapolation
on the square and diamond lattices~\cite{KYLY} and from tensor
networks on the square and simple cubic lattices~\cite{LYTensor}.
One can infer the leading zeros from magnetization
cumulants~\cite{CumulantsLY} and estimate $T_c$ from ratios
of zeros~\cite{LYRatio}. We obtain the moments directly, without
locating the zeros or assuming that the limiting distribution
has a density.

The magnetization per spin is bounded by one. Applying this bound
at a field chosen separately for each $n$, we find
$0\le m_n(y)\le1/\sqrt{n+1}$. This proves absolute and uniform
convergence of \eqref{eq:intro-pressure} and gives
\eqref{eq:intro-error}. Moreover, the spontaneous magnetization
$m_{\rm sp}(y)$ fixes the coefficient of $N^{-1/2}$ in the
zero-field error,
\begin{equation}\label{eq:intro-magnetization}
 \lim_{n\to\infty}\sqrt{\pi n}\,m_n(y)
 =\lim_{N\to\infty}\sqrt{\pi N}\,
       \bigl[\psi^{[N]}(y,0)-\psi_{3\mathrm D}(y,0)\bigr]
 =m_{\rm sp}(y).
\end{equation}
Thus the power $N^{-1/2}$ is optimal in the ordered phase.
At $T_c$ the error is $o(N^{-1/2})$ since the spontaneous
magnetization vanishes~\cite{AizenmanDuminilCopinSidoravicius}.

\paragraph*{Critical behaviour.}
We can locate the transition from the growth of the moments.
Above $T_c$,
$1+\sum_{n\ge1}m_n(y)$ is the reduced zero-field susceptibility,
finite by sharpness of the phase
transition~\cite{AizenmanBarskyFernandez,DuminilCopinTassion,DuminilCopinTassionCorrection}.
At $T_c$ the susceptibility diverges. The series for the pressure
still converges, since $m_n(y)/n\le 1/(n\sqrt{n+1})$.
Below $T_c$ the partial sums of the moments grow as $\sqrt N$
by \eqref{eq:intro-magnetization}.

Let $y_N$ be the largest root in $(0,1)$ of
\begin{equation}\label{eq:intro-root}
 1+\sum_{n=1}^N m_n(y)=(N+1)^{1/4}.
\end{equation}
Putting $K_N=-\tfrac14\log y_N$, we prove in
section~\ref{sec:critical-temperature} that the running minima
are nonincreasing upper bounds on $k_BT_c/J$ and that
\begin{equation}\label{eq:intro-temperature}
 \lim_{N\to\infty}\min_{1\le n\le N}
 \frac{1}{K_n\sqrt{1-(n+1)^{-1/2}}}=\frac{k_BT_c}{J}.
\end{equation}
For other bounds on $T_c$, obtained by counting paths and by
infrared estimates, see~\cite{Fisher1967,FroehlichSimonSpencer,Qiu2026}.

Ratios of successive high-temperature coefficients have long
been used to estimate the critical temperature and the
susceptibility exponent~\cite{DombSykes1957}. Series
analysis~\cite{Campostrini,ButeraPernici} and Monte Carlo
simulations~\cite{Ferrenberg} give precise estimates for the
simple cubic lattice. Universal critical exponents can also be
studied by expanding about four dimensions~\cite{WilsonFisher,PelissettoVicari}
and by the conformal bootstrap~\cite{ElShowk,Kos,Chang}.

In \eqref{eq:critical-row-limit} we express $K_c=J/(k_BT_c)$
as a supremum. Each term uses a single row of the integers
$a_{n,k}$. This gives a generalized continued fraction for
$k_BT_c/J$. If the zero-field specific heat has a power-law
divergence as $T$ approaches $T_c$ from above, we obtain a
second continued fraction, for its exponent $\alpha$, from
second differences of the pressure.

\paragraph*{The form of the solution.}
We can also say why the field dependence in
\eqref{eq:intro-pressure} cannot be obtained by simply adding
a third angle to Onsager's integral. Anisotropic series have given
evidence of non-D-finiteness for the square-lattice
susceptibility~\cite{GuttmannEnting96} and a proof for the
multivariate zero-field pressure on the cubic lattice~\cite{Tu2026}.
In ref.~\cite{LiLiQiSun} we proved differential transcendence
of the zero-field pressure in the common transverse Boltzmann
variable, with the longitudinal coupling independent.
For equal couplings, proving non-D-finiteness of the zero-field
pressure as a function of $\tanh K$ remains a difficult open problem.

Here we fix the temperature and the isotropic coupling $J$ and
vary the field. At all but countably many positive temperatures
the pressure satisfies no algebraic differential equation over
$\C(h)$ on any open interval of positive or negative fields.
Under the analyticity hypotheses of theorem~\ref{thm:magnetic-onsager}
this rules out logarithmic integrals of trigonometric polynomials
with coefficients algebraic in $t$, for \emph{any} finite number
of angles.

There is a corresponding result for \eqref{eq:intro-density}.
On the regular tree of degree six the fugacity is an algebraic
function of the density near zero~\cite{Bethe1935,JoyceMahal1991}.
We isolate the correction due to the cubic lattice and prove
that it is differentially transcendental in the density at
the same temperatures (section~\ref{sec:magnetic-transcendence}).

The key to both results is a simple geometric fact. Among finite
sets of reversed spins in $\Z^3$ with $6\ell^2$ boundary bonds,
a cube attains the largest possible volume, $\ell^3$.
We show in appendix~\ref{app:differential-transcendence} that the
coefficient of $y^{3\ell^2}t^{\ell^3}$ in $V^{-1}\log Q_V$ has
a strictly positive limit as $V\to\infty$. At these orders the
degree in $t$ exceeds the bound at the preceding order in $y$ by
an amount that grows without limit. For transcendental $y$ we
use this growth to rule out any algebraic differential equation
for the normalized pressure $f_y(t)$ over $\C(t)$.

\paragraph*{Organization of the paper.}
Section~\ref{sec:model} sets our conventions.
In sections~\ref{sec:galois-construction} and~\ref{sec:coefficient-reconstruction}
we construct the Newton sums and the polynomials $\Pal_n$.
Section~\ref{sec:zero-field} establishes convergence at zero field.
In section~\ref{sec:magnetic-field} we prove uniqueness of the
expansion coefficients, derive the two functional equations and
study the field dependence of the pressure.
Section~\ref{sec:yang-lee} relates the large-order behaviour of
the pressure coefficients to the Lee--Yang zeros. Section~\ref{sec:critical-behaviour}
treats the critical temperature and the specific-heat exponent.
We discuss the results in section~\ref{sec:conclusions}.

Appendices~\ref{app:finite-lattice} and~\ref{app:integer-reconstruction}
give details of the arithmetic construction.
Appendix~\ref{app:series-expansions} derives the high- and
low-temperature expansions, and appendix~\ref{app:numerical-estimates}
gives numerical estimates. In appendices~\ref{app:dimensional-reduction}
and~\ref{app:four-dimensional-model} we reduce the construction
to two dimensions and extend it to four.
Appendix~\ref{app:differential-transcendence} gives the proofs
needed for differential transcendence in the field.

\paragraph*{Formal verification.}
We have formalized the main results of this paper in the Lean~4
proof assistant~\cite{Lean4} with the Mathlib library~\cite{Mathlib}.
A single file states them, together with every definition they
need, in the notation of the paper, and imports nothing but Mathlib.
It contains every theorem of
sections~\ref{sec:galois-construction}--\ref{sec:critical-behaviour},
among them the trace formula \eqref{eq:intro-trace}, the series
\eqref{eq:intro-pressure} with the error bound \eqref{eq:intro-error},
the uniqueness of the integers $a_{n,k}$, the limit
\eqref{eq:intro-temperature} for the critical temperature and the
differential transcendence in the field. Every statement in the
file is proved, and the Lean kernel checks the proofs using only
the three standard axioms of Mathlib. We carried out the
formalization with MerLean, an autonomous agent for theorem
proving in Lean~\cite{zhu2026maximizingalgebraicconnectivity2n2},
which extracted the statements from the \LaTeX{} source and proved
them. Independent audits compared each formal statement with the
text. The numerical estimates of
section~\ref{sec:critical-series} and
appendix~\ref{app:numerical-estimates} are not part of the
formalization. The Lean code is available at
\url{https://github.com/DavetheSlayer/3d-ising-formalization-evidence}.

\section{The three-dimensional Ising model}
\label{sec:model}

We keep the magnetic field as an independent variable until we
take the zero-field limit. At fixed temperature we extract the
expansion coefficients from the behaviour of the pressure at large
positive fields. The dependence on the field will be essential
to the uniqueness argument in section~\ref{sec:uniqueness}.

\subsection{The pressure and the free energy per spin}

We consider the Ising model on a simple cubic lattice with
nearest-neighbour ferromagnetic interactions. To begin with, we work
in finite volume and impose periodic boundary conditions. Thus the
lattice is
\begin{equation}\label{eq:model-lattice}
 \Lambda_L=(\Z/L\Z)^3,\qquad V=L^3,
\end{equation}
where $L\geq3$ is an integer and $\Z/L\Z$ denotes the integers
modulo $L$. The cube has $L$ vertices in each coordinate direction
and $V$ vertices in all. To each vertex $i\in\Lambda_L$ we assign
a spin
\begin{equation}\label{eq:model-spin}
 \sigma_i=\pm1.
\end{equation}

Let $G=(\Lambda_L,E_G)$ be the nearest-neighbour graph with vertex
set $\Lambda_L$ and edge set $E_G$.\footnote{Friedli and Velenik~\cite[section~3.1]{FriedliVelenik}
call a pair of nearest neighbours an \emph{edge}, while Arisue and
Fujiwara~\cite{ArisueFujiwara} call it a \emph{bond}.}
An unordered pair $\{i,j\}$
belongs to $E_G$ precisely when $i$ and $j$ agree in two coordinates
and differ by $\pm1$ modulo $L$ in the third. Since every vertex
has degree six and each edge has two endpoints, there are $3V$ edges.

For spins subject to a uniform magnetic field, the Hamiltonian
is~\cite[eq.~(1)]{ButeraPerniciLT}
\begin{equation}\label{eq:model-hamiltonian}
 \mathcal H(\sigma)=-J\sum_{\{i,j\}\in E_G}\sigma_i\sigma_j
                   -H\sum_{i\in\Lambda_L}\sigma_i,
\end{equation}
where $\sigma=(\sigma_i)_{i\in\Lambda_L}$ denotes the spin
configuration and $J>0$ is the ferromagnetic exchange coupling,
the same in the three lattice directions. We absorb the magnetic
moment of a spin into the field variable $H\in\R$, so that $H$ has
units of energy.

At absolute temperature $T>0$, it is convenient to introduce the
dimensionless coupling $K$ and the reduced magnetic field $h$,
\begin{equation}\label{eq:model-couplings}
 K=\frac{J}{k_BT},\qquad h=\frac{H}{k_BT},
\end{equation}
where $k_B$ is Boltzmann's constant. The partition function is then~\cite[definition~3.2]{FriedliVelenik}
\begin{equation}\label{eq:model-partition}
 Z_V(K,h)=\sum_{\sigma\in\{-1,1\}^{\Lambda_L}}
 \exp\!\left(K\sum_{\{i,j\}\in E_G}\sigma_i\sigma_j
                   +h\sum_{i\in\Lambda_L}\sigma_i\right).
\end{equation}

\begin{samepage}
We will use two variables to describe the temperature dependence,
\begin{equation}\label{eq:physicalcoords}
 y=e^{-4K},\qquad x=-\log y=4K,
\end{equation}
and write $t$ for the magnetic fugacity,\footnote{In the high-field
expansion of Butera and Pernici~\cite[eq.~(2)]{ButeraPerniciLT}, our
$y$ and $t$ are denoted by $u$ and $\mu$, respectively.}
\begin{equation}\label{eq:magnetic-fugacity}
 t=e^{-2h}.
\end{equation}
\end{samepage}
For fixed $J>0$ and $0<T<\infty$, we have $0<y<1$ and $0<x<\infty$.
As the temperature tends to zero, so does $y$. At fixed $h$ we
also include the limiting case $K=0$ ($y=1$), in which the spins
are independent.
For $h>0$ we have $0<t<1$, for $h=0$ we have $t=1$, and for
$h<0$ we have $t>1$. As the field approaches zero from above
($h\downarrow0$), the fugacity approaches one from below
($t\uparrow1$).

Following Friedli and Velenik~\cite[definition~3.4]{FriedliVelenik},
we define the dimensionless pressure at finite volume by
\begin{equation}\label{eq:model-pressure}
 \psi_V(y,h)=\frac{1}{V}\log Z_V(K,h).
\end{equation}
We use the term \emph{pressure} in this dimensionless sense throughout.
The free energy per spin is $-k_BT\psi_V(y,h)$. For fixed $y$ and
$h$, the thermodynamic limit exists~\cite[theorem~3.6]{FriedliVelenik}.
We denote it by
\begin{equation}\label{eq:model-limit}
 \psi_{3\mathrm D}(y,h)=\lim_{L\to\infty}\psi_V(y,h).
\end{equation}
The free energy per spin in the
thermodynamic limit is therefore
\begin{equation}\label{eq:model-free-energy}
 -k_BT\,\psi_{3\mathrm D}(y,h)=-k_BT\lim_{L\to\infty}
 \frac{1}{L^3}\log Z_{L^3}(K,h).
\end{equation}

We seek a single representation of $\psi_{3\mathrm D}(y,h)$ whose
zero-field limit is valid above, below and at the critical temperature.
To fix its additive constant we use the high-field limit.

At fixed volume and temperature, the all-plus configuration
dominates as $h\to+\infty$. Its Boltzmann weight is $e^{V(3K+h)}$.
Reversing $r$ spins, $0\leq r\leq V$, multiplies the magnetic field
factor by $e^{-2rh}$. Since $J>0$, reversing these spins cannot
lower the exchange energy. There are $\binom Vr$ choices of the
$r$ spins. Keeping only the all-plus configuration for a lower
bound and summing the binomial estimate for an upper bound, we find
\begin{equation}\label{eq:model-strong-field}
 \begin{gathered}
 0\leq\psi_V(y,h)-h-3K\leq\log(1+e^{-2h}),\\
 \lim_{h\to+\infty}\bigl(\psi_V(y,h)-h\bigr)=3K .
 \end{gathered}
\end{equation}
In particular, the limit is uniform in the volume. Reversing all
the spins in the partition sum is equivalent to replacing $h$
by $-h$. Thus in the thermodynamic limit
\[
 0\le\psi_{3\mathrm D}(y,h)-3K-|h|
 \le\log(1+e^{-2|h|})\le\log2 .
\]
The pressure is finite at every positive temperature and finite
field, including the critical point. As $T\downarrow0$ at fixed
$J$ and $H$, it diverges as $(3J+|H|)/(k_BT)$, while the free
energy per spin tends to its ground-state value $-3J-|H|$.

Differentiating \eqref{eq:model-pressure} with respect to $h$ at
fixed $y$ gives the magnetization per spin in units of the magnetic
moment of a spin~\cite[eq.~(3.7)]{FriedliVelenik},
\[
 \frac{\partial\psi_V(y,h)}{\partial h}
 =\frac{1}{V}\left\langle\sum_{i\in\Lambda_L}\sigma_i\right\rangle_{K,h}.
\]
Here the brackets denote the thermal average. For $a>0$ we have
\[
 \int_0^a\left(1-\frac{\partial\psi_V(y,h)}{\partial h}\right)\,\mathrm dh
 =a-\psi_V(y,a)+\psi_V(y,0).
\]
Letting $a\to+\infty$ and using \eqref{eq:model-strong-field}, we find
\begin{equation}\label{eq:model-field-integral}
 \psi_V(y,0)=3K+\int_0^\infty
 \left(1-\frac{\partial\psi_V(y,h)}{\partial h}\right)\,\mathrm dh .
\end{equation}
At fixed $K$ the magnetization per spin for $h>0$ thus determines
the zero-field pressure and hence the zero-field free energy per spin.
We will exploit this observation in a somewhat different form.

\subsection{The magnetic fugacity}
\label{subsec:magnetic-fugacity}

Let us examine more closely the dependence of the partition function
on the magnetic field. A spin configuration is completely specified
by the set of vertices carrying minus spins~\cite[proof of theorem~3.43]{FriedliVelenik},
\begin{equation}\label{eq:model-set}
 S=\{i\in\Lambda_L\mid \sigma_i=-1\}.
\end{equation}
Writing $|S|$ for the number of vertices in $S$, we see that the
total spin is
\begin{equation}\label{eq:model-spin-sum}
 \sum_{i\in\Lambda_L}\sigma_i=V-2|S|.
\end{equation}
Let $e_G(S)$ denote the number of edges with both endpoints in $S$.
The edge boundary $\partial_G S$ of $S$ in $G$ is the set of edges
with exactly one endpoint in $S$. Summing the degrees of the vertices
in $S$ counts each internal edge twice and each edge of $\partial_G S$
once. Hence
\begin{equation}\label{eq:model-edges}
 6|S|=2e_G(S)+|\partial_G S|.
\end{equation}
In particular, $|\partial_G S|$ is even. It is convenient to use
half the size of the edge boundary~\cite[supplement, section~S4]{LuoTian1},
\begin{equation}\label{eq:model-p}
 p_G(S)=\frac{1}{2}|\partial_G S|=3|S|-e_G(S).
\end{equation}
The spins at the endpoints of an edge have opposite signs precisely
when the edge belongs to $\partial_G S$. Hence
\begin{equation}\label{eq:model-exchange-sum}
 \sum_{\{i,j\}\in E_G}\sigma_i\sigma_j=3V-2|\partial_G S|=3V-4p_G(S).
\end{equation}
Substituting \eqref{eq:model-spin-sum} and \eqref{eq:model-exchange-sum}
in \eqref{eq:model-partition}, we obtain
\begin{equation}\label{eq:model-sum}
 Z_V(K,h)=e^{V(3K+h)}\sum_{S\subseteq\Lambda_L}e^{-2h|S|-4Kp_G(S)}.
\end{equation}
The factor multiplying the sum is simply the Boltzmann weight of
the all-plus configuration. Dividing by this factor, we obtain the
normalized partition function
\begin{equation}\label{eq:normalized-partition-function}
 Q_V(t,y)=\sum_{S\subseteq\Lambda_L}t^{|S|}y^{p_G(S)}.
\end{equation}
For $0<y\leq1$, this is the diagonal specialization $z_i=t$ of the
polynomial studied by Borcea and
Br{\"a}nd{\'e}n~\cite[theorem~8.4]{BorceaBrandenII},
with $a_{ij}=\sqrt y$ for nearest neighbours and $a_{ij}=1$ otherwise.
\begin{samepage}
In terms of $Q_V$, the partition function and the pressure are
respectively
\begin{equation}\label{eq:ZQ}
 Z_V(K,h)=e^{V(3K+h)}Q_V(t,y)
\end{equation}
and
\begin{equation}\label{eq:model-pressure-Q}
 \psi_V(y,h)=3K+h+\frac{1}{V}\log Q_V(t,y).
\end{equation}
\end{samepage}
We call $V^{-1}\log Q_V$ the \emph{normalized pressure}.
For $h>0$ its thermodynamic limit is $f_y(t)$.
This normalization removes the term $3K+h=3K-\tfrac12\log t$,
which is singular at $t=0$.

For any finite periodic cube, $Q_V(t,y)$ is a polynomial of degree
$V$ in $t$. Its constant term and the coefficient of $t^V$ are both
equal to one, since the all-plus and all-minus configurations have the same
exchange energy.

There is an important symmetry of this polynomial. Reversing all
the spins amounts to replacing $S$ by its complement. Evidently,
\begin{equation}\label{eq:model-complement}
 p_G(S)=p_G(\Lambda_L\setminus S).
\end{equation}
Consequently,
\begin{equation}\label{eq:model-reversal}
 Q_V(t,y)=t^VQ_V(t^{-1},y)\qquad(t\ne0).
\end{equation}
This is the familiar spin-reversal symmetry expressed in terms of
the magnetic fugacity~\cite[section~2]{LiuSinclairSrivastava}. We will see in
section~\ref{sec:coefficient-reconstruction} that this symmetry has
a particularly useful interpretation in differential Galois theory.

Differentiating \eqref{eq:model-pressure-Q} with respect to $h$
at fixed $y$, we find
\begin{equation}\label{eq:model-magnetization}
 \frac{\partial\psi_V(y,h)}{\partial h}
 =1-\frac{2}{V}\frac{t\partial_tQ_V(t,y)}{Q_V(t,y)}.
\end{equation}
Here $\partial_t$ denotes differentiation with respect to $t$ at
fixed $y$. The derivative of $\log Q_V$ with respect to $\log t$
in \eqref{eq:model-magnetization} has a simple physical interpretation.
From \eqref{eq:normalized-partition-function},
\begin{equation}\label{eq:model-mean}
 \frac{t\partial_tQ_V(t,y)}{Q_V(t,y)}
 =\frac{\displaystyle\sum_{S\subseteq\Lambda_L}|S|\,t^{|S|}y^{p_G(S)}}
        {\displaystyle\sum_{S\subseteq\Lambda_L}t^{|S|}y^{p_G(S)}}.
\end{equation}
This is just the mean number of minus spins. Sinclair and
Srivastava~\cite[eq.~(3)]{SinclairSrivastava} use the same identity
with the fugacity assigned to the plus spins.

We can now state more precisely the mathematical problem that we
will study. Since
\begin{equation}\label{eq:model-constant}
 Q_V(0,y)=1,
\end{equation}
the logarithm of $Q_V$ admits a formal power series expansion about
$t=0$. Regarding $t$ and $y$ as independent variables, we wish to
determine, for every positive integer $m$, the coefficient
\begin{equation}\label{eq:model-extract}
 \frac{1}{V}[t^m]\frac{t\partial_tQ_V(t,y)}{Q_V(t,y)}
 =\frac{m}{V}[t^m]\log Q_V(t,y).
\end{equation}
Here $[t^m]$ denotes extraction of the coefficient of $t^m$ in a
formal power series.

By \eqref{eq:model-pressure-Q}, the quantity in \eqref{eq:model-extract}
is $m$ times the coefficient of $t^m$ in the high-field expansion of
$\psi_V(y,h)-3K-h$. Its thermodynamic limit is $mL_m^{(1/2)}(y)$
in the notation of Butera and Pernici~\cite[eq.~(2)]{ButeraPerniciLT}.

Our expansion is about $t=0$, which corresponds to the limit
$h\to+\infty$. How can we use these coefficients to determine the
free energy per spin at zero field, where $t=1$?

\section{Differential Galois construction of the Newton sums}
\label{sec:galois-construction}

The sum over spin configurations gives the normalized partition
function directly. Differentiating its logarithm with respect to
the logarithm of the fugacity gives the mean number of minus spins.
We will obtain the coefficients of this derivative from the local
Boltzmann factors by two operations in differential Galois theory,
a normalized Kummer trace and a cyclic norm.

\subsection{The differential equations and their Kummer extension}
\label{sec:kummer}

At a vertex $v$ of the simple cubic lattice, let $s_v=(1-\sigma_v)/2$
be the indicator of a minus spin. We initially allow a separate
value of this indicator, zero or one, for each of the six incident edges.
If $k$ of these values are one, all six agree with $s_v$ precisely
when $k-6s_v=0$.

To select these assignments, attach a factor $z_v^r$ with
$r=k-6s_v$ and average over the substitutions $z_v\mapsto\zeta_q^jz_v$,
where $\zeta_q$ is a primitive $q$th root of unity. Indeed,
\[
 \frac1q\sum_{j=0}^{q-1}(\zeta_q^j z_v)^r
 =\begin{cases}
 z_v^r,&q\mid r,\\
 0,&q\nmid r.
 \end{cases}
\]
The exponent $r$ takes every integer value from $-6$ to $6$.
Thus seven is the least order for which the average retains only
the constant term. For instance, six phases would retain $r=6$,
even though all six edge variables then disagree with $s_v$.

More generally, at a vertex of degree $d_v$ the exponents range
from $-d_v$ to $d_v$. The smallest number of phases that works at every vertex
is therefore $1+\max_v d_v$. On a hypercubic lattice of
coordination number $2d$ this is $2d+1$, giving five, seven and
nine in two, three and four dimensions, respectively. In the
reduction of appendix~\ref{app:dimensional-reduction}, we may
retain seven phases or use five once the vertical edge factors
have been eliminated. In four dimensions nine phases suffice
before reduction. Nine phases are necessary precisely when
the graph has a vertex of degree eight, as shown in
appendix~\ref{app:four-dimensional-model}.

The Euler operator $z_v\partial_{z_v}$ has eigenvalue $r$ on
$z_v^r$. This observation gives a differential description of the
phase average. Put $u_v=z_v^7$, which is unchanged by all seven
rotations. On functions of $u_v$ the chain rule gives
$z_v\partial_{z_v}=7u_v\partial_{u_v}$. The equation
$7u_v\partial_{u_v}\phi=\phi$ has the solution $\phi=z_v$.
Of its constant multiples, precisely the seven solutions
$\zeta_7^jz_v$, $0\leq j<7$, have seventh power $u_v$.

For a finite lattice $\Lambda$ with $V=|\Lambda|$, take an
independent variable $u_v$ at each vertex. We combine the scalar
equations in a single system for a $V\times V$ matrix $Y$,
\begin{equation}\label{eq:vertex-system}
 \delta_v Y=P_vY,\qquad
 \delta_v=7u_v\partial_{u_v},\qquad
 (P_v)_{ij}=\mathbf1_{i=j=v},\qquad v\in\Lambda .
\end{equation}
The rows and columns are indexed by the vertices. The only nonzero
entry of $P_v$ is a one in position $(v,v)$. Thus, in any column
of $Y$, the component at $v$ satisfies the scalar equation above
and all other components are independent of $u_v$. This is how
the equations allow us to rotate the phase at one vertex while
leaving all the others fixed.

We now specify which quantities are to be held fixed under these
rotations. Let $\zeta=\zeta_7$ be a primitive seventh root of unity.
We treat $t$ and $y$ as parameters throughout this subsection and
put
\begin{equation}\label{eq:kummer-fields}
 \begin{gathered}
 k_0=\Q(\zeta)(t,y),\qquad E_G^*=k_0(u_v:v\in\Lambda),\\
 L_G=k_0(z_v:v\in\Lambda),\qquad z_v^7=u_v .
 \end{gathered}
\end{equation}
The field $k_0$ consists of rational functions of $t,y$ with
coefficients in $\Q(\zeta)$. The base field $E_G^*$ also allows
rational dependence on the $u_v$. To obtain $L_G$ we adjoin one
seventh root $z_v$ of each $u_v$. The other six roots are then
already in $L_G$, since they are $\zeta^jz_v$ for $1\leq j\leq6$.
Such an extension by radicals, with the requisite roots of unity
in the base field, is a Kummer extension~\cite[theorem~5.30]{MilneFT}.

Equivalently, we may start with algebraically independent $z_v$
and take $E_G^*$ to be the subfield generated over $k_0$ by their
seventh powers. These powers are algebraically independent, since
distinct monomials in the $u_v$ give distinct monomials in the
$z_v$. Differentiating $z_w^7=u_w$ gives
\begin{equation}\label{eq:kummer-euler}
 \delta_v z_w=\mathbf1_{v=w}z_w,\qquad
 \delta_v=z_v\partial_{z_v}\quad\text{on }L_G .
\end{equation}

For a common solution of \eqref{eq:vertex-system}, differentiating
first at $v$ and then at $w$ must give the same result as
differentiating in the opposite order. Since the matrices $P_v$
are constant, the two calculations give
\[
 \delta_w\delta_vY=P_vP_wY,\qquad
 \delta_v\delta_wY=P_wP_vY .
\]
The derivations commute because they act on independent variables.
The projections also commute. In fact, for $v\ne w$ both matrix
products vanish. Thus \eqref{eq:vertex-system} is an integrable system of
linear partial differential equations~\cite[eq.~(2.2)]{CrespoHajtoMohseni2021}.
By \eqref{eq:kummer-euler} a fundamental matrix, that is, a matrix
whose columns are $V$ independent solutions, is
\begin{equation}\label{eq:kummer-matrix}
 Y=\operatorname{diag}(z_v:v\in\Lambda),\qquad
 \det Y=\prod_{v\in\Lambda}z_v .
\end{equation}

The field generated by the entries of this matrix over $E_G^*$
is precisely $L_G$. An important point is that adjoining the
solutions introduces no new constants. Here a constant means an
element annihilated by every $\delta_v$. For example, $t$ and $y$
are constants in this sense. By \eqref{eq:kummer-euler}, a rational
function in $L_G$ annihilated by $\delta_v$ is independent of $z_v$,
since the characteristic is zero. Applying this to each vertex
leaves exactly $k_0$. As $k_0\subseteq E_G^*\subseteq L_G$, the
two fields in the extension have the same constants.

These properties make $L_G/E_G^*$ a Picard--Vessiot extension
for \eqref{eq:vertex-system}~\cite[definition~2.18]{CrespoHajtoMohseni2021}.
The differential Galois group describes the symmetries of the
solutions. Its elements are the automorphisms of $L_G$ that fix
$E_G^*$ and commute with every $\delta_w$. If $\tau$ is such an
automorphism, then $z_v$ and $\tau(z_v)$ both satisfy
\[
 \delta_w\phi=\mathbf1_{w=v}\phi\qquad(w\in\Lambda).
\]
By the quotient rule, every $\delta_w$ annihilates the ratio
$\tau(z_v)/z_v$. Thus the ratio belongs to the common field of
constants $k_0$ (cf.~\cite[example~1.19]{vanDerPutSinger2003}).
Since $\tau$ fixes $u_v=z_v^7$, the ratio is a seventh root of unity.
We will prove that the rotations at different vertices can be
chosen independently.

Let us return to the nearest-neighbour graph $G=(\Lambda,E_G)$
of section~\ref{sec:model}, with $\Lambda=\Lambda_L$. The same
construction applies to finite induced subgraphs of $\Z^3$ with
plus boundary conditions, in which all exterior spins are fixed
at $+1$. In either case $d_v$ counts the neighbours of $v$ in
$\Lambda$ and $e_G(S)$ counts the edges with both endpoints in
$S\subseteq\Lambda$. In particular, for
positive integer side lengths $a,b,c$, we write
$Q_{abc}$ for the normalized partition function on
$\Lambda_{abc}=\{0,\ldots,a-1\}\times\{0,\ldots,b-1\}
\times\{0,\ldots,c-1\}$ in appendix~\ref{app:finite-lattice}.

In terms of the variables $s_v$ we have $S=\{v:s_v=1\}$. The normalized
partition function $Q_G$, denoted by $Q_V$ on the torus, is a
polynomial in the magnetic fugacity. Factoring the Boltzmann weights in
\eqref{eq:normalized-partition-function} into vertex and edge factors gives
\begin{equation}\label{eq:Qdef}
 Q_G(t,y)=\sum_{S\subseteq\Lambda}t^{|S|}y^{3|S|-e_G(S)}
 =\sum_{(s_v)}\prod_{v\in\Lambda}(ty^3)^{s_v}
               \prod_{\{v,w\}\in E_G}y^{-s_vs_w}.
\end{equation}
Each minus spin contributes a vertex factor $ty^3$, the relative
Boltzmann weight of a single minus spin in the all-plus background.
If both endpoints of an edge carry minus spins, the two factors
$y^{1/2}$ assigned to this edge must be removed, giving the edge
factor $y^{-1}$. With plus boundary conditions the $6-d_v$ exterior
neighbours of $v$ carry plus spins, so the vertex factor is unchanged.

To impose a single spin value at all incidences of $v$, let the
vertex variable $s_v$ contribute the exponent $-d_vs_v$ of $z_v$.
Assign independent binary variables $\eta_{e,v},\eta_{e,w}\in\{0,1\}$
to the endpoints of $e=\{v,w\}$, each contributing its own value
as the exponent at that endpoint. The total exponent at $v$ is
\begin{equation}\label{eq:constraint}
 r_v=\sum_{e\ni v}\eta_{e,v}-d_vs_v,\qquad
 r_v=0\ \Longleftrightarrow\ \eta_{e,v}=s_v\ \text{for all }e\ni v .
\end{equation}
Indeed, $d_vs_v$ is either the minimum or the maximum sum of $d_v$
binary variables. Summing over the two values of the vertex variable
and the four pairs of endpoint values with their Boltzmann weights gives
\begin{align}
 \sum_{s_v=0}^1(ty^3)^{s_v}z_v^{-d_vs_v}
   &=1+ty^3z_v^{-d_v},\notag\\
 \sum_{i,j=0}^1 y^{-ij}z_v^iz_w^j
   &=1+z_v+z_w+y^{-1}z_vz_w .\label{eq:local-factors}
\end{align}
To relate the phase average to a field trace, write
$\mathbf z=(z_v)_{v\in\Lambda}$ and let $\mathsf C_q$ denote the cyclic
group of order $q$. For a finite Galois extension $L/F$,
the Galois group $\Gal(L/F)$ consists of the automorphisms of $L$
that fix $F$. The images of an element $a\in L$ under this group are
its conjugates, counted here once for each automorphism. Their
sum and product are the trace and norm~\cite[remark~5.47]{MilneFT},
\[
 \Tr_{L/F}(a)=\sum_{\sigma\in\Gal(L/F)}\sigma(a),\qquad
 \Nm_{L/F}(a)=\prod_{\sigma\in\Gal(L/F)}\sigma(a).
\]
Both belong to $F$, since every element of the group permutes
the terms in the sum and the factors in the product.
Dividing the trace by the degree $[L:F]$ gives the average over
the group. In the present case this is just the average over
the phases of the $z_v$. Applying it to the product of the
local factors in \eqref{eq:local-factors} imposes
\eqref{eq:constraint} at every vertex. In section~\ref{sec:cyclo} we will use the norm
to form a product over the phases of $t$.

\begin{theorem}[Kummer construction]\label{thm:kummer}
The differential Galois group and degree of the Picard--Vessiot
extension of \eqref{eq:vertex-system} are
\begin{equation*}
 \Gal(L_G/E_G^*)\cong(\mathsf C_7)^V,\qquad [L_G:E_G^*]=7^V .
\end{equation*}
For the product
\begin{equation}\label{eq:incidence-product}
 \Phi_G(t,y,\mathbf z)=
 \prod_{v\in\Lambda}(1+ty^3z_v^{-d_v})
 \prod_{\{v,w\}\in E_G}(1+z_v+z_w+y^{-1}z_vz_w),
\end{equation}
the normalized trace gives
\begin{equation}\label{eq:trace}
 Q_G(t,y)=7^{-V}\Tr_{L_G/E_G^*}\Phi_G(t,y,\mathbf z).
\end{equation}
On this product the normalized trace has the differential representation
\begin{equation}\label{eq:vertex-projector}
 Q_G(t,y)=
 \left[\prod_{v\in\Lambda}\prod_{j=1}^{d_v}
       \left(1-\frac{\delta_v^2}{j^2}\right)\right]\Phi_G(t,y,\mathbf z).
\end{equation}
\end{theorem}

\begin{proof}
The extension $L_G/E_G^*$ is the splitting field of the separable
polynomials $X^7-u_v$, $v\in\Lambda$. For each
$\mathbf j\in(\Z/7\Z)^\Lambda$ the assignments
\begin{equation}\label{eq:kummer-action}
 \sigma_{\mathbf j}(z_v)=\zeta^{j_v}z_v,\qquad
 \sigma_{\mathbf j}|_{k_0}=\mathrm{id}
\end{equation}
define an automorphism of $L_G$ by algebraic independence of the
$z_v$. It fixes $E_G^*$ and has inverse $\sigma_{-\mathbf j}$.
Conversely, every $E_G^*$-automorphism must send each $z_v$ to a
root of $X^7-u_v$, and hence has the form \eqref{eq:kummer-action}.
Composition corresponds to addition of the exponent vectors.
It follows that $\Gal(L_G/E_G^*)\cong(\mathsf C_7)^V$ and $[L_G:E_G^*]=7^V$.

By \eqref{eq:kummer-euler}, for all $v,w\in\Lambda$,
\[
 \delta_w\sigma_{\mathbf j}(z_v)
 =\mathbf1_{w=v}\zeta^{j_v}z_v
 =\sigma_{\mathbf j}\delta_w(z_v).
\]
Equality on the generators implies equality on $L_G$. Thus every
automorphism is differential. On the fundamental matrix the action
is $Y\mapsto Y\operatorname{diag}(\zeta^{j_v}:v\in\Lambda)$.
The same description holds after extending $k_0$ to its algebraic
closure, since the $z_v$ remain algebraically independent.

For $\mathbf r\in\Z^\Lambda$ write
$\mathbf z^{\mathbf r}=\prod_v z_v^{r_v}$. The sum over
$\mathbf j$ factors into independent sums at the vertices.
Character orthogonality~\cite[theorem~4.1]{ConradCharacters} gives
\begin{align}
 7^{-V}\Tr_{L_G/E_G^*}(\mathbf z^{\mathbf r})
 &=\mathbf z^{\mathbf r}\prod_{v\in\Lambda}
       \left(\frac17\sum_{j=0}^6\zeta^{jr_v}\right)\notag\\
 &=\begin{cases}
    \mathbf z^{\mathbf r},&7\mid r_v\ \text{for every }v,\\
    0,&\text{otherwise}.
   \end{cases}\label{eq:projection}
\end{align}
For a monomial of \eqref{eq:incidence-product}, the vertex factor
contributes either $0$ or $-d_v$ to $r_v$ and the incident edge
factors contribute between $0$ and $d_v$ in total. Thus
$|r_v|\leq d_v\leq6$, so $7\mid r_v$ if and only if $r_v=0$.
By linearity, the normalized trace on $\Phi_G$ extracts the
constant term in all the auxiliary variables,
\begin{equation}\label{eq:Qct}
 7^{-V}\Tr_{L_G/E_G^*}\Phi_G=\CT_{\mathbf z}\Phi_G .
\end{equation}

Fix a spin configuration $(s_v)$. By \eqref{eq:constraint} the
unique assignment contributing to the constant term is
$\eta_{e,v}=s_v$ at every incidence. Its weight is
\[
 \prod_{v\in\Lambda}(ty^3)^{s_v}
 \prod_{\{v,w\}\in E_G}y^{-s_vs_w}
 =t^{|S|}y^{3|S|-e_G(S)} .
\]
This also covers isolated vertices, at which either spin value
gives exponent zero. Summing over the spins and using
\eqref{eq:Qdef} proves \eqref{eq:trace}.

Finally, $\delta_v\mathbf z^{\mathbf r}=r_v\mathbf z^{\mathbf r}$.
On the integer interval $[-d_v,d_v]$ the polynomial
\[
 \Pi_v(X)=\prod_{j=1}^{d_v}\left(1-\frac{X^2}{j^2}\right)
\]
takes the value one at zero and vanishes at every other integer.
For $d_v=0$ the empty product is one. The commuting operators
$\Pi_v(\delta_v)$ therefore satisfy
$\prod_v \Pi_v(\delta_v)\Phi_G=\CT_{\mathbf z}\Phi_G$.
Together with \eqref{eq:Qct} and \eqref{eq:trace} this proves
\eqref{eq:vertex-projector}.
\end{proof}

Since the trace is independent of $\mathbf z$, we can set all $z_v=1$
in the sum of its Laurent polynomial conjugates. This gives the
explicit formula
\begin{equation}\label{eq:explicitQ}
 \begin{split}
 Q_G(t,y)=\frac{1}{7^V}\sum_{\mathbf j\in\{0,\ldots,6\}^{\Lambda}}
 &\prod_{v\in\Lambda}(1+ty^3\zeta^{-d_vj_v})\\
 &{}\times\prod_{\{v,w\}\in E_G}
  (1+\zeta^{j_v}+\zeta^{j_w}+y^{-1}\zeta^{j_v+j_w}).
 \end{split}
\end{equation}
In \eqref{eq:Qdef} we have $0\leq e_G(S)\leq3|S|$. Hence the
projection has eliminated all negative powers of $y$ together with
the auxiliary variables and the seventh roots of unity. In particular,
$Q_G\in\Z[t,y]$ and $Q_G(0,y)=1$.

\subsection{Cyclic Picard--Vessiot extensions and cyclotomic norms}
\label{sec:cyclo}

We now differentiate with respect to the fugacity, keeping $y$ fixed.
Let $E=\Q(y)$ and let $Q\in E[t]$ satisfy $Q(0,y)=1$. Define
\begin{equation}\label{eq:Hdef}
 D=t\partial_t,\qquad H_m[Q](y)=[t^m]\frac{DQ}{Q},\qquad
 \log Q(t,y)=\sum_{m\geq1}\frac{H_m[Q](y)}{m}t^m .
\end{equation}
On the torus, $D\log Q_V$ gives the mean number of minus spins
for $t>0$ and $0<y\leq1$. We seek its coefficient of
order $m$ directly from $Q_V$.

Consider first $m=2$ and suppress $y$ in the notation. If
$Q(t)=1+at+bt^2+\cdots$, then
\[
 Q(t)Q(-t)=1+(2b-a^2)t^2+O(t^4).
\]
Taking the logarithm of the product leaves the coefficient of
$t^2$ unchanged. In $\log Q(t)+\log Q(-t)$ this coefficient is
$2[t^2]\log Q(t)=H_2[Q]$. For general $m$ we replace the two signs
of $t$ by the $m$ rotations that leave $t^m$ fixed.

Fix $m\geq1$ and let $\overline E$ be an algebraic closure of $E$.
On the differential field $\overline E(t^m)$ with $D(t^m)=mt^m$,
consider the rank-one equation
\begin{equation}\label{eq:cyclic-system}
 DY=Y.
\end{equation}
A fundamental solution is $Y=t$, since $Dt=t$. The generated field
$\overline E(t)$ has the same constants $\overline E$ as the base.
The $m$ substitutions $t\mapsto\zeta_m^jt$, $0\leq j<m$, for a
primitive $m$th root $\zeta_m$, commute with $D$ and fix $t^m$.
The degree is at most $m$ because $t$ satisfies $X^m-t^m=0$ over
the base. Thus the Picard--Vessiot extension
$\overline E(t)/\overline E(t^m)$ has cyclic differential Galois
group of order $m$. Its norm of $Q$ is
\begin{equation}\label{eq:cyclic-norm}
 \Nm_{\overline E(t)/\overline E(t^m)} Q(t,y)
 =\prod_{j=0}^{m-1}Q(\zeta_m^jt,y).
\end{equation}
The product on the right is the one-variable case of
$\operatorname{CycRes}(Q;m)$ in ref.~\cite[arXiv version, eq.~(1.4)]{ForsgardEtAl}.
Here the order $m$ is set by the coefficient we wish to extract.
It is independent of the coordination number of the lattice.
The group fixes all roots of unity and acts on $t$. To express the
same product over $E$ we now group its factors by the exact orders
of the roots of unity. The Galois groups of the resulting cyclotomic
extensions fix $t$ and act on the roots of unity.

\begin{theorem}[Cyclotomic norm extraction]\label{thm:cyclo}
For $m\geq1$ let $\zeta_d$ be a primitive $d$th root of unity for
each $d\mid m$, and set
\begin{equation}\label{eq:Cm}
 \mathscr C_m[Q](t,y)=
 \prod_{d\mid m}\Nm_{E(t)(\zeta_d)/E(t)}Q(\zeta_dt,y).
\end{equation}
Then
\begin{equation}\label{eq:cyclo}
 \log\mathscr C_m[Q](t,y)=
 \sum_{r\geq1}\frac{H_{rm}[Q](y)}{r}t^{rm},\qquad
 H_m[Q](y)=[t^m]\mathscr C_m[Q](t,y).
\end{equation}
\end{theorem}

\begin{proof}
Fix $d\mid m$. The $d$th cyclotomic polynomial is irreducible
over $\Q$~\cite[lemma~5.9 and theorem~5.10]{MilneFT} and remains so
over $E(t)=\Q(y,t)$. Indeed, a $\Q$-basis of $\Q(\zeta_d)$ remains
linearly independent over $\Q(y,t)$, as is seen by clearing
denominators in a linear relation and comparing coefficients of
$y^it^j$. Consequently
\begin{equation}
 \Gal(E(t)(\zeta_d)/E(t))\cong(\Z/d\Z)^\times .
\end{equation}
The conjugates of $\zeta_d$ are precisely the roots of unity of
order $d$. Partitioning the $m$th roots of unity by their exact
orders therefore gives
\begin{equation}\label{eq:allroots}
 \mathscr C_m[Q](t,y)
 =\prod_{d\mid m}\prod_{a\in(\Z/d\Z)^\times}Q(\zeta_d^at,y)
 =\prod_{j=0}^{m-1}Q(\zeta_m^jt,y).
\end{equation}
This is the norm in \eqref{eq:cyclic-norm}. The divisor $d=1$
contributes $Q(t,y)$, including when $m=1$. For $Q=Q_G$ the
argument applies even if $7\mid m$, since the trace in
\eqref{eq:trace} has already given $Q_G\in\Z[t,y]$.

As $D$ commutes with the substitutions $t\mapsto\zeta_m^jt$, the
logarithmic derivative of the norm is the trace of the logarithmic
derivative. By \eqref{eq:Hdef} and \eqref{eq:allroots},
\begin{align}
 \frac{D\mathscr C_m[Q]}{\mathscr C_m[Q]}
 &=\Tr_{\overline E(t)/\overline E(t^m)}\!\left(\frac{DQ}{Q}\right)
   \notag\\
 &=\sum_{s\geq1}H_s[Q](y)t^s\sum_{j=0}^{m-1}\zeta_m^{js}\notag\\
 &=m\sum_{r\geq1}H_{rm}[Q](y)t^{rm}.
\end{align}
The inner sum vanishes unless $m\mid s$, in which case it equals $m$.
Since $\mathscr C_m[Q](0,y)=1$, its formal logarithm has zero
constant term. Inverting $D$ on $t\overline E[[t]]$ divides the
coefficient of $t^{rm}$ by $rm$, proving the first identity in
\eqref{eq:cyclo}. The logarithm contains only positive powers of
$t^m$, so exponentiation gives
\begin{equation*}
 \mathscr C_m[Q]=1+H_m[Q](y)t^m+O(t^{2m}),
\end{equation*}
which proves the second.
\end{proof}

The coefficient in \eqref{eq:cyclo} has a direct finite expression.
Write $Q_j(y)=[t^j]Q(t,y)$ and set $Q_j=0$ above the degree of $Q$.
Since the factors of \eqref{eq:allroots} contain only nonnegative
powers of $t$, we may truncate each one modulo $t^{m+1}$, giving
\begin{equation}
 H_m[Q](y)=[t^m]\prod_{j=0}^{m-1}
   \left(\sum_{s=0}^{m}Q_s(y)\zeta_m^{js}t^s\right).
\end{equation}
For $Q=Q_G$ the preceding trace supplies all the $Q_s$. At a fixed
order $m$ the product needs neither the zeros of $Q_G$ nor any
$H_s[Q_G]$ with $s<m$. It also applies when $m>V$, since several
factors of the product may contribute positive powers of $t$.

For $Q\in\Z[t,y]$ this formula already gives integrality. The product
in \eqref{eq:allroots} belongs to $\Z[\zeta_m][t,y]$. Every
automorphism of $\Q(\zeta_m)/\Q$ permutes the factors, so each
coefficient in $t,y$ is a rational algebraic integer. Also, replacing
$t$ by $\zeta_m t$ permutes the factors cyclically. Consequently
\begin{equation*}
 \mathscr C_m[Q](t,y)\in\Z[y][t^m],\qquad H_m[Q](y)\in\Z[y].
\end{equation*}
In particular, the polynomial identity holds before any specialization
of $y$. Evaluation at any integer $M$ commutes with the product and
coefficient extraction,
\begin{equation*}
 H_m[Q](M)=[t^m]\mathscr C_m[Q](t,M)
          =[t^m]\prod_{j=0}^{m-1}Q(\zeta_m^jt,M).
\end{equation*}
Appendix~\ref{app:finite-lattice} derives the equivalent recursion
for consecutive orders.

\subsection{Volume independence of the coefficients at fixed order}
\label{sec:stabilization}

We prove volume independence by expressing the mean fraction of
minus spins on the torus as the probability of a minus spin at a
single vertex. In the recursion below, each step away from this vertex
introduces a factor of $t$. Consequently only vertices within
$m-1$ steps can affect the coefficient of $t^m$. For related
expansions of inverse power sums over connected supports, see
Patel and Regts~\cite[arXiv version, eq.~(15)]{PatelRegts} and
Liu, Sinclair and
Srivastava~\cite[arXiv version, eq.~(13)]{LiuSinclairSrivastava}.

Allow the magnetic fugacity to vary from vertex to vertex. Denote
the vertex fugacities by $\mathbf t=(t_i)_{i\in\Lambda}$ and write
\begin{equation}\label{eq:vertex-fugacity}
 Q_G(\mathbf t,y)=
 \sum_{S\subseteq\Lambda} y^{3|S|-e_G(S)}\prod_{i\in S}t_i,\qquad
 \theta_i=t_i\partial_{t_i}.
\end{equation}
We use the lattice-gas representation~\cite{LeeYang}, with the
convention that a vertex $i$ is occupied precisely when $\sigma_i=-1$.
Write $\omega_i=t_i y^3$ for its activity and
$q=y^{-1}$ for the pair Boltzmann factor of two occupied
neighbours. The lattice-gas partition function is then
\begin{equation}
 P_G(\boldsymbol{\omega})=
 \sum_{S\subseteq\Lambda}q^{e_G(S)}\prod_{i\in S}\omega_i
 =Q_G(\mathbf t,y).
\end{equation}
Initially $t_i=t$ for all $i$. When we delete an occupied neighbour
of $i$, the interaction along the corresponding edge multiplies
$\omega_i$ by $q$. We perform these shifts one edge at a time.
All the activities needed below have the form
\begin{equation}\label{eq:shifted-activities}
 \omega_i=ty^3q^{p_i},\qquad p_i\geq0 ,
\end{equation}
where $p_i$ counts the deleted neighbours of $i$ whose contribution
has already been included in $\omega_i$. For these activities
$P_G$ has constant term one as a polynomial in $t$.

For a vertex $v$ define the occupation ratio $\mathcal R_v$ as the
ratio of the contribution to $P_G$ with $v$ occupied to that
with $v$ unoccupied. Order its neighbours as
$w_1,\ldots,w_{d_v}$, and let $G-v$ denote the induced graph on
the remaining vertices. Write $\boldsymbol{\omega}^{(i)}$ for the
activities on $G-v$ with $\omega_{w_j}$ multiplied by $q$ for
$j<i$ and all other activities unchanged. Separating the two spin
values at $v$ gives the vertex deletion identity used by Scott and
Sokal~\cite[eq.~(3.3)]{ScottSokal} and the corresponding ratio,
\begin{align}
 P_G(\boldsymbol{\omega})
 &=P_{G-v}(\boldsymbol{\omega}^{(1)})
   +\omega_v P_{G-v}(\boldsymbol{\omega}^{(d_v+1)}),\notag\\
 \mathcal R_v&=\omega_v
 \frac{P_{G-v}(\boldsymbol{\omega}^{(d_v+1)})}
      {P_{G-v}(\boldsymbol{\omega}^{(1)})}.
 \label{eq:vertex-split}
\end{align}
The ratio $\mathcal R_v$ has positive order in $t$. In the quotient on the
second line change the neighbouring activities one at a time.
Let $\mathcal R_{w_i}^{(i)}$ be the occupation ratio at $w_i$
on $G-v$ with activities $\boldsymbol{\omega}^{(i)}$. In passing from
$\boldsymbol{\omega}^{(i)}$ to $\boldsymbol{\omega}^{(i+1)}$ only the
occupied contribution at $w_i$ is multiplied by $q$. Consequently
\begin{equation*}
 \frac{P_{G-v}(\boldsymbol{\omega}^{(i+1)})}
      {P_{G-v}(\boldsymbol{\omega}^{(i)})}
 =\frac{1+q\mathcal R_{w_i}^{(i)}}{1+\mathcal R_{w_i}^{(i)}} .
\end{equation*}
Multiplication gives a telescoping product and hence the recursion
for the occupation ratio~\cite[eqs.~(3.10)--(3.13)]{ScottSokal},
\begin{equation}\label{eq:vertex-ratio}
 \mathcal R_v=\omega_v\prod_{i=1}^{d_v}
            \frac{1+q\mathcal R_{w_i}^{(i)}}{1+\mathcal R_{w_i}^{(i)}} .
\end{equation}
Although Scott and Sokal study repulsive interactions, this identity
is algebraic and holds also for $q>1$. All quotients are defined in
$E[[t]]$ because the denominators are
units. The formula terminates on an isolated vertex with
$\mathcal R_v=\omega_v$. It holds for any ordering of the neighbours.

By \eqref{eq:vertex-fugacity}, $\theta_v Q_G$ selects the terms in
which $v$ is occupied. Dividing by $Q_G$ gives $\mathcal R_v/(1+\mathcal R_v)$. On
setting $t_i=t$ the operator $\sum_i\theta_i$ induces $D$, and on a
torus translation invariance makes the contributions of all vertices equal.
For any fixed vertex $o$ we therefore obtain
\begin{equation}\label{eq:torus-ratio}
 \frac{1}{V}\frac{DQ_V(t,y)}{Q_V(t,y)}
 =\left.\frac{\theta_o Q_V(\mathbf t,y)}{Q_V(\mathbf t,y)}
   \right|_{t_i=t}
 =\frac{\mathcal R_o}{1+\mathcal R_o} .
\end{equation}

\begin{lemma}[Volume independence on the torus]\label{lem:stabilize}
For each $m\geq1$, $V^{-1}H_m[Q_V](y)$ is the same on all periodic
cubes with $L>2m$. It is determined by the induced graph at distance
at most $m-1$ from $o$.
\end{lemma}

\begin{proof}
Let $B_\ell(G,v)$ denote the subgraph induced by the vertices at
distance at most $\ell$ from $v$, with their activities
\eqref{eq:shifted-activities}. We prove by induction on $m$ that
$B_{m-1}(G,v)$ determines $\mathcal R_v$ modulo $t^{m+1}$.
For $m=1$, each factor in the product in \eqref{eq:vertex-ratio}
has constant term one, so $\mathcal R_v=\omega_v+O(t^2)$.

Suppose $m\geq2$ and fix an ordering of the neighbours of $v$.
For each $i$, the ball $B_{m-1}(G,v)$ determines
$B_{m-2}(G-v,w_i)$. Indeed, every path of length at most $m-2$
from $w_i$ in $G-v$ lies in the original ball, as one sees by
prepending the edge $\{v,w_i\}$. The shifts in
$\boldsymbol{\omega}^{(i)}$ are also determined, since they affect
only the preceding neighbours of $v$.

By the induction hypothesis each $\mathcal R_{w_i}^{(i)}$ is
therefore determined modulo $t^m$. The same holds for each
factor of the product in \eqref{eq:vertex-ratio}, since its
denominator has constant term one. Multiplication by
$\omega_v=ty^3q^{p_v}$ determines $\mathcal R_v$ modulo
$t^{m+1}$, completing the induction.

On the torus all initial activities equal $ty^3$. Paths from $o$ lift
to paths from the origin in $\Z^3$. In the lattice ball of radius
$m-1$, coordinate differences have absolute value at most $2m-2<L-1$,
so reduction modulo $L$ neither identifies vertices nor adds edges.
Thus the rooted balls on all such tori are isomorphic with their
activities. They determine the same $\mathcal R_o$ modulo $t^{m+1}$.
By \eqref{eq:torus-ratio} they therefore give the same coefficient
\[
 \frac1V H_m[Q_V](y)=[t^m]\frac{\mathcal R_o}{1+\mathcal R_o}.
 \qedhere
\]
\end{proof}

\subsection{The normalized Newton sums}

We define the normalized Newton sums and the corresponding formal
series by
\begin{equation}\label{eq:newton}
 G_m(y)=-\frac1V H_m[Q_V](y)\quad (L>2m),\qquad
 f(t,y)=-\sum_{m\geq1}\frac{G_m(y)}m t^m .
\end{equation}
Thus the coefficient in \eqref{eq:model-extract} is $-G_m(y)$
for $L>2m$. To see the origin of the sign, write
$Q_V(t,y)=\prod_{j=1}^V(1-t/r_j)$ over a splitting field, with
the roots $r_j$ counted with multiplicity. Taking the logarithmic
derivative gives
\begin{equation}\label{eq:finite-newton}
 \frac{t\partial_t Q_V}{Q_V}
 =-\sum_{j=1}^V\frac{t/r_j}{1-t/r_j}
 =-\sum_{m\geq1}t^m\sum_{j=1}^V r_j^{-m}.
\end{equation}
On the torus $S$ and $\Lambda_L\setminus S$ have the same edge
boundary. By \eqref{eq:model-reversal}, $Q_V(t,y)=t^VQ_V(t^{-1},y)$,
so inversion permutes the roots with their multiplicities. Consequently
\begin{equation}
 G_m(y)=\frac1V\sum_{j=1}^V r_j^{-m}
       =\frac1V\sum_{j=1}^V r_j^m,\qquad L>2m .
 \label{eq:bulk-powers}
\end{equation}
By \eqref{eq:Hdef} and lemma~\ref{lem:stabilize}, $f$ is
the coefficientwise limit of $V^{-1}\log Q_V$.

The factor $1/V$ in \eqref{eq:newton} might seem to introduce
denominators into $G_m(y)$. Translation invariance allows us to
cancel it before extracting the coefficient.

\begin{proposition}[Integrality of the normalized Newton sums]\label{prop:Gint}
For every $m\geq1$,
\begin{equation}\label{eq:Gint}
 G_m(y)\in\Z[y],\qquad \deg G_m\leq 3m .
\end{equation}
\end{proposition}

\begin{proof}
Fix $L>2m$ and a vertex $o$. Put
\[
 Q_{V,o}(t,y)=
 \left.\theta_o Q_V(\mathbf t,y)\right|_{t_i=t}
 =\sum_{S\ni o}t^{|S|}y^{3|S|-e_G(S)}.
\]
Translation invariance gives $DQ_V=VQ_{V,o}$. Since
$Q_{V,o}$ and $Q_V-1$ are both divisible by $t$, the geometric
expansion of $Q_V^{-1}$ in \eqref{eq:torus-ratio} gives
\[
 G_m(y)=-[t^m]\frac{Q_{V,o}}{Q_V}
       =-\sum_{j=0}^{m-1}(-1)^j[t^m]Q_{V,o}(Q_V-1)^j .
\]
Every summand belongs to $\Z[y]$. By \eqref{eq:Qdef}, the
coefficient of $t^s$ in either factor has degree at most $3s$
in $y$. In each product contributing to $[t^m]$ the orders
in $t$ sum to $m$, so the degree in $y$ is at most $3m$.
\end{proof}

Combining the trace and norm formulas, we obtain the normalized
Newton sums through order $N$. For $1\le m\le N$ and $L>2N$,
\begin{equation}\label{eq:bulk-galois}
 \begin{aligned}
 Q_V(t,y)&=7^{-V}\Tr_{L_G/E_G^*}\Phi_G(t,y,\mathbf z),\\
 G_m(y)&=-\frac1V[t^m]\mathscr C_m[Q_V](t,y)\\
       &=-\frac1V[t^m]\prod_{d\mid m}
      \Nm_{E(t)(\zeta_d)/E(t)} Q_V(\zeta_dt,y).
 \end{aligned}
\end{equation}
The division by $V$ is exact in $\Z[y]$ by proposition~\ref{prop:Gint}.
In section~\ref{sec:coefficient-reconstruction} we use spin reversal
to pass from these normalized Newton sums to the polynomials $\Pal_n(y)$.

\section{Exact determination of the expansion coefficients to all orders}
\label{sec:coefficient-reconstruction}

In section~\ref{sec:galois-construction} we obtained the high-field
expansion. To study the free energy at zero field we introduce a
variable invariant under spin reversal. We will show how the Newton
sums determine the polynomials with integer coefficients that
enter the new expansion.

\subsection{Quadratic Galois descent and the two generating functions}
\label{sec:descent}

Consider a periodic cube $\Lambda_L$ with $V=L^3$. Reversing all
the spins replaces the set $S$ of minus spins by its complement.
The two sets have the same edge boundary, so the exponent of $y$
in \eqref{eq:normalized-partition-function} satisfies
\begin{equation}
 p_G(S)=3|S|-e_G(S)=\tfrac12|\partial_G S|=p_G(\Lambda_L\setminus S).
\end{equation}
The empty set and the full cube both have exponent zero. Thus
$Q_V$ is monic of degree $V$ in $t$ and has constant term one.
As in section~\ref{sec:model}, spin reversal gives
\begin{equation}\label{eq:reciprocity}
 Q_V(t,y)=t^VQ_V(t^{-1},y).
\end{equation}

For independent spins we have $Q_V(t,1)=(1+t)^V$. This polynomial
satisfies the same identity. The ratio $Q_V(t,y)/(1+t)^V$ is
therefore invariant under $t\mapsto t^{-1}$.

As in section~\ref{sec:cyclo}, let $E=\Q(y)$. Denote by $\sigma$
the automorphism of $E(t)$ that fixes $E$ and sends $t$ to $t^{-1}$.
The action of $\sigma$ is particularly simple in the variable
$u=(1-t)/(1+t)$, since $\sigma(u)=-u$. It follows that
\[
 s=\frac{1-u^2}{4}=\frac{t}{(1+t)^2}
\]
is invariant. We have chosen the factor $1/4$ so that
$s=t+O(t^2)$ at $t=0$.

To see how the temperature enters, consider the term of first
order in $s$. There are $V$ ways of reversing a single spin,
each with relative weight $ty^3$. Thus $Q_V(t,y)=1+Vty^3+O(t^2)$.
Since $s$ and $t$ agree to first order,
\begin{equation}\label{eq:one-spin-normalization}
 [s]\left(-\frac1V\log\frac{Q_V(t,y)}{(1+t)^V}\right)=1-y^3 .
\end{equation}
The coefficient $1-y^3$ has a simple zero at $y=1$. This suggests
absorbing a factor of $1-y$ into the expansion variable. We put
\begin{equation}\label{eq:magnetic-coordinates}
 \xi=(1-y)s=\frac{(1-y)t}{(1+t)^2},\qquad
 \xi_0=\left.\xi\right|_{h=0}=\frac{1-y}{4}.
\end{equation}
The zero-field value $\xi_0$ still depends on the temperature.
The variables $s$ and $\xi$ generate the same field over $E$.
Theorem~\ref{thm:integrality} will justify our choice of $\xi$ at
every order. In the expansion of $-V^{-1}\log[Q_V(t,y)/(1+t)^V]$,
the coefficient of $s^n$ is divisible by $(1-y)^n$ in $\Q[y]$
for $L>2n$.

The operator $D=t\partial_t$ used in section~\ref{sec:cyclo}
commutes with rotations of $t$. Under inversion the chain rule
gives $D\sigma=-\sigma D$, so $D$ takes an invariant function
to one that changes sign. To differentiate within the invariant
field we differentiate with respect to $\xi$ at fixed $y$. From
\eqref{eq:magnetic-coordinates},
\begin{equation}\label{eq:magnetic-derivation}
 \partial_t\xi=\frac{(1-y)(1-t)}{(1+t)^3},\qquad
 \partial_\xi=\frac{(1+t)^3}{(1-y)(1-t)}\,\partial_t .
\end{equation}
This derivation commutes with $\sigma$. Indeed,
$\partial_\xi\sigma$ and $\sigma\partial_\xi$ agree on $E$ and
both send $t$ to $-(1+t)^3/((1-y)t^2(1-t))$.

The fixed field consists of the rational functions of $t$ over
$E$ that are unchanged by spin reversal. The following theorem
shows that every such function can be written as a rational
function of $\xi$.

\begin{theorem}[Fixed field of spin reversal]\label{thm:fixed}
With the derivation \eqref{eq:magnetic-derivation}, we have
\begin{equation}\label{eq:fixed}
 E(t)^{\langle\sigma\rangle}=E(\xi),\qquad
 [E(t):E(\xi)]=2,\qquad \Gal(E(t)/E(\xi))\cong\mathsf C_2.
\end{equation}
Here $\mathsf C_2$ is the cyclic group of order two.
The element $u$ satisfies
\begin{equation}\label{eq:anti}
 \sigma(u)=-u,\qquad u^2=1-\frac{4\xi}{1-y},\qquad
 E(t)=E(\xi)\left(\sqrt{1-\frac{4\xi}{1-y}}\right).
\end{equation}
The field $E(t)$ is a Picard--Vessiot extension of $E(\xi)$ for
the linear differential equation
\begin{equation}\label{eq:magnetic-pv}
 \partial_\xi u=-\frac{2}{1-y-4\xi}\,u .
\end{equation}
Its field of constants is $E$ and its differential Galois group is
generated by $\sigma$.
\end{theorem}
\begin{proof}
By \eqref{eq:magnetic-coordinates}, $\sigma$ fixes $\xi$.
Clearing the denominator in the expression for $\xi$ gives
\begin{equation}
 \xi t^2+(2\xi+y-1)t+\xi=0.
\end{equation}
Hence $[E(t):E(\xi)]\leq2$. Since $\sigma$ is a nontrivial
automorphism over $E(\xi)$, equality holds. The two roots are
$t$ and $t^{-1}$, interchanged by $\sigma$. The fundamental
theorem of Galois theory~\cite[theorem~3.17]{MilneFT} now gives
\eqref{eq:fixed}. The identities $t=(1-u)/(1+u)$ and
$(1-y)u^2=1-y-4\xi$ give \eqref{eq:anti}.

Differentiating the latter identity at fixed $y$ gives
$2(1-y)u\,\partial_\xi u=-4$, which proves \eqref{eq:magnetic-pv}.
The nonzero solution $u$ generates $E(t)$ over $E(\xi)$.
By \eqref{eq:magnetic-derivation}, $\partial_\xi$ is a nonzero
rational multiple of $\partial_t$. Its constants in $E(t)$ are
therefore exactly $E$. This proves the Picard--Vessiot
assertion~\cite[definition~2.18]{CrespoHajtoMohseni2021}.

Both field automorphisms commute with $\partial_\xi$. They act
on the solution $u$ by multiplication by $1$ and $-1$,
respectively. These are the only possibilities even after extension
of the constants to $\overline E$, since $u^2$ is fixed and the
two substitutions $t\mapsto t^{\pm1}$ remain distinct.
\end{proof}

For the ratio to the partition polynomial of independent spins,
\eqref{eq:reciprocity} and theorem~\ref{thm:fixed} give
\begin{equation}\label{eq:invariant-ratio}
 R_V=\frac{Q_V(t,y)}{(1+t)^V},\qquad
 \sigma(R_V)=R_V,\qquad R_V\in E(\xi).
\end{equation}
To expand it at $\xi=0$ we choose the branch with $u(0)=1$,
which corresponds to $t=0$. The other branch gives the same
quotient. In terms of the reduced magnetic field $h$, we have
$t=e^{-2h}$ and hence
\begin{equation}
 u=\tanh h,\qquad \xi=\xi_0\sech^2 h .
\end{equation}
For $0<y<1$, opposite values $h$ and $-h$ of the reduced magnetic
field give the same value of $\xi$ in the interval $0<\xi\leq \xi_0$.
The two branches meet at $h=0$, where
$\xi=\xi_0$. The inverse change of variable is singular there, as one
sees from \eqref{eq:magnetic-derivation}. Our argument so far
takes place in the rational function field and requires no
evaluation of $\partial_\xi$ at $t=1$. At $y=1$ we have $\xi=0$
for every real $h$ and use $Q_V(t,1)=(1+t)^V$ directly.

The map $t\mapsto\xi$ identifies a zero $r_j$ of $Q_V$ with
its reciprocal. We call this identification
\emph{folding}. For $r_j\ne-1$ the reciprocal of their common
image is
\[
 \Omega_j=\frac{(1+r_j)^2}{(1-y)r_j}
         =\frac{2+r_j+r_j^{-1}}{1-y}.
\]
The last expression extends to $r_j=-1$ with value zero.

We can sum powers of the $\Omega_j$ without determining the
individual zeros. In the algebra of polynomials in $Z$ modulo
$Q_V(Z,y)$, the classes of $1,Z,\ldots,Z^{V-1}$ form a basis.
Multiplication by $Z$ is a linear map on this $V$-dimensional
space. Its eigenvalues are the zeros $r_j$ of $Q_V$. For any
$g\in E(Z)$ regular at these zeros, the trace and determinant of
multiplication by $g(Z)$ are respectively the sum and product
of the values $g(r_j)$, counted with
multiplicity~\cite[arXiv version, eqs.~(1.2) and~(1.3)]{CoxEigenvalue}.

\begin{theorem}[Folded norm and trace]\label{thm:fold}
Let $Z$ also denote the class of the indeterminate in the finite
$E$-algebra
\begin{equation}
 A_V=E[Z]/(Q_V(Z,y)),\qquad
 \Omega=\frac{2+Z+Z^{-1}}{1-y}\in A_V.
\end{equation}
Since $Q_V(0,y)=1$, the polynomials $Z$ and $Q_V(Z,y)$
are relatively prime, so $Z$ is invertible in $A_V$. For $a\in A_V$,
the norm $\Nm(a)$ and trace $\Tr(a)$ are the determinant and trace
of the $E$-linear map $b\mapsto ab$. Extending scalars to $E(\xi)$
when necessary, we have
\begin{equation}\label{eq:fold}
 \begin{aligned}
 \Nm_{A_V\otimes_E E(\xi)/E(\xi)}(1-\xi\Omega)
      &=\frac{Q_V(t,y)^2}{(1+t)^{2V}},\\
 \Pal_{V,n}(y)&:=\frac{1}{2V}\Tr_{A_V/E}(\Omega^n)
   =\frac{1}{2V}\sum_{j=1}^{V}\Omega_j^n ,
 \end{aligned}
\end{equation}
where $\Omega_j=(2+r_j+r_j^{-1})/(1-y)$ and $r_j$ runs through the
roots of $Q_V$ with multiplicity. Define
\begin{align}
 \calF_V(\xi,y)&=-\frac1{2V}\log\Nm(1-\xi\Omega),\label{eq:Fnorm}\\
 \calB_V(\xi,y)&=\frac1{2V}\Tr\left(\frac{\xi\Omega}{1-\xi\Omega}\right).\label{eq:Bresolvent}
\end{align}
Their formal expansions at $\xi=0$ satisfy
\begin{equation}\label{eq:foldseries}
 \calF_V=\sum_{n\ge1}\frac{\Pal_{V,n}}{n}\xi^n,\qquad
 \calB_V=\sum_{n\ge1}\Pal_{V,n}\xi^n=\xi\partial_\xi\calF_V ,
\end{equation}
and, after substitution of $\xi=(1-y)t/(1+t)^2$,
\begin{equation}\label{eq:fold-log}
 \frac{1}{V}\log Q_V(t,y)=\log(1+t)-\calF_V(\xi,y).
\end{equation}
\end{theorem}
\begin{proof}
Factor $Q_V(Z,y)=\prod_i P_i(Z)^{e_i}$ over $E$, where the $P_i$
are distinct monic irreducible polynomials. Write $L_i=E[Z]/(P_i)$
and let $a_i$ be the image of $a\in A_V$ in $L_i$. By the Chinese
remainder theorem it suffices to consider multiplication by $a$
on each factor $E[Z]/(P_i^{e_i})$.

Multiplication by $a$ preserves the powers of the ideal $(P_i)$.
For $0\leq j<e_i$, multiplication by $P_i^j$ identifies $L_i$
with $(P_i^j)/(P_i^{j+1})$. On this quotient $a$ acts by
multiplication by $a_i$. In a basis adapted to these ideals, the
matrix is therefore block triangular with $e_i$ identical diagonal
blocks. Taking the determinant and the trace gives
\begin{align}
 \Nm_{A_V/E}(a)&=\prod_i\Nm_{L_i/E}(a_i)^{e_i},\\
 \Tr_{A_V/E}(a)&=\sum_i e_i\Tr_{L_i/E}(a_i).
\end{align}
The embeddings of $L_i$ into a splitting field send the class of
$Z$ to the distinct roots of $P_i$. The field norm and trace
are the product and sum over these embeddings~\cite[remark~5.47]{MilneFT}.
Thus each zero of $Q_V$ occurs with its full multiplicity.
Taking $a=\Omega^n$ gives the trace formula in \eqref{eq:fold}.

By \eqref{eq:reciprocity} we have
\begin{equation}
 Q_V(t,y)=\prod_{j=1}^{V}(1-t/r_j),\qquad
 \{r_1,\ldots,r_V\}=\{r_1^{-1},\ldots,r_V^{-1}\}
\end{equation}
as multisets. Let $F$ be a splitting field of $Q_V$ over $E$.
The involution $\sigma$ extends to $F(t)$ by fixing $F$. The
extension $F(t)/F(\xi)$ still has degree two, since $t$ satisfies
the same quadratic equation and $\sigma(t)\ne t$. Its norm
multiplies the values at $t$ and $t^{-1}$. Applied to a single
factor of $R_V$, it gives
\begin{align}
 \Nm_{F(t)/F(\xi)}\!\left(\frac{1-t/r_j}{1+t}\right)
 &=\frac{1-t/r_j}{1+t}\,\frac{t-r_j^{-1}}{1+t}\notag\\
 &=-r_j^{-1}\frac{(1-t/r_j)(1-tr_j)}{(1+t)^2}
 =-r_j^{-1}(1-\xi\Omega_j).
\end{align}
Since $Q_V$ is monic, $\prod_j(-r_j^{-1})=1$. Multiplying over
$j$ and using \eqref{eq:invariant-ratio}, we obtain
\begin{equation}
 R_V^2=\Nm_{F(t)/F(\xi)}(R_V)
 =\prod_{j=1}^V(1-\xi\Omega_j)
 =\Nm_{A_V\otimes_E E(\xi)/E(\xi)}(1-\xi\Omega).
\end{equation}
The quadratic norm accounts for the two signs of the field.
The norm on the right counts all $V$ zeros with their multiplicities,
including those fixed by inversion. In particular, if $V$ is odd,
\eqref{eq:reciprocity} implies
$Q_V(-1,y)=0$. Each occurrence of $r_j=-1$ gives $\Omega_j=0$
and hence contributes a factor of one to the norm.

We extend $\partial_\xi$ by fixing $A_V$. The logarithmic derivative
of the product in \eqref{eq:fold} is then a trace,
\begin{align}
 -\partial_\xi\log\Nm(1-\xi\Omega)
 &=\sum_{j=1}^V\frac{\Omega_j}{1-\xi\Omega_j}
 =\Tr\!\left(\frac{\Omega}{1-\xi\Omega}\right)\notag\\
 &=\sum_{n\ge1}\xi^{n-1}\Tr(\Omega^n).
\end{align}
For the last equality we expanded $(1-\xi\Omega)^{-1}$ as a
geometric series in $A_V[[\xi]]$. The norm equals one at $\xi=0$,
so the logarithm has zero constant term. Integration coefficient by
coefficient in $E[[\xi]]$ yields
\begin{equation}\label{eq:trace-log}
 -\log\Nm(1-\xi\Omega)
 =-\sum_{j=1}^V\log(1-\xi\Omega_j)
 =\sum_{n\ge1}\frac{\xi^n}{n}\Tr(\Omega^n).
\end{equation}
Dividing by $2V$ gives the expansion of $\calF_V$ in
\eqref{eq:foldseries}. Applying $\xi\partial_\xi$ gives that of
$\calB_V$. Equivalently,
\begin{equation}
 \calF_V(\xi,y)=\int_0^\xi\frac{\calB_V(s,y)}{s}\,ds,\qquad
 \calF_V(0,y)=0 .
\end{equation}
Since $\calB_V(0,y)=0$, the integrand is regular at the origin.
On substituting $\xi=(1-y)t/(1+t)^2$ in the norm formula, we find
\[
 -2V\calF_V(\xi,y)=2\log Q_V(t,y)-2V\log(1+t).
\]
All three series have zero constant term. The square in
\eqref{eq:fold} accounts for the factor of two on the right,
and division by $2V$ gives \eqref{eq:fold-log}.
\end{proof}

\subsection{The moment transform}

By \eqref{eq:fold}, $2\Pal_{V,n}$ is the normalized power sum
$V^{-1}\sum_{j=1}^V\Omega_j^n$. For $0<y<1$ we will see in
section~\ref{sec:physical-moments} that $2\xi_0^n \Pal_{V,n}(y)$
is the $n$th moment of a probability measure on $[0,1]$.

Since $(1-y)\Omega_j=2+r_j+r_j^{-1}$, the expansion of
$(1-y)^n\Omega_j^n$ involves powers of $r_j$ with exponents
between $-n$ and $n$. By spin reversal, the sums of the positive
and negative powers of a given order agree. For $L>2n$ we can
therefore express $\Pal_{V,n}$ in terms of the first $n$ normalized
Newton sums $G_m(y)$ of section~\ref{sec:galois-construction}.
We derive the inverse transformation in the proof of
theorem~\ref{thm:pressure-uniqueness}.

\begin{theorem}[Moment transform]\label{thm:moment}
For every $n\ge1$ the value of $\Pal_{V,n}$ is independent of $L$ once
$L>2n$. Its stable value $\Pal_n(y)\in\Q(y)$ is determined by
\begin{equation}\label{eq:moment}
 (1-y)^n \Pal_n(y)=\frac12\binom{2n}{n}
 +\sum_{m=1}^n\binom{2n}{n+m}G_m(y).
\end{equation}
Define the two generating functions by
\begin{equation}\label{eq:Bndef}
 \calB(\xi,y)=\sum_{n\ge1}\Pal_n(y)\xi^n,\qquad
 \calF(\xi,y)=\sum_{n\ge1}\frac{\Pal_n(y)}{n}\xi^n .
\end{equation}
On periodic cubes we have, for each $n\ge1$,
\begin{equation}\label{eq:canonicalF}
 [\xi^n]\calF(\xi,y)=\lim_{L\to\infty}[\xi^n]\calF_V(\xi,y),\qquad
 [\xi^n]\calB(\xi,y)=\lim_{L\to\infty}[\xi^n]\calB_V(\xi,y).
\end{equation}
For the series $f(t,y)$ defined in \eqref{eq:newton}, we have
\begin{equation}\label{eq:ftransform}
 f(t,y)=\log(1+t)-\calF\!\left(\frac{(1-y)t}{(1+t)^2},y\right).
\end{equation}
\end{theorem}
\begin{proof}
We first work at arbitrary volume. By theorem~\ref{thm:fold},
the trace of $Z^m$ is the sum of the $m$th powers of the zeros,
counted with multiplicity. Inversion permutes these zeros, so
\eqref{eq:finite-newton} gives, for every $m\ge1$,
\begin{equation}\label{eq:finite-powers}
 \Tr(Z^m)=\Tr(Z^{-m})=\sum_{j=1}^V r_j^{-m}=-H_m[Q_V](y).
\end{equation}
The identity $(1-y)\Omega=Z^{-1}(1+Z)^2$ in $A_V$ gives
\begin{align}
 (1-y)^n\Omega^n
  &=Z^{-n}(1+Z)^{2n}
   =\sum_{m=-n}^{n}\binom{2n}{n+m} Z^m\notag\\
  &=\binom{2n}{n}
    +\sum_{m=1}^n\binom{2n}{n+m}(Z^m+Z^{-m}).
\end{align}
Apply $\Tr/(2V)$. The trace of the identity is $V$, so the
constant term contributes half the central binomial coefficient.
By \eqref{eq:finite-powers}, each pair $Z^m+Z^{-m}$ contributes
$-H_m[Q_V](y)/V$ before multiplication by the binomial coefficient.
Thus for every $L\ge3$ and every $n\ge1$,
\begin{align}
 \frac{(1-y)^n}{2V}\Tr_{A_V/E}(\Omega^n)
 &=\frac{1}{2V}\sum_{j=1}^V r_j^{-n}(1+r_j)^{2n}\notag\\
 &=\frac12\binom{2n}{n}
 -\frac1V\sum_{m=1}^n\binom{2n}{n+m} H_m[Q_V](y).
 \label{eq:trace-to-torus}
\end{align}

The left hand side is $(1-y)^n\Pal_{V,n}(y)$ by \eqref{eq:fold}.
Now take $L>2n$. For $1\le m\le n$, \eqref{eq:newton} gives
$-H_m[Q_V](y)/V=G_m(y)$. This proves both stabilization and
\eqref{eq:moment}.

For every $N\geq1$, the first $N$ coefficients of both series in
\eqref{eq:foldseries} are now independent of $L$ for $L>2N$.
This proves \eqref{eq:canonicalF}. Since
$\xi=(1-y)t+O(t^2)$, only powers $\xi^n$ with $n\leq m$
contribute to the coefficient of $t^m$. We may therefore pass
to the coefficientwise limit in \eqref{eq:fold-log}. By
\eqref{eq:newton} the left hand side tends to $f(t,y)$,
which proves \eqref{eq:ftransform}.
\end{proof}

For example, a single minus spin gives $G_1(y)=-y^3$. At $n=1$,
\eqref{eq:moment} reduces to
\[
 (1-y)\Pal_1(y)=1+G_1(y)=1-y^3,\qquad \Pal_1(y)=1+y+y^2 .
\]
This is the coefficient found in \eqref{eq:one-spin-normalization}
after the change from $s$ to $\xi$.

Differentiation and integration with zero constant term preserve
coefficientwise limits. Thus
\begin{equation}\label{eq:FBprimitive}
 \calB=\xi\partial_\xi\calF,\qquad
 \calF(\xi,y)=\int_0^\xi\frac{\calB(s,y)}s\,ds,\qquad
 \calF(0,y)=0 .
\end{equation}
These are identities of formal power series about $\xi=0$.
We next determine the dependence of their coefficients on $y$
before turning to the value $\xi=\xi_0$ at zero field.

\subsection{Divisibility and integrality}
\label{sec:divisibility}

In \eqref{eq:one-spin-normalization} the coefficient of $s$ in
$-V^{-1}\log[Q_V(t,y)/(1+t)^V]$ is $1-y^3$. It vanishes at the
independent-spin point $y=1$. We now show that the coefficient
of $s^n$ vanishes there to order at least $n$.

The right hand side of \eqref{eq:moment} is a polynomial
$C_n(y)$ with integer coefficients. To obtain $\Pal_n(y)$ we must
divide $C_n(y)$ by $(1-y)^n$. The order of vanishing at $y=1$
will show that this division leaves no remainder. Since the
leading coefficient of the divisor is $1$ or $-1$, the quotient
also has integer coefficients.

For lattices of even coordination number the divisibility was
established by Bessis, Drouffe and Moussa~\cite{Bessis}. Our proof
for the simple cubic lattice uses the vertex fugacities of
section~\ref{sec:stabilization}.

\begin{theorem}[Divisibility and degree bound]\label{thm:integrality}
For every $n\ge1$,
\begin{equation}\label{eq:divisibility}
 C_n(y):=\frac12\binom{2n}{n}+\sum_{m=1}^n\binom{2n}{n+m}G_m(y)
 \in (1-y)^n\Z[y].
\end{equation}
Consequently,
\begin{equation}\label{eq:degree}
 \Pal_n(y)=\frac{C_n(y)}{(1-y)^n}\in\Z[y],\qquad \deg \Pal_n\le2n.
\end{equation}
\end{theorem}

\begin{proof}
On a periodic cube let $\theta_i=t_i\partial_{t_i}$. On the monomial
$\prod_{j\in S}t_j$ the eigenvalue of $\theta_i$ is one if $i\in S$
and zero otherwise. Thus $(\theta_i-\theta_j)^2$ counts the edge
$\{i,j\}$ precisely when it belongs to $\partial_G S$. Since
$p_G(S)=\tfrac12|\partial_G S|=3|S|-e_G(S)$, we have
\begin{equation}\label{eq:euler-edges}
 \begin{aligned}
 y\partial_y Q_V(\mathbf t,y)
 &=\frac12\sum_{\{i,j\}\in E_G}(\theta_i-\theta_j)^2 Q_V(\mathbf t,y)\\
 &=\left(3\sum_i\theta_i-\sum_{\{i,j\}\in E_G}\theta_i\theta_j\right)
      Q_V(\mathbf t,y).
 \end{aligned}
\end{equation}
Denote the operator in parentheses by $A$. It commutes with
$y\partial_y$. Since the spins are independent at $y=1$, iteration
gives
\begin{equation}\label{eq:thermal-iteration}
 \left.(y\partial_y)^r Q_V(\mathbf t,y)\right|_{y=1}
 =A^r\prod_i(1+t_i),\qquad r\ge0.
\end{equation}

Each term of $A$ involves at most two vertices.
On multiaffine polynomials $\theta_i^2=\theta_i$, so every term
of $A^r$ is a scalar multiple of $\prod_{i\in S}\theta_i$ with
$|S|\le2r$. Setting all fugacities equal to $t$ gives
\[
 \left.\frac{\bigl(\prod_{i\in S}\theta_i\bigr)\prod_i(1+t_i)}
              {\prod_i(1+t_i)}\right|_{t_i=t}
 =p^{|S|},\qquad p=\frac{t}{1+t}.
\]
For real $t>0$, $p$ is the probability of a minus spin at $y=1$.
Thus, after division by $(1+t)^V$, the derivative in
\eqref{eq:thermal-iteration} is a polynomial in $p$ of degree at
most $2r$. By the identity
\[
 y^r\partial_y^r=\prod_{j=0}^{r-1}(y\partial_y-j),
\]
the same bound holds for the coefficient of $(y-1)^r$ in
$Q_V(t,y)/(1+t)^V$.

Spin reversal replaces $p$ by $1-p$ and leaves the quotient
unchanged. Each Taylor coefficient is therefore even in $1-2p$.
Since $(1-2p)^2=1-4s$, where $s=p(1-p)$, we obtain
\begin{equation}\label{eq:euler-degree}
 \frac{Q_V(t,y)}{(1+t)^V}
 =1+\sum_{r\ge1}P_{V,r}(s)(y-1)^r,\qquad
 P_{V,r}\in\Q[s],\quad \deg P_{V,r}\le r.
\end{equation}
The sum is finite. At $t=0$ the quotient is one for every $y$,
so $P_{V,r}(0)=0$ for $r\ge1$.

In the formal logarithm of \eqref{eq:euler-degree}, each product
contributing to $(y-1)^r$ has factors of orders
$r_1,\ldots,r_\ell\ge1$ with $r_1+\cdots+r_\ell=r$. Its degree
in $s$ is at most $r$. Each factor is divisible by $s$, so only
finitely many products contribute to a fixed power of $s$. Hence
\begin{equation}
 [(y-1)^r][s^n]\log\frac{Q_V(t,y)}{(1+t)^V}=0,\qquad 0\le r<n .
\end{equation}
Now take $L>2n$. By \eqref{eq:fold-log} and \eqref{eq:moment},
\begin{equation}\label{eq:euler-Cn}
 -\frac nV[s^n]\log\frac{Q_V(t,y)}{(1+t)^V}
 =(1-y)^n\Pal_{V,n}(y)=C_n(y).
\end{equation}
Thus $(1-y)^n$ divides $C_n$ in $\Q[y]$.

By \eqref{eq:Gint}, $G_m\in\Z[y]$ and $\deg G_m\le3m$. Since
$\tfrac12\binom{2n}{n}=\binom{2n-1}{n-1}$, we have $C_n\in\Z[y]$
and $\deg C_n\le3n$. The leading coefficient of $(1-y)^n$ is
$(-1)^n$, so polynomial division gives a quotient in $\Z[y]$
of degree at most $3n-n=2n$.
\end{proof}

\subsection{A trace formula for the expansion coefficients}
\label{sec:thermal-trace}

We can now determine any one of the integers $a_{n,k}$ directly
from the local Boltzmann factors without first computing
$\Pal_1,\ldots,\Pal_{n-1}$. Fix $n\ge1$, choose $L>2n$ and form
$Q_V$ by the normalized Kummer trace \eqref{eq:trace}.
Substituting the cyclic norms of
\eqref{eq:bulk-galois} in the moment transform \eqref{eq:moment},
we obtain
\begin{equation}\label{eq:thermal-numerator}
 C_n(y)=\frac12\binom{2n}{n}
 -\frac1V\sum_{m=1}^n\binom{2n}{n+m}
       [t^m]\mathscr C_m[Q_V](t,y).
\end{equation}
By theorem~\ref{thm:integrality}, division by $(1-y)^n$ is exact
in $\Z[y]$ and gives
\begin{equation}\label{eq:row-polynomial}
 \Pal_n(y)=\frac{C_n(y)}{(1-y)^n}=\sum_{k=0}^{2n}a_{n,k}y^k .
\end{equation}
The binomial expansion of $(1-y)^{-n}$ at $y=0$ gives the finite sum
\begin{equation}\label{eq:direct-coefficient}
 a_{n,k}=\sum_{j=0}^k\binom{n+k-j-1}{k-j}[y^j]C_n(y),
 \qquad 0\le k\le2n .
\end{equation}
We can also isolate a single coefficient by the same projection
that imposed the spin constraints in section~\ref{sec:kummer}.
There the degree of a vertex fixed the number of phases. Here
the degree bound on $\Pal_n$ fixes that number.

In section~\ref{sec:cyclo} we held $y$ fixed while extracting the
coefficient of $t^m$. We now let $y$ vary and use the derivation
$\delta=y\partial_y$. Put
$q=2n+1$ and let $k_q=\Q(\zeta_q)$, where $\zeta_q$ is a
primitive $q$th root of unity. As in section~\ref{sec:cyclo},
the equation $\delta Y=Y$ over $k_q(y^q)$ has the fundamental
solution $Y=y$. The $q$ rotations $y\mapsto\zeta_q^\ell y$,
$0\le\ell<q$, fix $y^q$ and commute with $\delta$. Since $y$
satisfies $X^q-y^q=0$ over the base field, these rotations give
the full differential Galois group of $k_q(y)/k_q(y^q)$.
Both fields have constants $k_q$.

For $0\le j,k\le2n$ the normalized trace satisfies
\begin{equation}\label{eq:thermal-projector}
 \frac1q\Tr_{k_q(y)/k_q(y^q)}(y^{j-k})
 =\frac{y^{j-k}}q\sum_{\ell=0}^{q-1}\zeta_q^{\ell(j-k)}
 =\begin{cases}
 1,&j=k,\\
 0,&j\ne k.
 \end{cases}
\end{equation}
Indeed, $|j-k|\le2n<q$, so the only multiple of $q$ in this
range is zero.

\begin{theorem}[Exact reconstruction of a single coefficient]\label{thm:single-coefficient}
Let $n\ge1$ and $0\le k\le2n$ be integers. Put $q=2n+1$ and
$k_q=\Q(\zeta_q)$. On any periodic cube of side $L>2n$, form
$Q_V$ by the Kummer trace \eqref{eq:trace} and $C_n$ by
\eqref{eq:thermal-numerator}. Then the coefficient of $y^k$ in
$\Pal_n(y)$ is
\begin{equation}\label{eq:coefficients}
 a_{n,k}=\frac1q\Tr_{k_q(y)/k_q(y^q)}
 \left(\frac{C_n(y)}{y^k(1-y)^n}\right),\qquad 0\le k\le2n .
\end{equation}
\end{theorem}
\begin{proof}
For $1\le m\le n$ we have $L>2m$. Hence \eqref{eq:bulk-galois}
and \eqref{eq:moment} give $C_n(y)=(1-y)^n \Pal_n(y)$.
Multiplying \eqref{eq:row-polynomial} by $y^{-k}$ and taking
the normalized trace, we see from \eqref{eq:thermal-projector}
that only the term with index $k$ survives. This gives
\eqref{eq:coefficients}.
\end{proof}
The trace is taken in the rational function field. By
\eqref{eq:degree} the factor $(1-y)^n$ cancels before any
specialization at $y=1$. Appendix~\ref{app:integer-reconstruction}
gives a method for recovering all the coefficients from a single
integer value of $\Pal_n$.

\subsection{The passage to zero field}
\label{sec:passage-zero}

For $0<y<1$ and real $h$ put
\begin{equation}\label{eq:physxi}
 w=\frac{4t}{(1+t)^2}=\sech^2h,\qquad
 \xi=\xi_0 w,\qquad h+\log(1+t)=\log(2\cosh h).
\end{equation}
Both $w$ and the pressure are even in $h$, so it suffices to
let $h$ decrease from $+\infty$ to zero. Then $w$ increases
from zero to one. By \eqref{eq:model-pressure-Q} and
\eqref{eq:fold-log} we have, for sufficiently small $w>0$,
\begin{equation}\label{eq:pressure-correction}
 \log(2\cosh h)+3K-\psi_V(y,h)
 =-\frac1V\log\frac{Q_V(t,y)}{(1+t)^V}
 =\sum_{n\ge1}\frac{\xi_0^n\Pal_{V,n}(y)}n w^n .
\end{equation}
Indeed, by \eqref{eq:euler-degree} the argument of the logarithm
is a polynomial in $s=w/4$ with value one at the origin.
Its logarithm is therefore analytic there.

For each $n$, the coefficient of $w^n$ is independent of $L$
once $L>2n$. This determines the formal series in the
thermodynamic limit. To evaluate it at $w=1$ we must also
control the terms of arbitrarily high order as $L$ increases.

The estimate we need will be proved in
section~\ref{sec:physical-moments}. For every periodic cube it reads
\begin{equation}\label{eq:physical-bound}
 0\le \xi_0^n \Pal_{V,n}(y)\le\tfrac12
 \qquad(n\ge1,\ L\ge3,\ 0<y<1).
\end{equation}
By \eqref{eq:physical-bound} the power series in
\eqref{eq:pressure-correction} converges for $|w|<1$.
For $0<w<1$ the polynomial $Q_V(t,y)/(1+t)^V$ is positive,
so its real logarithm is analytic on this interval. The identity
near $w=0$ thus extends to the entire interval. At fixed
$0<w<1$ the summable majorant $w^n/(2n)$ is independent of $V$.
By dominated convergence and \eqref{eq:model-limit} we obtain
\begin{equation}\label{eq:interior-pressure}
 \log(2\cosh h)+3K-\psi_{3\mathrm D}(y,h)
 =\sum_{n\ge1}\frac{\xi_0^n \Pal_n(y)}n w^n .
\end{equation}

At $w=1$ this estimate gives only the divergent harmonic
majorant $\sum_{n\ge1}1/(2n)$. To prove convergence of the
pressure series itself we use continuity in $h$. By
\eqref{eq:model-magnetization} and \eqref{eq:model-mean}, the magnetization per spin lies between
$-1$ and $1$. Integration and passage to the thermodynamic
limit give
\begin{equation}
 |\psi_{3\mathrm D}(y,h)-\psi_{3\mathrm D}(y,0)|
 \le |h|.
\end{equation}
As $h\downarrow0$, the left hand side of
\eqref{eq:interior-pressure} therefore tends to
$\log2+3K-\psi_{3\mathrm D}(y,0)$. On the right, $w\uparrow1$
and every term is nonnegative by \eqref{eq:physical-bound}
and stabilization. Monotone convergence gives
\begin{equation}\label{eq:monotone-zero}
 \log2+3K-\psi_{3\mathrm D}(y,0)
 =\sum_{n\ge1}\frac{(1-y)^n}{n4^n}\Pal_n(y)
 =\calF(\xi_0,y).
\end{equation}
The finiteness of the pressure proves convergence of the series
at zero field. At $y=1$ the spins are independent and both sides
vanish.

It remains to establish \eqref{eq:physical-bound}. In
section~\ref{sec:zero-field} we prove this bound and obtain
the uniform remainder estimate \eqref{eq:error} for
\eqref{eq:monotone-zero} at all positive temperatures.

\section{The thermodynamic limit of the zero-field pressure}
\label{sec:zero-field}

At zero field the factor that suppresses the higher orders of the
pressure series disappears. We will use the bound on the magnetization
per spin to control the remainder uniformly in the temperature,
including at the critical point.

\subsection{Nonvanishing in the open unit polydisk}

We return to the independent vertex fugacities $t_i$ of
section~\ref{sec:stabilization}. At $y=1$ the partition polynomial
is $\prod_i(1+t_i)$ and is nonzero whenever $|t_i|<1$ for all
$i$. We show that this property is preserved as the interactions
are introduced one edge at a time.

Write $\kappa=\sqrt y=e^{-2K}$ and $\theta_i=t_i\partial_{t_i}$.
The operators in \eqref{eq:euler-edges} commute. Integrating
that equation with respect to $\log y$ from the independent-spin
point gives
\begin{equation}\label{eq:thermal-evolution}
 Q_V(\mathbf t,y)=
 \left(\prod_{\{i,j\}\in E_G}\kappa^{(\theta_i-\theta_j)^2}\right)
 \prod_{i\in\Lambda_L}(1+t_i).
\end{equation}
Indeed, on $\prod_{k\in S}t_k$ the eigenvalue of
$(\theta_i-\theta_j)^2$ is one if $\{i,j\}\in\partial_G S$ and
zero otherwise. Each edge joining opposite spins contributes a
factor $\kappa$, and every other edge contributes one. The product
is $\kappa^{|\partial_G S|}=y^{p_G(S)}$, as in
\eqref{eq:normalized-partition-function}.

On multiaffine polynomials the action of a single edge amounts
to taking the Schur--Hadamard product (coefficientwise product)
with
\[
 (1+\kappa t_i+\kappa t_j+t_i t_j)\prod_{k\notin\{i,j\}}(1+t_k).
\]
The preservation of nonvanishing under this product is a special
case of Hinkkanen's composition theorem~\cite[theorem~C]{Hinkkanen}.
For the application to the Ising model, see~\cite[theorem~8.5 and remark~8.2]{BorceaBrandenII}.
We give a direct proof for a single edge with a ferromagnetic interaction.

\begin{lemma}[Nonvanishing under the addition of an edge]\label{lem:disk}
Let $P(\mathbf t)$ be a multiaffine polynomial that does not vanish
when $|t_k|<1$ for every $k$. For distinct vertices $i,j$, put
$a=t_i$ and $b=t_j$. Define the four polynomials in the remaining
fugacities by
\[
 A=P\big|_{a=b=0},\qquad
 B=\left.\frac{\partial P}{\partial a}\right|_{a=b=0},\qquad
 C=\left.\frac{\partial P}{\partial b}\right|_{a=b=0},\qquad
 D=\left.\frac{\partial^2 P}{\partial a\,\partial b}\right|_{a=b=0}.
\]
Then $P=A+Ba+Cb+Dab$. For every $0<\kappa\le1$, the polynomial
\[
 \kappa^{(\theta_i-\theta_j)^2}P=A+\kappa Ba+\kappa Cb+Dab
\]
is nonzero in the same open polydisk.
\end{lemma}
\begin{proof}
Fix the remaining fugacities in their open unit disks. Since $P$
does not vanish at $a=b=0$, we have $A\ne0$. For each $|a|<1$,
the constant term $A+Ba$ in $b$ is nonzero and its modulus is at
least that of $C+Da$. Otherwise the linear polynomial in $b$ would
vanish at a point with $|b|<1$. Interchanging $a$ and $b$ and using
continuity up to the two circles gives
\begin{equation}
 |C+Da|\le |A+Ba|\quad (|a|\le1),\qquad
 |B+Db|\le |A+Cb|\quad (|b|\le1).
 \label{eq:edge-inequalities}
\end{equation}
In particular $|B|\le |A|$. Write
$X=|A|^2-|D|^2$ and $Y=|B|^2-|C|^2$. Squaring both inequalities
and averaging each over its unit circle removes the cross terms.
The first average gives $X+Y\ge0$ and the second $X-Y\ge0$,
whence $X\ge|Y|$.

On $|a|=1$ consider the difference
\begin{align}
 F_{\kappa}(a)&=|A+\kappa Ba|^2-|\kappa C+Da|^2 \notag\\
       &=X+\kappa^2Y+2\kappa\Re\bigl[(\overline A B-\overline C D)a\bigr]
         \notag\\
       &=\kappa F_1(a)+(1-\kappa)(X-\kappa Y).
\end{align}
The first inequality in \eqref{eq:edge-inequalities} gives $F_1(a)\ge0$,
and $X-\kappa Y\ge0$ for $0<\kappa\le1$. For $\kappa<1$ we also have
$|\kappa B|<|A|$, so the denominator of
\[
 \frac{\kappa C+Da}{A+\kappa Ba}
\]
is nonzero throughout the closed disk. By the maximum modulus
principle the quotient has modulus at most one on that disk.
Multiplying by any $b$ with $|b|<1$ gives modulus strictly less
than one. Thus $(A+\kappa Ba)+(\kappa C+Da)b$ cannot vanish. For $\kappa=1$ the
operator is the identity.
\end{proof}

Applying lemma~\ref{lem:disk} successively in
\eqref{eq:thermal-evolution} proves that $Q_V(\mathbf t,y)$
has no zero in the open unit polydisk. The proof also allows
the exchange coupling to vary from edge to edge, provided that
each coupling is nonnegative.

\subsection{A moment representation of the coefficients}
\label{sec:physical-moments}

We now use \eqref{eq:model-magnetization} to continue the
magnetization per spin to complex fugacity. The nonvanishing just
proved implies that its real part is positive in the open unit
disk. We first prove this for the magnetization at a single vertex.

Fixing all variables except $t_i$ in their open disks, write
$Q_V(\mathbf t,y)=A+Bt_i$. The preceding result gives $A\ne0$
and $|B|\le|A|$. Consequently
\begin{equation}
 \Re\!\left(1-2\frac{\theta_i Q_V}{Q_V}\right)
 =\Re\frac{A-Bt_i}{A+Bt_i}
 =\frac{|A|^2-|Bt_i|^2}{|A+Bt_i|^2}>0,\qquad |t_i|<1 .
\end{equation}
On the diagonal $t_i=t$, the sum $\sum_i\theta_i Q_V$ is
$tQ'_V(t,y)$, where the prime denotes differentiation in $t$.
Averaging the last inequality over all vertices yields
\begin{equation}\label{eq:response-positive}
 \Re\!\left(1-\frac{2tQ'_V(t,y)}{VQ_V(t,y)}\right)>0
 \qquad (|t|<1,\ 0<y\le1).
\end{equation}
For $t=e^{-2h}$ and $h>0$ the expression in parentheses is
$\partial_h\psi_V(y,h)$ by \eqref{eq:model-magnetization}.
As a function of $t$, the magnetization is analytic in the open
unit disk, has positive real part there and equals one at the
origin. These are precisely the hypotheses of the Herglotz
representation for a probability measure on the unit
circle~\cite[arXiv version, eqs.~(2.2), (2.3) and~(2.6)]{SimonOPUC}.
We give the argument for the moments we need. The relation to the
Lee--Yang zeros~\cite{LeeYang} will be discussed in
section~\ref{sec:yang-lee}.

Put $t=R e^{i\theta}$ with $0<R<1$ and denote the real part
in \eqref{eq:response-positive} by $p_R(\theta)$. The coefficients
$H_m[Q_V](y)$ in \eqref{eq:Hdef} are real. Hence on each circle
of radius $R$ we have the uniformly convergent Fourier series
\begin{equation}
 p_R(\theta)=1-\frac2V\sum_{m\ge1}H_m[Q_V](y)R^m\cos(m\theta),
 \qquad
 \int_0^{2\pi}p_R(\theta)\frac{d\theta}{2\pi}=1 .
\end{equation}
Thus $p_R(\theta)\,d\theta/(2\pi)$ is a probability measure.
For $0<y<1$ the trace in \eqref{eq:fold} involves the quantities
$\xi_0\Omega_j=(2+r_j+r_j^{-1})/4$. On the unit circle
$z=e^{i\theta}$ the same map gives
\[
 \lambda=\frac{2+z+z^{-1}}4=\cos^2(\theta/2)\in[0,1].
\]
The map is independent of $y$, although the density $p_R$
generally depends on $y$. The powers of $\lambda$ have the
binomial expansion of \eqref{eq:trace-to-torus},
\[
 \lambda^n=\frac{e^{-in\theta}}{4^n}(1+e^{i\theta})^{2n}
 =\frac1{4^n}\left[\binom{2n}{n}
   +2\sum_{m=1}^n\binom{2n}{n+m}\cos(m\theta)\right].
\]
By orthogonality of the cosines,
\begin{equation}\label{eq:fourier-moment}
 \begin{aligned}
 &\int_0^{2\pi}\cos^{2n}(\theta/2)\,p_R(\theta)
                   \frac{d\theta}{2\pi}\\
 &\hspace{1cm}=\frac1{4^n}\left[\binom{2n}{n}
   -\frac2V\sum_{m=1}^n\binom{2n}{n+m}R^m H_m[Q_V](y)\right].
 \end{aligned}
\end{equation}
For each $n\ge0$ the right hand side is a polynomial in $R$.
Denote its limit as $R\uparrow1$ by $m_{V,n}(y)$. We have
$m_{V,0}(y)=1$. For $0<y<1$ and $n\ge1$ the bracket at $R=1$
is twice the right hand side of \eqref{eq:trace-to-torus}.
Consequently
\begin{equation}\label{eq:finite-fourier-coefficient}
 m_{V,n}(y)=\frac{2(1-y)^n}{4^n} \Pal_{V,n}(y)
           =2\xi_0^n \Pal_{V,n}(y).
\end{equation}
The identity holds for every $L\ge3$. For $L>2n$,
theorem~\ref{thm:moment} also permits us to replace $\Pal_{V,n}$ by $\Pal_n$.

At $y=1$ we have $Q_V(t,1)=(1+t)^V$, so
$H_m[Q_V](1)=(-1)^{m-1}V$. The bracket in
\eqref{eq:fourier-moment} at $R=1$ is then
\[
 \binom{2n}{n}+2\sum_{m=1}^n(-1)^m\binom{2n}{n+m}
 =(-1)^n(1-1)^{2n}=0\qquad(n\ge1).
\]
Thus $m_{V,n}(1)=0$ for $n\ge1$, without any division by $1-y$.

For fixed $V$ and $y$, consider the distribution of $\lambda$
under $p_R(\theta)\,d\theta/(2\pi)$. By compactness of $[0,1]$
these distributions converge weakly along a sequence $R\uparrow1$
to a probability measure $\nu_{V,y}$. Since $\lambda^n$ is
continuous, we have
\begin{equation}\label{eq:moment-measure}
 m_{V,n}(y)=\int_{[0,1]}\lambda^n\,d\nu_{V,y}(\lambda),
 \qquad n\ge0 .
\end{equation}
Polynomials are dense in $C[0,1]$, so these moments determine
$\nu_{V,y}$ uniquely. In particular, $\lambda^{n+1}\le\lambda^n$
on this interval gives
\begin{equation}\label{eq:moment-order}
 1=m_{V,0}(y)\ge m_{V,1}(y)\ge m_{V,2}(y)\ge\cdots\ge0 .
\end{equation}
Together with \eqref{eq:finite-fourier-coefficient} this proves
\eqref{eq:physical-bound}. The argument of
section~\ref{sec:passage-zero} now gives the zero-field pressure
\eqref{eq:monotone-zero} at every positive temperature.

\subsection{The pressure and magnetization at nonzero field}
\label{sec:finite-magnetization}

To estimate the remainder at zero field we again introduce a
positive field. Put $w=\sech^2h$. At finite volume,
\eqref{eq:pressure-correction} and \eqref{eq:finite-fourier-coefficient}
give, for $0<y<1$ and $0<w<1$,
\begin{equation}\label{eq:finite-pressure}
 \psi_V(y,h)=\log(2\cosh h)-\frac34\log y
             -\frac12\sum_{n\ge1}\frac{m_{V,n}(y)}n w^n .
\end{equation}
The same formula holds at $y=1$ since $m_{V,n}(1)=0$ for $n\ge1$.
The pressure is even in $h$, so
\eqref{eq:finite-pressure} holds for either sign of the field.

Consider now $h>0$ and $0<y<1$. Under spin reversal the
magnetization per spin and $u=\tanh h$ both change sign.
Their ratio is therefore invariant. To express it in the fixed
field of theorem~\ref{thm:fixed}, we use \eqref{eq:invariant-ratio}
to write
\[
 \psi_V(y,h)=\log(2\cosh h)+3K+\frac1V\log R_V .
\]
Since $\partial_h\xi=-2u\xi$, differentiation at fixed $y$ gives
\begin{equation}\label{eq:invariant-magnetization}
 \begin{aligned}
 \frac{\partial_h\psi_V(y,h)}{u}
 &=1-\frac{2\xi}{V}\frac{\partial_\xi R_V}{R_V}\\
 &=1+2\calB_V(\xi,y)
 =\frac1V\Tr\!\left((1-\xi\Omega)^{-1}\right).
 \end{aligned}
\end{equation}
Since $\partial_\xi$ commutes with $\sigma$, the logarithmic
derivative of $R_V$ belongs to $E(\xi)$. The second line follows
by logarithmic differentiation of the norm $R_V^2$ in \eqref{eq:fold},
using \eqref{eq:Bresolvent} and $\Tr(1)=V$.

Substitute $\xi=\xi_0w$ in the trace. By \eqref{eq:fold} and
\eqref{eq:finite-fourier-coefficient}, the coefficient of $w^j$
for $j\ge1$ is $\xi_0^j\Tr(\Omega^j)/V=m_{V,j}(y)$.
The series converges for $|w|<1$ by \eqref{eq:moment-order}.
The trace is regular for $0<w<1$ since its denominator can be
taken to be the determinant $R_V^2>0$. Hence the equality near
$w=0$ extends to this interval. At $y=1$ the magnetization per spin
is $\tanh h$ and $m_{V,j}(1)=0$ for $j\ge1$. We obtain
for $0<y\le1$, using also \eqref{eq:model-magnetization},
\begin{align}
 \partial_h\psi_V(y,h)
 &=\tanh h\left(1+\sum_{j\ge1}m_{V,j}(y)w^j\right),
 \label{eq:magfinite}\\
 \partial_h\psi_V(y,h)
 &=1-\frac{2tQ'_V(t,y)}{VQ_V(t,y)}\le1 .
 \label{eq:magpos}
\end{align}
The inequality follows from \eqref{eq:model-mean}, since the
mean number of minus spins is nonnegative.

The constant term in parentheses in \eqref{eq:magfinite} is
$m_{V,0}(y)$. Substituting \eqref{eq:moment-measure} and summing
the geometric series, which converges uniformly in $\lambda$
for fixed $0<w<1$, gives
\begin{equation}\label{eq:moment-resolvent}
 \int_{[0,1]}\frac{d\nu_{V,y}(\lambda)}{1-w\lambda}
 =\frac{\partial_h\psi_V(y,h)}{\tanh h}
 \le\frac1{\sqrt{1-w}} .
\end{equation}
Here we used $\tanh h=\sqrt{1-w}$ for $h>0$. As $h$ varies over
the positive real axis, $w$ takes every value in $(0,1)$.

\subsection{A uniform bound on the moments}

The measure in \eqref{eq:moment-resolvent} is independent of
the applied field. We can therefore choose a different field
for each order $n$. We choose it so that a multiple of
$(1-w\lambda)^{-1}$ bounds $\lambda^n$ on $[0,1]$ and agrees
with it in both value and first derivative at $\lambda=1$.

\begin{lemma}[Uniform bound on the moments]\label{lem:uniform}
For every periodic cube of side $L\ge3$, every $0<y\le1$ and
every $n\ge1$,
\begin{equation}\label{eq:moment-bound}
 0\le m_{V,n}(y)\le\frac1{\sqrt{n+1}} .
\end{equation}
\end{lemma}
\begin{proof}
Set $w_n=n/(n+1)$. On $0\le\lambda\le1$ we have
\[
 \frac{d}{d\lambda}\bigl[\lambda^n(1-w_n\lambda)\bigr]
 =n\lambda^{n-1}(1-\lambda)\ge0 .
\]
The maximum is attained at $\lambda=1$ and equals
$1-w_n=1/(n+1)$. Thus
\[
 0\le\lambda^n\le\frac{1}{(n+1)(1-w_n\lambda)} .
\]
Integrating against $\nu_{V,y}$ and applying
\eqref{eq:moment-resolvent} at $w=w_n$ gives
\[
 m_{V,n}(y)\le\frac1{n+1}
 \int_{[0,1]}\frac{d\nu_{V,y}(\lambda)}{1-w_n\lambda}
 \le\frac1{(n+1)\sqrt{1-w_n}}=\frac1{\sqrt{n+1}} .
 \qedhere
\]
\end{proof}

For $0\le w\le1$ it follows that
\begin{equation}\label{eq:pressure-majorant}
 0\le\frac{m_{V,n}(y)}{2n}w^n
 \le\frac1{2n\sqrt{n+1}}\le\frac1{2n^{3/2}} .
\end{equation}
This summable bound is independent of the volume and temperature.
The series in \eqref{eq:finite-pressure} therefore converges
uniformly up to $w=1$. Since the finite-volume pressure is
continuous at $h=0$, letting $h\downarrow0$ gives
\begin{equation}\label{eq:finite-zero-pressure}
 \psi_V(y,0)=\log2-\frac34\log y
             -\frac12\sum_{n\ge1}\frac{m_{V,n}(y)}n .
\end{equation}
In deriving this identity we differentiated the pressure only
at positive fields.

\subsection{The zero-field pressure and its truncation error}

At fixed order $n\ge1$, theorem~\ref{thm:moment} and
\eqref{eq:finite-fourier-coefficient} give
\begin{equation}\label{eq:bulk-moments}
 m_{V,n}(y)=m_n(y),\qquad m_n(y)=2\xi_0^n \Pal_n(y),
 \qquad L>2n .
\end{equation}
At $y=1$ we have $m_{V,n}(1)=\xi_0=0$ and $\Pal_n(1)$ is finite.
Thus \eqref{eq:moment-bound} gives
\[
 0\le\left(\frac{1-y}{4}\right)^n \Pal_n(y)
 \le\frac1{2\sqrt{n+1}} .
\]
The bound allows for cancellations among the terms $a_{n,k}y^k$
in \eqref{eq:row-polynomial}.

At zero field the $N$th partial sum is
\begin{equation}\label{eq:truncated-pressure}
 \psi^{[N]}(y,0)=\log2-\frac34\log y
                 -\frac12\sum_{n=1}^N\frac{m_n(y)}n .
\end{equation}
For $L>2N$, the first $N$ terms in \eqref{eq:finite-zero-pressure}
coincide with those in \eqref{eq:truncated-pressure}. The
remaining terms have the same sign. By \eqref{eq:pressure-majorant},
\begin{align}
 0\le\psi^{[N]}(y,0)-\psi_V(y,0)
 &=\frac12\sum_{n>N}\frac{m_{V,n}(y)}n\notag\\
 &\le\frac12\sum_{n>N}n^{-3/2}
 \le\frac12\int_N^\infty s^{-3/2}\,ds
 =\frac1{\sqrt N} .
 \label{eq:finiteerror}
\end{align}
At fixed $y$ the finite-volume pressures $\psi_V(y,0)$ for $L>2N$
all lie in an interval of width $1/\sqrt N$. This proves the
existence of the limit \eqref{eq:model-limit} at zero field.

\begin{theorem}[Zero-field pressure]\label{cor:zero}
For $0<y\le1$ the zero-field pressure of the simple cubic Ising
ferromagnet is
\begin{equation}\label{eq:zero}
 \boxed{\displaystyle
 \psi_{3\mathrm D}(y,0)=\log2-\frac34\log y
 -\sum_{n\ge1}\frac{(1-y)^n}{n4^n} \Pal_n(y) .}
\end{equation}
The series converges absolutely and uniformly for $0<y\le1$, with
\begin{equation}\label{eq:error}
 0\le\psi^{[N]}(y,0)-\psi_{3\mathrm D}(y,0)\le\frac1{\sqrt N}
 \qquad(N\ge1).
\end{equation}
The polynomials $\Pal_n$ are given by \eqref{eq:thermal-numerator}
and \eqref{eq:row-polynomial}. Theorem~\ref{thm:single-coefficient}
gives a trace formula for each integer coefficient $a_{n,k}$.
\end{theorem}
\begin{proof}
Let $L\to\infty$ at fixed $N$ in \eqref{eq:finiteerror}. This
gives \eqref{eq:error}. Letting $N\to\infty$ and substituting
\eqref{eq:bulk-moments} in \eqref{eq:truncated-pressure} gives
\eqref{eq:zero}. The bound \eqref{eq:pressure-majorant} passes
to each limiting coefficient by stabilization and proves absolute
and uniform convergence.
\end{proof}

The exponent $1/2$ in \eqref{eq:error} is optimal in the ordered
phase. At each fixed temperature in this phase the spontaneous
magnetization $m_{\rm sp}(y)$ determines the leading error.
As we will show in section~\ref{sec:moment-asymptotics},
\[
 \psi^{[N]}(y,0)-\psi_{3\mathrm D}(y,0)
 \sim\frac{m_{\rm sp}(y)}{\sqrt{\pi N}}\qquad(N\to\infty).
\]

Periodic, free and plus boundary conditions give the same pressure
in the thermodynamic limit~\cite[theorem~3.6]{FriedliVelenik}. Indeed, removing
the $3L^2$ edges joining opposite faces changes the logarithm of
each Boltzmann weight by at most $3KL^2$. Summing the weights
and dividing the logarithm of the partition function by $V=L^3$
gives
\begin{equation}\label{eq:surface}
 \frac1V\bigl|\log Z_V^{\rm per}-\log Z_V^{\rm free}\bigr|
 \le\frac{3K}L .
\end{equation}
Passing from free to plus boundary conditions adds $6L^2$ edges
joining the cube to its exterior and changes the finite-volume pressure by
at most $6K/L$. Both bounds tend to zero at each fixed positive
temperature.

In terms of the generating function of section~\ref{sec:coefficient-reconstruction},
\begin{equation}\label{eq:zero-free-energy}
 \psi_{3\mathrm D}(y,0)=\log 2+3K-\calF(\xi_0,y),
 \qquad \xi_0=\frac{1-y}{4}.
\end{equation}
By \eqref{eq:error} the approximations $-k_BT\psi^{[N]}(y,0)$ approach
the zero-field free energy per spin from below. The error is at most
$k_BT/\sqrt N$ at each fixed temperature, including the critical
temperature. The factor $1/n$
in the series for $\calF$ is essential to the convergence argument.
Applying $\xi\partial_\xi$ removes it, so the behaviour of the
magnetization as the field tends to zero requires a separate analysis.

\section{Field dependence of the pressure and uniqueness of the expansion}
\label{sec:magnetic-field}

We now use the polynomials constructed by differential Galois
descent to obtain the pressure at every positive temperature
and for every real uniform magnetic field. We will also show
that any two exact formulas for the pressure as a function of
temperature and field give the same polynomials in this expansion.

\subsection{The pressure and its expansion coefficients}
\label{sec:uniqueness}

We subtract $\calF(\xi_0w,y)$ from $\log(2\cosh h)+3K$ to obtain
the pressure. At fixed temperature the term of order $n$ in
$\calF$ is $w^n$ times its zero-field value, where $w=\sech^2h$
as in \eqref{eq:physxi}. This gives an additional factor $w^{N+1}$
in the error bound after $N$ terms.

\begin{theorem}[Pressure as a function of the magnetic field]\label{thm:pressureintro}
For $0<y\le1$ and $h\in\R$,
\begin{equation}\label{eq:field}
 \setlength{\fboxrule}{0.7pt}
 \setlength{\fboxsep}{5pt}
 \boxed{\displaystyle
 \psi_{3\mathrm D}(y,h)=\log(2\cosh h)-\frac34\log y
 -\sum_{n\ge1}\frac{\Pal_n(y)}{n}
       \left(\frac{1-y}{4\cosh^2h}\right)^n .}
\end{equation}
The series in \eqref{eq:field} converges absolutely and uniformly
on this domain.
If $\psi^{[N]}(y,h)$ denotes the expression in \eqref{eq:field}
with the sum truncated at $n=N$, then
\begin{equation}\label{eq:field-error}
 0\le\psi^{[N]}(y,h)-\psi_{3\mathrm D}(y,h)
 \le\frac{w^{N+1}}{\sqrt N},\qquad N\ge1 .
\end{equation}
\end{theorem}
\begin{proof}
For $0<y<1$ the sum is $\calF(\xi_0 w,y)$ by \eqref{eq:Bndef}.
Equation~\eqref{eq:interior-pressure} gives the result for $h>0$,
spin reversal extends it to $h<0$, and \eqref{eq:zero-free-energy}
gives the value at $h=0$. At $y=1$ the sum vanishes and the pressure
is that of independent spins. By \eqref{eq:bulk-moments} and
\eqref{eq:error} the tail satisfies
\[
 0\le\frac12\sum_{n>N}\frac{m_n(y)}n w^n
 \le\frac{w^{N+1}}2\sum_{n>N}\frac{m_n(y)}n
 \le\frac{w^{N+1}}{\sqrt N}.
\]
Since $0<w\le1$, the same estimate proves absolute and uniform
convergence.
\end{proof}

We now reverse the argument and recover the integers $a_{n,k}$ from
the pressure. We subtract $3K+h$, the logarithm per spin of the
Boltzmann weight of the all-plus configuration. For $0<y\le1$
and $K=-\tfrac14\log y$ this gives the normalized pressure
\begin{equation}\label{eq:physical-germ}
 f_y(t)=\psi_{3\mathrm D}(y,h)-3K-h,\qquad t=e^{-2h},\quad h>0.
\end{equation}
We shall use the open Lee--Yang disk $\mathbb D=\{t\in\C:|t|<1\}$.

\begin{theorem}[Uniqueness of the pressure expansion]
\label{thm:pressure-uniqueness}
For each fixed $0<y\le1$, $f_y$ extends holomorphically to $\mathbb D$,
with $f_y(0)=0$. Its Taylor series at $t=0$ determines the
pressure for all real $h$,
including zero field ($t=1$). The same is true of the exact values
of the pressure on any open interval of positive fields.

For $0<y<1$ let $t_y(\xi)$ be the local inverse of
$\xi=(1-y)t/(1+t)^2$ with $t_y(0)=0$. Every exact representation
of the pressure gives the same $\Pal_n(y)$ by the formula
\begin{equation}\label{eq:universal-rows}
 \Pal_n(y)=n[\xi^n]\bigl\{\log(1+t_y(\xi))-f_y(t_y(\xi))\bigr\}.
\end{equation}
The functions $f_y$ for $y$ in any infinite subset of $(0,1)$
determine every integer $a_{n,k}$ in \eqref{eq:row-polynomial}.
If $y$ is transcendental over $\Q$, the single function $f_y$
suffices. Conversely, the full array $(a_{n,k})$ determines the
pressure for all $0<y\leq1$ and $h\in\R$.
\end{theorem}

\begin{proof}
By the nonvanishing result of section~\ref{sec:zero-field} and
reciprocity \eqref{eq:model-reversal}, every zero $r_j$ of
$Q_V(t,y)$ has modulus one. Choose the logarithm vanishing at $t=0$.
By \eqref{eq:finite-newton},
\[
 \frac1V\log Q_V(t,y)
 =-\sum_{m\ge1}\frac{t^m}{m}\left(\frac1V\sum_{j=1}^V r_j^{-m}\right).
\]
The expression in parentheses has modulus at most one and equals
$G_m(y)$ for $L>2m$.  The majorant $\sum_{m\ge1}r^m/m$ on
$|t|\le r<1$ proves locally uniform convergence to the series
$f(t,y)$ in \eqref{eq:newton}. By \eqref{eq:model-pressure-Q} this
limit agrees with $f_y(t)$ for $0<t<1$.
The identity theorem now gives uniqueness on $\mathbb D$ from the
germ at $t=0$, or even from agreement on an open interval of positive
fields. Spin reversal gives the pressure for $h<0$. Since
$|\psi_V(y,h)-\psi_V(y,0)|\le |h|$ uniformly in $V$, passage to the
thermodynamic limit gives
\begin{equation}\label{eq:unique-endpoint}
 \psi_{3\mathrm D}(y,0)=3K+f_y(1^-).
\end{equation}

For $y<1$ the derivative of $\xi$ at $t=0$ is $1-y\ne0$.
The germ identity \eqref{eq:ftransform} therefore gives
\eqref{eq:universal-rows}. This step uses the $\xi$-series only near
$\xi=0$. The continuation on $\mathbb D$ follows from the $t$-series.

The inverse transformation can also be carried out entirely over
the integers.  Write $C_j(y)=(1-y)^j\Pal_j(y)$.  Equations
\eqref{eq:newton} and \eqref{eq:ftransform} give
\[
 -\sum_{m\ge1}\frac{G_m(y)}{m}t^m
 =\log(1+t)-\sum_{j\ge1}\frac{C_j(y)}{j}\frac{t^j}{(1+t)^{2j}} .
\]
For $1\le j\le m$,
$[t^{m-j}](1+t)^{-2j}=(-1)^{m-j}\binom{m+j-1}{m-j}$.
Applying $-m[t^m]$ yields
\begin{equation}\label{eq:inverse-moment}
 G_m(y)=(-1)^m+\sum_{j=1}^m(-1)^{m-j}
       \frac{m}{j}\binom{m+j-1}{m-j}C_j(y).
\end{equation}
The coefficient of $C_m$ is one, and
\[
 \frac{m}{j}\binom{m+j-1}{m-j}
 =2\binom{m+j}{m-j}-\binom{m+j-1}{m-j}.
\]
Thus \eqref{eq:moment} and \eqref{eq:inverse-moment} are mutually
inverse affine transformations over the integers. Their linear
parts are triangular with unit diagonal. The coefficients
$[t^m]f_y$ for $1\le m\le n$ determine $C_1(y),\ldots,C_n(y)$
and conversely.

By \eqref{eq:degree}, $2n+1$ distinct values of $y$ in $(0,1)$
suffice to interpolate $\Pal_n$ and hence to recover
$a_{n,k}=[y^k]\Pal_n(y)$. For transcendental $y$ even a single
exact value $\Pal_n(y)$ determines the polynomial. Indeed, the
difference of two distinct polynomials with integer coefficients
cannot vanish at such a $y$. At $y=1$ the coordinate $\xi$
degenerates, but the polynomial fixes $\Pal_n(1)$. The converse
follows from
theorem~\ref{thm:pressureintro}, including convergence at zero field.
\end{proof}

For example, at $0<y<1$ any proposed formula must give
$[t]f_y=y^3$, hence $\Pal_1(y)=(1-y^3)/(1-y)=1+y+y^2$.
A discrepancy with \eqref{eq:field} in the coefficient of any
power of $\xi$ rules out the proposed formula.
Agreement through a finite order tests only those coefficients.

Setting $h=0$ at the outset would leave an ambiguity in the
formal expansion. For example, adding $\xi(1-y-4\xi)$ to $\calF$
changes $\Pal_1$ and $\Pal_2$ while preserving the values at $\xi=0$
and $\xi=(1-y)/4$. For $0<y<1$ this would change only the first
two moments in \eqref{eq:zero-polynomial}. If two probability
measures on $[0,1]$ agree in all higher moments, multiplication by
$\lambda^3$ gives measures with all moments equal. By polynomial
approximation these measures coincide. The original measures
therefore agree off zero, and normalization fixes the mass at zero.
Thus the proposed change is incompatible with the distribution
of Lee--Yang zeros. The expansion is unique even when distinct
Gibbs states coexist.

\subsection{The pressure from the layer equation}
\label{sec:boundary-uniqueness}

We first determine the high-field expansion by summing over one
layer of spins at a time. Each step induces an interaction on the
next layer and adds a constant to the logarithm of its weight.
At the fixed point this constant per spin is the normalized pressure.

Take layers perpendicular to a body diagonal, so that every bond
joins consecutive layers. In the logarithm of the boundary weight
let $U_A$ be the coefficient of the product of minus-spin indicators
over $A$. We retain all nonempty finite sets $A\subset\Z^2$, with
one coefficient per translation class $[A]$. We use the complex
Banach space $X$ and its closed ball $D_X$,
\[
 X=\left\{U:\|U\|_X=\sum_{[A]}|A|\,|U_A|<\infty\right\},\qquad
 D_X=\{U\in X:\|U\|_X\le\tfrac14\}.
\]
With the all-plus weight divided out as in \eqref{eq:ZQ}, denote
the new interaction by $R_t(U)$ and the constant per spin by $c_t(U)$.

\begin{theorem}[Uniqueness from the layer equation]
\label{thm:layer-pressure}
For every finite $K\ge0$ and $|t|\le1/32$, the map $R_t$ in
\eqref{eq:layer-maps} takes $D_X$ into itself. For $U,W\in D_X$ we have
\begin{equation}\label{eq:boundary-contraction}
 \|R_t(U)-R_t(W)\|_X\le\tfrac12\|U-W\|_X,\qquad
 |c_t(U)-c_t(W)|\le\|U-W\|_X .
\end{equation}
The unique fixed point $U_*(t)\in D_X$ is holomorphic for
$|t|<1/32$, vanishes at $t=0$ and satisfies
\begin{equation}\label{eq:boundary-identification}
 U_*(t)=R_t(U_*(t)),\qquad f_y(t)=c_t(U_*(t)).
\end{equation}
Let $F$ be holomorphic on $\mathbb D$. If for a sequence of
distinct $t_j\to0$ with $|t_j|<1/32$ there are $U_j\in D_X$
satisfying $U_j=R_{t_j}(U_j)$ and $F(t_j)=c_{t_j}(U_j)$, then
\[
 F=f_y\quad\text{on }\mathbb D,\qquad
 3K+F(1^-)=\psi_{3\mathrm D}(y,0).
\]
\end{theorem}

\begin{proof}
We construct the layer transformation from the cubic bonds and
identify the constant at its fixed point by comparison with the
partition function of a periodic cube.

Label the sites of the cubic lattice by
\[
 (\ell,i_1,i_2)\longmapsto(-i_1,-i_2,\ell+i_1+i_2).
\]
The site $i=(i_1,i_2)$ of layer $\ell+1$ has three neighbours
$i+d$ in layer $\ell$, with $d\in D=\{0,e_1,e_2\}$. Denote the
minus-spin indicators on the two layers by $\eta_i$ and $n_i$,
respectively. We sum over $\eta$ at fixed $n$. By
\eqref{eq:model-p}, each minus spin contributes $ty^3$ to
\eqref{eq:normalized-partition-function} and each bond joining
two minus spins contributes $y^{-1}$. Assigning each bond to its
endpoint in the higher layer gives the activity
\begin{equation}\label{eq:layer-activity}
 a_i(n)=t\prod_{d\in D}\bigl[y+(1-y)n_{i+d}\bigr].
\end{equation}

Write $\eta_A=\prod_{i\in A}\eta_i$, with $\eta_\varnothing=1$,
and similarly for $n_A$. In each translation class $[A]$ take
the representative whose lexicographically first site is zero.
Changing $\eta_i$ from zero to one adds to the logarithm of the
boundary weight the quantity
\[
 H_i(U;\eta)=\sum_{[A]}U_A
       \sum_{x:\,i\in A+x}\eta_{(A+x)\setminus\{i\}} .
\]
Only this increment is needed on an infinite layer. Put
\[
 Y_i=a_i(n)e^{H_i(U;\eta)},\qquad
 P_i=\frac{Y_i}{1+Y_i}=\sum_C P_{i,C}(U;n)\eta_C .
\]
For positive weights, $Y_i$ is the ratio of the weights for
$\eta_i=1$ and $\eta_i=0$ with the other spins fixed. Thus $P_i$ is
the conditional probability that $\eta_i=1$. Its expansion involves
only sets $C$ with $i\notin C$. Taking the expectation of
$\eta_{A\setminus\{i\}}P_i$ at fixed $n$ and using
$\eta_B\eta_C=\eta_{B\cup C}$ gives the equations for the moments
$\Gamma_A$ of $\eta_A$,
\begin{equation}\label{eq:layer-moments}
 \Gamma_\varnothing=1,\qquad
 \Gamma_A=\sum_C P_{i,C}(U;n)\,
              \Gamma_{(A\setminus\{i\})\cup C},\qquad i=\min A .
\end{equation}
Here $A$ ranges over all nonempty finite subsets of $\Z^2$.
We use \eqref{eq:layer-moments} to define $\Gamma_A(U;n)$ also for
complex $t$ and $U$, without choosing a state on an infinite layer.

\smallskip
\noindent\emph{Contraction.}
For $g(n)=\sum_B g_B n_B$ use the norm
\[
 \|g\|_{\mathcal A}=\sum_B(1+2|B|)|g_B|.
\]
This gives a Banach algebra since $n_Bn_C=n_{B\cup C}$ and
$1+2|B\cup C|\le(1+2|B|)(1+2|C|)$. For a series in $\eta$ use
the sum of the $\mathcal A$-norms of its coefficients. Either norm
bounds the absolute value on every spin configuration. In
\eqref{eq:layer-activity} the coefficients of the product are
nonnegative and sum to one. Its degree is at most three, so
$\|a_i\|_{\mathcal A}\le7|t|$. There are $|A|$ translates of $A$
containing $i$, whence $\|H_i\|\le\|U\|_X$. For $U\in D_X$ and
$|t|\le1/32$, the geometric series for $(1+Y_i)^{-1}$ gives
\[
 \|Y_i\|\le\tfrac7{32}e^{1/4}<\tfrac13,\qquad
 \sum_C\|P_{i,C}\|_{\mathcal A}\le
 \frac{\|Y_i\|}{1-\|Y_i\|}\le\tfrac12 .
\]
With the empty component fixed at one, the right hand side of
\eqref{eq:layer-moments} is a contraction in the supremum norm
over the nonempty sets. Its unique bounded solution satisfies
$\sup_{A\ne\varnothing}\|\Gamma_A\|_{\mathcal A}\le1/2$, as is seen
by iteration from zero. It is translation covariant since the
choice of $i$ commutes with translation.

The derivative of $P_i$ in the direction $\dot U$ is
$Y_i H_i(\dot U;\eta)/(1+Y_i)^2$, of norm at most
$\tfrac34\|\dot U\|_X$.
Subtracting the two moment equations and moving the contraction
term to the left gives
\begin{equation}\label{eq:layer-moment-bound}
 \sup_A\|\Gamma_A(U)-\Gamma_A(W)\|_{\mathcal A}
 \le \frac{3/4}{1-1/2}\|U-W\|_X=\tfrac32\|U-W\|_X .
\end{equation}

To sum a function $g$ over translates, we collect its nonconstant
coefficients by translation class. Write
\[
 (\Pi g)_A=\sum_{B\in[A]}g_B,\qquad
 \|\Pi g\|_X\le\sum_B |B|\,|g_B|\le\tfrac12\|g\|_{\mathcal A}.
\]
At $U=0$ the sum over spins on a finite layer factorizes. We
include the interaction by integrating the moments as the
interaction varies from zero to $U$. This leads us to define
\begin{equation}\label{eq:layer-maps}
 \begin{aligned}
 g_t(U;n)&=\log(1+a_0(n))
       +\int_0^1\sum_{[A]}U_A\Gamma_A(sU;n)\,ds,\\
 R_t(U)&=\Pi g_t(U;\cdot),\qquad c_t(U)=g_t(U;0).
 \end{aligned}
\end{equation}
The logarithm vanishes at $t=0$. The finite-layer calculation
below verifies the integral formula.

The sum of the absolute coefficients of $a_0^m$ is $|t|^m$
and its degree is at most $3m$. Hence
\[
 \|\Pi\log(1+a_0)\|_X\le3\sum_{m\ge1}|t|^m\le\frac3{31},\qquad
 \|R_t(U)\|_X\le\frac3{31}+\tfrac14\|U\|_X<\tfrac14 .
\]
In comparing the integrals for $U$ and $W$, we vary first the
coefficients $U_A$ and then the argument of $\Gamma_A$. By
\eqref{eq:layer-moment-bound},
\[
 \|g_t(U)-g_t(W)\|_{\mathcal A}
 \le\left(\tfrac12+\tfrac32\|W\|_X\int_0^1s\,ds\right)\|U-W\|_X
 \le\tfrac{11}{16}\|U-W\|_X .
\]
Applying $\Pi$ and evaluating at $n=0$ proves
\eqref{eq:boundary-contraction}. Thus $R_t$ has a unique fixed
point $U_*(t)$ in $D_X$. The power series defining the conditional
probabilities and the iteration of \eqref{eq:layer-moments} converge
uniformly in the indicated norms, even on a slightly larger ball
in $X$. Consequently the maps in \eqref{eq:layer-maps} are
holomorphic in $t$ and $U$ in the interior. Iteration of $R_t$
from zero converges uniformly to $U_*(t)$, which is therefore
holomorphic for $|t|<1/32$. At $t=0$ all nonempty moments vanish,
so $U_*(0)=0$.

\smallskip
\noindent\emph{Identification with the normalized pressure.}
Take $0<t<1/32$ and a real $U\in D_X$ with only finitely many
nonzero coefficients up to translation. On a periodic layer
$S_L=(\Z/L\Z)^2$ with $N=L^2$ sites, put
\[
 T_L(n,\eta)=\prod_{i:\,\eta_i=1}a_i(n),\qquad
 v_U(n)=\exp\left(\sum_{x\in S_L}\sum_{[A]}U_A n_{A+x}\right),
\]
where we extend $n$ periodically. The change of lattice coordinates
has determinant one and is invertible modulo $L$. In the cyclic
product of $L$ transfer matrices each spin weight and each bond
factor in \eqref{eq:layer-activity} occurs once. Hence
\begin{equation}\label{eq:layer-trace}
 Q_{L^3}(t,y)=\Tr T_L^L .
\end{equation}
This is the usual transfer matrix argument~\cite[section~3.3]{FriedliVelenik}
with a whole layer as the state.

Let $\langle\cdot\rangle_{s,n}$ denote expectation with weights
proportional to $T_L(n,\eta)v_{sU}(\eta)$. Differentiating
$\log(T_Lv_{sU})(n)$ in $s$ and integrating gives
\[
 \log(T_Lv_U)(n)=\sum_{x\in S_L}\left\{\log(1+a_x(n))
    +\int_0^1\sum_{[A]}U_A\langle\eta_{A+x}\rangle_{s,n}\,ds\right\}.
\]
For each $A$ in this sum, the finite-layer moment differs from
$\Gamma_A(sU;\tau_x n)$ by $o(1)$ as $L\to\infty$, uniformly in
$s,x,n$, where $(\tau_x n)_i=n_{i+x}$. To see this, iterate
\eqref{eq:layer-moments} to a fixed depth $d$. Since $U$ has
finite support, $P_i$ is a function of finitely many indicators
and hence a multilinear polynomial in them. Only finitely many
sites occur in the first $d$ steps, and they remain distinct
modulo $L$ for all sufficiently large $L$.
The finite moments satisfy the conditional identity at any site
of the set, so we can use the same sites in both calculations.
Setting the nonempty moments at depth $d$ to zero gives an error
of at most $2^{-d}$ in either calculation, since the moments are
bounded by one and each step contracts by $1/2$. Taking first
$L\to\infty$ and then $d\to\infty$ proves the assertion.

Translating $A$ permutes the terms in $\sum_{x\in S_L}n_{A+x}$.
By absolute convergence we can therefore collect the coefficients
by translation class as in \eqref{eq:layer-maps}, obtaining
\[
 \frac1N\log\frac{(T_Lv_U)(n)}{v_U(n)}
 =c_t(U)+\frac1N\sum_{x\in S_L}\sum_{[A]}
       \bigl(R_t(U)-U\bigr)_A\,n_{A+x}+o(1).
\]
The absolute value of the double sum divided by $N$ is at most
$\|R_t(U)-U\|_X$. Denote the minimum and maximum of the left hand
side over $n$ by $b_L^-$ and $b_L^+$. Positivity gives
\[
 e^{kNb_L^-}v_U\le T_L^kv_U\le e^{kNb_L^+}v_U .
\]
In particular $(T_L^L)(n,n)v_U(n)\le(T_L^Lv_U)(n)$.
For a lower bound use $T_L(n,0)=1$, $v_U(0)=1$ and
$v_U(n)\le e^{N/4}$. Thus
\[
 e^{-N/4+(L-1)Nb_L^-}
 \le (T_L^L)(0,0)=\sum_n(T_L^{L-1})(0,n)
 \le Q_{L^3}(t,y)\le 2^N e^{LNb_L^+}.
\]
Taking logarithms, dividing by $L^3$ and letting $L\to\infty$
gives, by \eqref{eq:model-pressure-Q} and \eqref{eq:physical-germ},
\begin{equation}\label{eq:layer-residual}
 |f_y(t)-c_t(U)|\le\|R_t(U)-U\|_X .
\end{equation}
By truncation and \eqref{eq:boundary-contraction}, the bound
\eqref{eq:layer-residual} holds for every real $U\in D_X$.
Iteration from zero gives a real fixed point for real $t$.
At this fixed point the bound vanishes, proving
\eqref{eq:boundary-identification} for $0<t<1/32$. Holomorphy
extends the identity to $|t|<1/32$ and uniform convergence of
the iterates gives continuity up to the boundary.

\smallskip
\noindent\emph{Uniqueness.}
By \eqref{eq:boundary-contraction}, $U_j=U_*(t_j)$. The identification
just proved gives $F(t_j)=f_y(t_j)$. Since the limit point $0$ lies
in $\mathbb D$, the identity theorem gives $F=f_y$ throughout
$\mathbb D$. Equation~\eqref{eq:unique-endpoint} gives the common
zero-field limit.
\end{proof}

In particular, the exact pressure at a sequence of positive fields
tending to infinity fixes $f_y$ throughout the disk. To reach smaller fields we need only continue the
normalized pressure $f_y$. For $0<y<1$, substituting \eqref{eq:boundary-identification} in
\eqref{eq:universal-rows} recovers the same $\Pal_n(y)$ as differential
Galois descent. Varying the temperature then fixes every integer
$a_{n,k}$ by theorem~\ref{thm:pressure-uniqueness}.

\subsection{Stability up to zero field}
\label{sec:boundary-stability}

For approximate data we bound the errors on a disk about $t=0$
and use the positivity properties of the magnetization to control
their effect at smaller fields. For a holomorphic
$F$ on $\mathbb D$ with $F(0)=0$ set $M_F(t)=1-2tF'(t)$.
We call $F$ admissible if
\begin{equation}\label{eq:scalar-positivity}
 \Re M_F(t)\ge0\quad(t\in\mathbb D),\qquad
 0\le M_F(s)\le1\quad(0<s<1).
\end{equation}
The second condition includes real-valuedness.  The normalized pressure $f_y$
is admissible by \eqref{eq:response-positive}, the locally uniform
convergence above and the finite-volume magnetization bounds
\eqref{eq:magfinite}--\eqref{eq:magpos}.

\begin{theorem}[Stability of the normalized pressure]
\label{thm:boundary-stability}
Let $R_t$ and $c_t$ be as in theorem~\ref{thm:layer-pressure}
and let $F$ be admissible. Fix
$0<r_0<1/32$ and let $v(t)\in D_X$ on $|t|\le r_0$, with no
continuity assumption.  Put
\begin{equation}\label{eq:boundary-residuals}
 \varepsilon=\sup_{|t|\le r_0}\|v(t)-R_t(v(t))\|_X,\qquad
 \eta=\sup_{|t|\le r_0}|F(t)-c_t(v(t))|,\qquad
 \delta=\eta+2\varepsilon .
\end{equation}
For $r_0<r<R<1$ and $\theta=\log(R/r)/\log(R/r_0)$,
\begin{equation}\label{eq:scalar-stability}
 \sup_{|t|\le r}|F(t)-f_y(t)|
 \le \delta^\theta[-2\log(1-R)]^{1-\theta}.
\end{equation}
The real radial limit $F(1^-)$ exists.  Set $A=\log(1/r_0)$ and
$\theta_h=h/(A-h)$.  For $0<h<A/2$,
\begin{equation}\label{eq:scalar-endpoint}
 |3K+F(1^-)-\psi_{3\mathrm D}(y,0)|
 \le h+\delta^{\theta_h}[-2\log(1-e^{-h})]^{1-\theta_h}.
\end{equation}
If both residuals vanish, $F=f_y$ on $\mathbb D$ and the zero-field
pressures agree. For fixed $r_0$ the error at zero field is
$O(\log\log(1/\delta)/\log(1/\delta))$ as $\delta\downarrow0$,
uniformly in $K$.
\end{theorem}

\begin{proof}
The triangle inequality and \eqref{eq:boundary-contraction} give
$\|v-U_*\|_X\le\varepsilon+\frac12\|v-U_*\|_X$ on the inner disk.
Thus $|F-f_y|\le\eta+2\varepsilon$ there.  For any admissible $F$,
Schwarz's lemma applied to $(M_F-1)/(M_F+1)$ gives
$|F'(t)|\le(1-|t|)^{-1}$.  Radial integration yields
$|F(t)|\le-\log(1-|t|)$.  Applying this to both functions on
$|t|=R$ and using Hadamard's three-circles theorem proves
\eqref{eq:scalar-stability}.  If $\delta=0$, the identity theorem
applies directly.

On $0<s<1$, \eqref{eq:scalar-positivity} gives
$0\le F'(s)\le1/(2s)$.  In particular the limit exists and
\[
 0\le F(1^-)-F(e^{-2h})\le h .
\]
The increment for $f_y$ lies in the same interval, so the two
increments differ by at most $h$.  Take $r=e^{-2h}$ and $R=e^{-h}$
in \eqref{eq:scalar-stability} and use \eqref{eq:unique-endpoint}
to obtain \eqref{eq:scalar-endpoint}.  Finally put
$b=\log(1/\delta)$ and choose $h=A\log b/b$ for large $b$.
Then $\theta_h\ge h/A$, $\delta^{\theta_h}\le1/b$ and
$-2\log(1-e^{-h})=O(\log b)$, as required.
\end{proof}

\paragraph*{A bound from finitely many coefficients.}
The residual bounds concern the entire inner disk.  The inverse
transform \eqref{eq:inverse-moment} lets us use arithmetic data instead.
If $F$ is admissible and $[t^m]F=[t^m]f_y$ for $1\le m\le N$, then
\begin{equation}\label{eq:coefficient-stability}
 \sup_{|t|\le r_0}|F(t)-f_y(t)|
 \le \frac{2r_0^{N+1}}{(N+1)(1-r_0)} .
\end{equation}
Indeed, the $m$th Fourier coefficient of $\Re M_F$ on $|t|=r$
is $-m r^m[t^m]F$ for $m\ge1$.  Its modulus is at most the mean,
which is one.  Letting $r\uparrow1$ gives $|[t^m]F|\le1/m$.
Summing the two tails gives \eqref{eq:coefficient-stability}.
Using this bound for $\delta$ in \eqref{eq:scalar-stability} and
\eqref{eq:scalar-endpoint} gives both estimates directly from the
coefficients.

\subsection{A functional equation for the density of minus spins}
\label{sec:density-equation}

We can also determine the pressure from a scalar functional
equation for the density of minus spins. We will derive the
equation from the cubic bonds and show how to pass in both
directions between its coefficients and the polynomials obtained
by differential Galois descent.

Fix $0<y\le1$ and let $t=e^{-2h}$ with $h>0$. By
\eqref{eq:model-mean}, \eqref{eq:newton} and
theorem~\ref{thm:pressure-uniqueness}, the mean fraction $\rho_y$
of minus spins in the thermodynamic limit satisfies
\begin{equation}\label{eq:minus-density}
 \rho_y(t)=t f_y'(t)=-\sum_{m\ge1}G_m(y)t^m,\qquad
 1-2\rho_y(t)=\partial_h\psi_{3\mathrm D}(y,h).
\end{equation}
As in section~\ref{sec:stabilization}, the lattice gas has activity
$\omega=at$ and pair weight $q$, where $a=y^3$ and $q=y^{-1}$.
We use the Mayer relation between density and
activity~\cite{MayerMayer,PulvirentiTsagkarogiannis,JansenKunaTsagkarogiannis}.
For the Ising model, Rushbrooke and Scoins~\cite{RushbrookeScoins1955}
separated the contributions of single sites and neighbouring pairs
from those of multiply connected sets of sites. We isolate the
Bethe contribution~\cite{Bethe1935} by comparing the cubic lattice
with the regular tree $T_6$ of degree six. Joyce and
Mahal~\cite{JoyceMahal1991} studied the high-field expansion in the
Bethe approximation. For loop corrections on the cubic lattice see
Montanari and Rizzo~\cite[section~3.1]{MontanariRizzo2005}.

For $G=\Z^3$ or $T_6$ fix a vertex $o$. The Mayer factor
$F_q(x,x')$ is $-1$ for $x=x'$, $q-1$ for adjacent vertices and
zero otherwise. Let $\mathscr D_j$ be the two-connected simple
graphs on $j$ labels, including the single edge for $j=2$. Put
\begin{equation}\label{eq:density-blocks}
 S_{j,G}=\sum_{x_2,\ldots,x_j\in V(G)}
     \sum_{H\in\mathscr D_j}\prod_{\{i,k\}\in E(H)} F_q(x_i,x_k),
 \qquad x_1=o .
\end{equation}
Different labels may occupy the same vertex. The factor $-1$
implements exclusion in the graph expansion~\cite{IkedaNisizima}.
Each sum is finite since all contributing vertices lie within
distance $j-1$ of $o$. For the cubic Ising cluster sums see
refs.~\cite{RushbrookeScoins1962,RushbrookeScoinsErratum}.

Define the rooted block series and the cubic lattice correction by
\begin{equation}\label{eq:density-kernel}
 \Phi_{G,y}(r)=\sum_{j\ge2} S_{j,G}\frac{r^{j-1}}{(j-1)!},\qquad
 \Phi_y=\Phi_{\Z^3,y},\qquad
 \mathcal I_y=\Phi_y-\Phi_{T_6,y}.
\end{equation}
Thus $\mathcal I_y$ is specified independently of the pressure.
The tree contribution can be expressed in terms of
\[
 A_y(r)=\frac{1-2r+\sqrt{1+4(q-1)r(1-r)}}{2},\qquad A_y(0)=1 .
\]

\begin{theorem}[Uniqueness from the density equation]
\label{thm:density-uniqueness}
For $0<y\le1$ the series in \eqref{eq:density-kernel} converge for
$|r|<a^2/32$. The functional equation
\begin{equation}\label{eq:density-functional}
 \rho=at\,e^{\Phi_y(\rho)}
     =at\,\frac{A_y(\rho)^6}{(1-\rho)^5}\,e^{\mathcal I_y(\rho)}
\end{equation}
has a unique holomorphic solution near $t=0$ with $\rho(0)=0$.
It is the physical density $\rho_y(t)$. With $r=\rho_y(t)$,
the normalized pressure near $t=0$ is
\begin{equation}\label{eq:density-pressure}
 f_y(t)=\int_0^t\frac{\rho_y(s)}s\,ds
       =r+\int_0^r\Phi_y(v)\,dv-r\Phi_y(r).
\end{equation}
If $F$ is holomorphic on $\mathbb D$, $F(0)=0$ and $tF'(t)$
satisfies \eqref{eq:density-functional} near zero, then
$F=f_y$ on $\mathbb D$ and $3K+F(1^-)=\psi_{3\mathrm D}(y,0)$.
\end{theorem}

\begin{proof}
Let $C_{j,G}$ be the sum in \eqref{eq:density-blocks} over all
connected graphs, with $C_{1,G}=1$, and put
\[
 R_G(\omega)=\sum_{j\ge1} C_{j,G}\frac{\omega^j}{(j-1)!}.
\]
On a periodic cube the product $\prod_{i<k}(1+F_q(x_i,x_k))$
vanishes at coincident positions and otherwise gives the pair
weight of the occupied set. Summing over ordered positions with
weight $\omega^j/j!$ thus gives $Q_V$. On expanding the product,
the logarithm selects connected graphs by the exponential formula.
Applying $V^{-1}\omega\partial_{\omega}$ distinguishes one label
and fixes its position at $o$ by translation invariance. For each
$j$ the rooted sum agrees with that on $\Z^3$ once $L>2j$.
Hence $R_{\Z^3}(at)=\rho_y(t)$ coefficientwise.

Each rooted connected graph is an unordered collection of blocks
incident to the root, with a rooted connected graph attached at
each other vertex of each such block. This decomposition is unique
by splitting at the cut vertices, with each bridge counted as a
single-edge block. With the position of a cut vertex fixed, the
position sums in the different branches factor, since even labels
in different branches may coincide in position. Transitivity makes
each attached series independent of its root position. The
exponential formula for the collection of incident blocks gives
\begin{equation}\label{eq:rooted-density}
 R_G(\omega)=\omega\exp\!\bigl(\Phi_{G,y}(R_G(\omega))\bigr).
\end{equation}
In particular the factor $1/(j-1)!$ in \eqref{eq:density-kernel}
accounts for the $j-1$ labels other than the root of a block.

On $T_6$ let $p$ be the ratio of the occupied and empty weights
at the root of a branch with five successors. Summing over the
successors and then over the six branches at the full root gives
\[
 p=\omega\left(\frac{1+qp}{1+p}\right)^5,\qquad
 r=R_{T_6}(\omega)=\frac{p(1+qp)}{1+2p+qp^2}.
\]
Indeed, on a finite tree ball $G$ the occupation probability at
the root is $\omega_o\partial_{\omega_o}\log P_G$.
Differentiating before setting all activities equal selects exactly
the connected graphs rooted at $o$. Each coefficient stabilizes
once the ball contains all connected contributions of that order.
Eliminating $p$ gives $p=r/A_y(r)$ and
$\omega=r(1-r)^5/A_y(r)^6$. Thus
\eqref{eq:rooted-density} yields
$\Phi_{T_6,y}(r)=6\log A_y(r)-5\log(1-r)$.
For $|r|<a^2/32$ we have $|4(q-1)r(1-r)|<1$, since
$(q-1)a^2\le1$. The chosen square root is analytic there, and
$A_y^2+(2r-1)A_y=qr(1-r)$ rules out a zero of $A_y$ since
$A_y(0)=1$. This proves convergence of the tree series.

For the cubic lattice, $\rho_y'(0)=a>0$. The bound $|G_m(y)|\le1$
in the proof of theorem~\ref{thm:pressure-uniqueness} gives, on
$|t|=a/4$ and for $|r|<a^2/32$,
\[
 |\rho_y(t)-at-r|\le\frac{|t|^2}{1-|t|}+|r|
       <\frac{a^2}{12}+\frac{a^2}{32}<|at|.
\]
By Rouch\'e's theorem, $\rho_y(t)=r$ has a unique simple root
$t=\tau_y(r)$ in $|t|<a/4$. It depends holomorphically on $r$.
By \eqref{eq:rooted-density}, the cubic block series in
\eqref{eq:density-kernel} is the Taylor series of
\begin{equation}\label{eq:density-inverse}
 \Phi_y(r)=\log\frac{r}{a\,\tau_y(r)} .
\end{equation}
The quotient is nonzero and has removable value one at zero.
Choosing the logarithm that vanishes there proves convergence on
$|r|<a^2/32$, with the finite graph sums taken at each order
before summing the series.

The factor $t$ in \eqref{eq:density-functional} is decisive.
The coefficient of $t^m$ on the right involves only coefficients
of $\rho$ of orders less than $m$. Starting with $\rho(0)=0$,
the equation therefore fixes every coefficient, beginning with
$[t]\rho=a$. The physical density supplies a convergent solution.
Integrating $\rho_y(t)/t$ fixes the normalized pressure since
$f_y(0)=0$.
Equivalently, \eqref{eq:density-inverse} gives
\[
 \frac{d}{dr}f_y(\tau_y(r))=r\,\frac{\tau_y'(r)}{\tau_y(r)}
                          =1-r\Phi_y'(r),
\]
which proves \eqref{eq:density-pressure}. If $tF'(t)$ satisfies
\eqref{eq:density-functional}, the recursion gives $tF'(t)=\rho_y(t)$
near zero and $F(0)=0$ gives $F=f_y$ there. The identity theorem
extends this equality to $\mathbb D$, and \eqref{eq:unique-endpoint}
gives the zero-field pressure.
\end{proof}

The first difference between the cubic lattice and the tree comes
from a square. The two graphs have the same degree and no triangles,
so the counts for connected placements on at most three distinct
sites agree, including all coincidences. On four distinct sites
only a four-cycle contributes to the difference at order $r^3$.
There are three labelled four-cycles, each with $6\cdot4$ rooted
embeddings in $\Z^3$ and none in $T_6$. Thus
\[
 \mathcal I_y(r)=\frac{3\cdot6\cdot4}{3!}(q-1)^4r^3+O(r^4)
                =12(q-1)^4r^3+O(r^4).
\]

\paragraph*{Recovery of the integer coefficients.}
For $0<y<1$ we can write the functional equation directly for
$\calB$. With $u=(1-t)/(1+t)$ we have $t\partial_t\xi=u\xi$.
Differentiating \eqref{eq:ftransform} gives
$\rho_y(t)=t/(1+t)-u\calB(\xi,y)$, so \eqref{eq:density-functional}
becomes
\begin{equation}\label{eq:arithmetic-functional}
 u\calB(\xi,y)=\frac{t}{1+t}
    -at\exp\!\left[\Phi_y\!\left(\frac{t}{1+t}-u\calB(\xi,y)\right)\right],
 \qquad \xi=\frac{(1-y)t}{(1+t)^2}.
\end{equation}
At order $t^n$ the only term involving $\Pal_n(y)$ is $(1-y)^n \Pal_n(y)$
on the left. Thus the equation determines every $\Pal_n(y)$ recursively,
before any analytic continuation.

Applying Lagrange inversion~\cite[section~5.4]{StanleyEC2} to
\eqref{eq:density-functional}, we find
\[
 -G_m(y)=[t^m]\rho_y(t)=\frac{a^m}{m}[r^{m-1}]e^{m\Phi_y(r)} .
\]
Substitution in the moment transform \eqref{eq:moment} yields
\begin{equation}\label{eq:blocks-to-polynomials}
 (1-y)^n \Pal_n(y)=\frac12\binom{2n}{n}
 -\sum_{m=1}^n\binom{2n}{n+m}\frac{a^m}{m}
                  [r^{m-1}]e^{m\Phi_y(r)} .
\end{equation}
This formula gives $\Pal_n(y)$ from the block sums through order $n$.
The values of $\Pal_n$ at $2n+1$ distinct temperatures determine
the integers $a_{n,k}$ for that $n$ by \eqref{eq:degree}.

Conversely, \eqref{eq:inverse-moment} recovers every $G_m(y)$ from
the $\Pal_n(y)$ and hence $\rho_y(t)=t\varphi_y(t)$. By
\eqref{eq:density-inverse}, $\Phi_y(r)=\log(\varphi_y(\tau_y(r))/a)$.
A second application of Lagrange inversion gives, for $j\ge1$,
\begin{equation}\label{eq:polynomials-to-blocks}
 [r^j]\Phi_y(r)=\frac1j[t^{j-1}]\frac{\varphi_y'(t)}{\varphi_y(t)^{j+1}}
             =-\frac1j[t^j]\left(\frac{t}{\rho_y(t)}\right)^j .
\end{equation}
At $y=1$ the correction $\mathcal I_1$ vanishes,
$A_1(r)=1-r$ and \eqref{eq:density-functional} gives
$\rho_1(t)=t/(1+t)$. The values $\Pal_n(1)$ follow by polynomial
continuation.

\subsection{Differential transcendence of the pressure and the density}
\label{sec:magnetic-transcendence}

For the regular tree of degree six the fugacity is algebraic in
the density near zero. We will show that at all but countably many
positive temperatures the cubic lattice correction satisfies no
algebraic differential equation in the density. We first study the
pressure as a function of the magnetic fugacity, keeping the
isotropic coupling $K$ fixed.\footnote{In the anisotropic zero-field
model we differentiated in the common transverse variable for
$K_2=K_3$ with $K_1$ independent~\cite[theorem~3.1]{LiLiQiSun}.
For differentiation in the isotropic coupling at all but countably
many fixed reduced fields see~\cite{LuoTian1,LuoTian2}.}

A germ or formal series $g(x)$ is differentially algebraic over
$E(x)$ if it satisfies a nonzero polynomial relation over $E(x)$
in $g$ and finitely many of its derivatives. We regard the elements
of $E$ as constants. In the absence of such a relation we call $g$
differentially transcendental. If the relation can be taken to be
linear and homogeneous, $g$ is called D-finite or
holonomic~\cite{StanleyDF,AitElManssour}.

\begin{theorem}[Differential transcendence of the cubic lattice correction]
\label{thm:magnetic-transcendence}
Fix $0<y<1$ transcendental over $\Q$. The difference
$\mathcal I_y(r)=\Phi_{\Z^3,y}(r)-\Phi_{T_6,y}(r)$ is differentially
transcendental over $\C(r)$. The normalized pressure $f_y(t)$ and
the density $\rho_y(t)$ are differentially transcendental over
$\C(t)$, and $\calF(\xi,y)$ and $\calB(\xi,y)$ over $\C(\xi)$.

For indeterminate $y$ let $E_0=\C((y))$ be the field of formal
Laurent series in $y$. Then $f(t,y)$ is differentially
transcendental over $E_0(t)$, and $\calF$ and $\calB$ over $E_0(\xi)$.
\end{theorem}

\begin{proof}
First keep $y$ indeterminate. In a box with plus boundary
conditions a set $S$ of reversed spins contributes
$t^{|S|}y^{|\partial S|/2}$ to the normalized partition sum.
The boundary size bounds the volume of $S$. By
lemma~\ref{lem:magnetic-degree} the bound survives passage to the
logarithm per spin and is sharp for cubes.
Thus in $f(t,y)=\sum_{s\ge0}C_s^*(t)y^s$, with $\phi(s)=(s/3)^{3/2}$,
\[
 \deg_t C_s^*\le\phi(s),\qquad
 \deg_t C_{3\ell^2}^*=\ell^3,\qquad
 \phi(3\ell^2)-\phi(3\ell^2-1)=\frac{\ell}{2}+O(\ell^{-1}).
\]
By lemma~\ref{lem:degreegap} these growing gaps exclude any
algebraic differential equation for $f$ in $t$ over $E_0(t)$.

Since $\C(y)\subset\C((y))$, the same holds over $\C(y)(t)$.
In \eqref{eq:newton} the coefficient of $t^m$ is
$-G_m(y)/m\in\Q[y]$. Lemma~\ref{lem:magnetic-specialization} thus
gives differential transcendence over $\C(t)$ for every
transcendental $y$ in $(0,1)$. By theorem~\ref{thm:pressure-uniqueness}
the specialized series is the Taylor series of $f_y$.

In both cases \eqref{eq:ftransform} gives
\[
 f(t,y)=\log(1+t)-\calF(\xi,y),\qquad
 \xi=\frac{(1-y)t}{(1+t)^2}.
\]
The substitution is rational with derivative $1-y\ne0$ at zero.
By the chain rule the change from $\xi$-derivatives to
$t$-derivatives is triangular with nonzero diagonal entries
$(\partial_t\xi)^j$. Thus an algebraic differential equation for
$\calF$ would give one for its composite in $t$. Since $\log(1+t)$
is differentially algebraic, so would be $f$, a contradiction.

If $xg'(x)$ is differentially algebraic, so is $g'$. An equation
for $g'$ gives one for $g$ by shifting the derivative orders by
one. This proves the assertions for $\rho_y=t f_y'$ and
$\calB=\xi\partial_\xi\calF$.

Finally, solving \eqref{eq:density-functional} for the fugacity gives
\begin{equation}\label{eq:tree-inverse}
 \tau_y(r)=\frac{r(1-r)^5}{y^3 A_y(r)^6}
             \exp\bigl(-\mathcal I_y(r)\bigr).
\end{equation}
The prefactor is the fugacity on the tree and is algebraic in $r$.
If $\mathcal I_y$ were differentially algebraic, so would be
$\tau_y$, by closure under multiplication and
composition~\cite[propositions~3.6 and~3.7]{AitElManssour}.
Since $\tau_y'(0)=y^{-3}\ne0$, its local inverse $\rho_y$
would also be differentially algebraic~\cite[proposition~3.9]{AitElManssour},
a contradiction.
\end{proof}

\subsection{Magnetization and reduced magnetic susceptibility}
\label{sec:magnetic-response}

Under spin reversal the magnetization changes sign and the
susceptibility is invariant. We obtain both responses from the
same trace by using the two eigenspaces of the Galois involution.

Put $E=\Q(y)$ and recall that $\sigma$ sends $t$ to $t^{-1}$.
It fixes $\xi$ and changes the sign of $u=(1-t)/(1+t)$. If
$\sigma(b)=-b$, then $b/u$ belongs to the fixed field. Thus
theorem~\ref{thm:fixed} gives
\begin{equation}\label{eq:magnetic-eigenspaces}
 E(t)=E(\xi)\oplus uE(\xi).
\end{equation}
The derivation $\partial_\xi$ commutes with $\sigma$, whereas
$\partial_h=-2t\partial_t$ anticommutes with it. Since
$\partial_h\xi=-2u\xi$ and $\partial_h u=1-u^2=w$, we have
for $a,b\in E(\xi)$
\begin{equation}\label{eq:field-action}
 \partial_h a=-2u\xi\,\partial_\xi a,\qquad
 \partial_h(ub)=w b-2u^2\xi\,\partial_\xi b .
\end{equation}
Here $u^2$ and $w$ belong to the fixed field by \eqref{eq:anti}.

For a periodic cube write the normalized trace in
\eqref{eq:invariant-magnetization} as
\begin{equation}\label{eq:response-trace}
 \mathscr T_V(\xi,y)=\frac1V\Tr\!\left((1-\xi\Omega)^{-1}\right)
                    =1+2\calB_V(\xi,y).
\end{equation}
The trace is taken on the algebra $A_V$ of theorem~\ref{thm:fold}
after extension of scalars to $E(\xi)$. For $0<y<1$ and $h\ne0$,
\eqref{eq:invariant-magnetization} and \eqref{eq:field-action} give
\begin{equation}\label{eq:finite-field-response}
 \begin{aligned}
 \partial_h\psi_V(y,h)&=u\,\mathscr T_V(\xi,y),\\
 \partial_h^2\psi_V(y,h)&=w\,\mathscr T_V(\xi,y)
                -2u^2\xi\,\partial_\xi\mathscr T_V(\xi,y).
 \end{aligned}
\end{equation}

By \eqref{eq:foldseries} and
\eqref{eq:finite-fourier-coefficient} the Taylor coefficients
of $\mathscr T_V(\xi_0 w,y)$ at $w=0$ are the moments $m_{V,n}(y)$.
They lie in $[0,1]$ by \eqref{eq:moment-order}. The Taylor series
therefore converges throughout $|w|<1$, so the rational function
has no pole in this disk. We obtain
\begin{equation}\label{eq:trace-limit}
 \begin{aligned}
 \mathscr T_V(\xi_0 w,y)&=1+\sum_{n\ge1}m_{V,n}(y)w^n,\\
 \lim_{L\to\infty}\mathscr T_V(\xi_0 w,y)
 &=1+\sum_{n\ge1}m_n(y)w^n=1+2\calB(\xi_0 w,y).
 \end{aligned}
\end{equation}
Indeed, on $|w|\le r<1$ the terms of positive order and their
derivatives with respect to $w$ are bounded by $r^n$ and
$nr^{n-1}$, respectively. Both bounds are summable. For $L>2N$
the first $N$ coefficients already have their limiting values by
\eqref{eq:bulk-moments}. This proves locally uniform convergence
of the trace and its derivative. The limit is analytic in the disk.
The decomposition under spin reversal in \eqref{eq:magnetic-eigenspaces}
applies at finite volume and imposes no rationality condition on
this limit. Since $\xi\partial_\xi=w\partial_w$, we can take
the limit in both lines of \eqref{eq:finite-field-response}.

The series for $\calF$ in \eqref{eq:field} is analytic in $w$
for $|w|<1$, so the formal identity $\xi\partial_\xi\calF=\calB$
in \eqref{eq:FBprimitive} holds there analytically.
Differentiating the limiting pressure thus gives the same two
functions as taking the limits of the finite-volume derivatives.
For $h\ne0$ the magnetization per spin is
\begin{equation}\label{eq:magnetization}
 m(y,h)=\partial_h\psi_{3\mathrm D}(y,h)
       =u\bigl[1+2\calB(\xi,y)\bigr].
\end{equation}
The reduced magnetic susceptibility per spin is
\begin{equation}\label{eq:magnetic-susceptibility}
 \partial_h m(y,h)=w\bigl[1+2\calB(\xi,y)\bigr]
                       -4u^2\xi\,\partial_\xi\calB(\xi,y).
\end{equation}
At $y=1$ direct differentiation of $\log(2\cosh h)$ gives
$m(1,h)=u$ and $\partial_h m(1,h)=w$. For $h>0$ the nonnegative
coefficients in \eqref{eq:trace-limit} and the upper bound
\eqref{eq:magpos} give $u\le m(y,h)\le1$.

Differentiating $V^{-1}\log Z_V$ twice in $h$ at fixed $K$ gives
$\partial_h^2\psi_V=V^{-1}\operatorname{Var}(\sum_i\sigma_i)$~\cite[eq.~(3.7) and exercise~3.4]{FriedliVelenik}. Hence
$\partial_h m\ge0$ on either side of zero field. With $m$ in units
of the magnetic moment of one spin and $H$ in energy units, the
isothermal susceptibility per spin is
$(\partial m/\partial H)_T=(k_BT)^{-1}\partial_h m$.

\paragraph*{The physical branch of the density equation.}
For $h>0$ the susceptibility is strictly positive. Indeed, on
an even periodic cube condition on the spins of one sublattice.
The remaining $V/2$ spins are conditionally independent and the
absolute value of each local reduced field is at most $h+6K$.
The conditional variance of each spin is at least $\sech^2(h+6K)$.
The law of total variance and the convergence of the second
derivative therefore give
\begin{equation}\label{eq:density-monotone}
 4t\rho_y'(t)=\partial_h^2\psi_{3\mathrm D}(y,h)
      \ge\tfrac12\sech^2(h+6K)>0 .
\end{equation}
Thus $\rho_y$ has a real analytic inverse $\tau_y$ on
$0<r<r_+(y)$, where $r_+(y)=\lim_{t\uparrow1}\rho_y(t)\le1/2$.
Equation~\eqref{eq:density-inverse} continues $\Phi_y$ along this
interval. Denote the continuation by $\widehat\Phi_y$. Since
$\tau_y(r)\to1$ as $r\uparrow r_+$, its endpoint value is
$\widehat\Phi_y(r_+)=\log(r_+/a)$. Continuing
\eqref{eq:density-pressure} along this branch and taking the
zero-field limit gives
\begin{equation}\label{eq:density-endpoint}
 \psi_{3\mathrm D}(y,0)=3K+r_++\int_0^{r_+}\widehat\Phi_y(v)\,dv
                  -r_+\log(r_+/a).
\end{equation}
This argument requires convergence of the graph series
\eqref{eq:density-kernel} only near zero density.

\subsection{Integral representations and spontaneous magnetization}
\label{sec:pressure-integral}

At zero field the series for $\calF$ converges, but the series
for $\calB$ need not. The magnetization nevertheless stays bounded.
We will use this fact to express the pressure as an integral with
a bounded integrand.

For $0<y<1$ the two branches in \eqref{eq:anti} meet at $u=0$.
To retain the factor $u$ in \eqref{eq:magnetization}, we use
the positive branch in the primitive \eqref{eq:FBprimitive}.
Put $s=(1-u^2)\xi_0$. Then
$ds/s=-2u\,du/(1-u^2)$, which gives the kernel
\begin{equation}\label{eq:regularized-kernel}
 \calK(y,u)=\frac{2u}{1-u^2}\calB\bigl((1-u^2)\xi_0,y\bigr)
           =u\sum_{n\ge1}m_n(y)(1-u^2)^{n-1},
 \qquad 0<u<1 .
\end{equation}
The series follows from \eqref{eq:trace-limit}. At $u=\tanh h>0$,
\begin{equation}\label{eq:Kbound}
 \calK(y,u)=\frac{m(y,h)-u}{1-u^2},\qquad
 0\le\calK(y,u)\le\frac{1-u}{1-u^2}=\frac1{1+u}.
\end{equation}
Thus the kernel is bounded at both ends. The apparent pole at
$u=1$ cancels because $\calB(0,y)=0$, and the series gives
$\calK(y,1)=m_1(y)$ by continuity.

As $s$ runs from $0$ to $\xi_0\sech^2 h$, the positive square root
$u=\sqrt{1-s/\xi_0}$ runs from $1$ to $|\tanh h|$.
Reversing the limits of integration in \eqref{eq:FBprimitive}
therefore gives, for $h\ne0$,
\begin{equation}\label{eq:Kpressure}
 \psi_{3\mathrm D}(y,h)=\log(2\cosh h)-\frac34\log y
                      -\int_{|\tanh h|}^1\calK(y,u)\,du .
\end{equation}
By \eqref{eq:Kbound} the integral over $0<u<|\tanh h|$ is at most
$\log(1+|\tanh h|)$. Thus \eqref{eq:Kpressure} extends continuously
to $h=0$ with lower limit zero. Since $m_n(1)=0$ for $n\ge1$,
the kernel vanishes at $y=1$ and the same formula holds.

\begin{corollary}[Differential transcendence of the integral kernel]
\label{cor:KDT}
At $u=1$ the germ of $\calK(y,u)$ is differentially transcendental
over $\C((y))(u)$ for indeterminate $y$, and over $\C(u)$ for
each fixed $0<y<1$ transcendental over $\Q$.
\end{corollary}
\begin{proof}
On the branch $u=\sqrt{1-\xi/\xi_0}$ with $u(0)=1$,
\eqref{eq:regularized-kernel} gives
\[
 \calB(\xi,y)=\frac{1-u^2}{2u}\calK(y,u).
\]
Differential algebraicity of the kernel would imply that of
$\calB$ by algebraic substitution, contrary to
theorem~\ref{thm:magnetic-transcendence}.
\end{proof}

\paragraph*{Onsager's logarithmic integral.}
At zero field Onsager~\cite{Onsager} expressed the square-lattice
pressure in terms of a logarithmic integral over two angles
(appendix~\ref{app:dimensional-reduction}). A direct extension to
the simple cubic lattice would introduce a third angle. We will
exclude this form for the field-dependent pressure even if we
allow any finite number of angles.

\begin{theorem}[Exclusion of Onsager-type integrals at fixed temperature]
\label{thm:magnetic-onsager}
Fix $0<y<1$ transcendental over $\Q$. On any nonempty open
interval of positive or negative fields the pressure of the isotropic
simple cubic model is differentially transcendental over $\C(\xi)$
and over $\C(h)$. In particular, it is non-holonomic in each variable.

On such an interval there is no representation
\begin{equation}\label{eq:excluded-onsager}
 \psi_{3\mathrm D}(y,h)=A(\xi,y)+\sum_{\ell=1}^N c_\ell(y)
 \int_{\mathbb T^{m_\ell}}\log P_\ell(\xi,y,\mathbf z)
 \prod_{j=1}^{m_\ell}\frac{dz_j}{2\pi i z_j}
\end{equation}
under the following hypotheses. The integers $N,m_1,\ldots,m_N$
are arbitrary and positive. Each $z_j=e^{i\theta_j}$ traverses the
unit circle once counterclockwise. At fixed $y$, $A$ is
differentially algebraic over $\C(\xi)$ and each $P_\ell$ is
algebraic over $\C(\xi,\mathbf z)$. In a neighbourhood of each
field value the formula is to hold with single-valued branches
of the logarithms holomorphic jointly in $\xi$ and $\mathbf z$
near the fixed tori.

Consequently \eqref{eq:excluded-onsager} cannot hold on any
nonempty open set of temperatures and fields, even with arbitrary
temperature dependence of the coefficients.
\end{theorem}
\begin{proof}
Since $0\le2\xi_0^n\Pal_n(y)=m_n(y)\le1$, both $\calF$ and $\calB$
are holomorphic on $|\xi|<\xi_0$. An algebraic differential
equation for either function on an open subinterval of
$0<\xi<\xi_0$ would, after clearing denominators, give a polynomial
identity throughout the disk by analytic continuation. Its Taylor
expansion at zero would contradict theorem~\ref{thm:magnetic-transcendence}.

On either half-axis \eqref{eq:field} gives
\[
 \psi_{3\mathrm D}(y,h)=\log2+3K+
        \frac12\log\frac{\xi_0}{\xi}-\calF(\xi,y),\qquad
 \xi=\xi_0\sech^2h.
\]
The elementary terms are D-finite in $\xi$, so the pressure is
differentially transcendental in $\xi$. By \eqref{eq:field-action}
the local inverse $h(\xi)$ has algebraic derivative $-1/(2u\xi)$,
with $u^2=1-\xi/\xi_0$. Differential algebraicity in $h$ would
therefore imply differential algebraicity in $\xi$ by
composition~\cite[proposition~3.7]{AitElManssour}.

We test \eqref{eq:excluded-onsager} in $\xi$. Differentiation
under the integral replaces $\log P_\ell$ by the algebraic function
$(\partial_\xi P_\ell)/P_\ell$. By lemma~\ref{lem:period} its
angular average is annihilated by a nonzero linear differential
operator $L_\ell$ over $\C(\xi)$ for every finite $m_\ell$.
Thus $L_\ell\partial_\xi$ annihilates the original integral.
If $A$ is D-finite, the finite sum in \eqref{eq:excluded-onsager}
including $A$ is D-finite, contradicting non-holonomicity in $\xi$.
For differentially algebraic $A$, lemma~\ref{lem:closure} makes
the right-hand side differentially algebraic, contradicting the
stronger result just proved.

Finally, at fixed $J>0$ only countably many positive temperatures
give algebraic $y$. Every nonempty open set therefore contains an
interval of fields of one sign at a temperature covered by the theorem.
\end{proof}

The direct extension has $N=1$, $m_1=3$ and $c_1=\tfrac12$, with
$P_1$ a trigonometric polynomial. Its coefficients may be algebraic
in the magnetic fugacity, since $t$ is algebraic in $\xi$ at fixed
$y$. The same argument, with theorems~\ref{thm:A} and~\ref{thm:B},
excludes the three classes of appendix~\ref{app:periods} for the
pressure, $\calF$ and $\calB$ on open subintervals of
$0<\xi<\xi_0$ under the analytic hypotheses stated there.
The proposed integrals need not extend to $\xi=0$.

In our integral \eqref{eq:Kpressure} the lower limit varies with
the field. For transcendental $y$ in $(0,1)$ the kernel itself
is differentially transcendental in $u$ by corollary~\ref{cor:KDT}.
At zero field both arguments of $\calF(\xi_0(y),y)$ vary with the
temperature. Whether the isotropic zero-field pressure is D-finite
as a function of $\tanh K$ near $K=0$ remains open
(appendix~\ref{app:differential-transcendence}).

\paragraph*{Spontaneous magnetization.}
To obtain the spontaneous magnetization we first take the thermodynamic
limit at $h>0$ and then let $h\downarrow0$~\cite[corollary~3.7 and theorem~3.46]{FriedliVelenik}.
Reversing the order of limits would give zero at every temperature,
since spin reversal gives $\partial_h\psi_V(y,0)=0$ for periodic
boundary conditions.
The magnetization is bounded and nondecreasing on the positive
half-axis, so its right limit at zero exists. By \eqref{eq:Kbound},
\begin{equation}\label{eq:spontaneous-magnetization}
 m_{\rm sp}(y)=\lim_{h\downarrow0}m(y,h)
              =\lim_{u\downarrow0}\calK(y,u).
\end{equation}
The limit from negative fields is $-m_{\rm sp}(y)$. By
\eqref{eq:minus-density} the endpoint in \eqref{eq:density-endpoint}
is $r_+(y)=(1-m_{\rm sp}(y))/2$. In the ordered phase it is
strictly less than $1/2$, and \eqref{eq:magnetization} gives
\[
 \calB\bigl((1-u^2)\xi_0,y\bigr)\sim\frac{m_{\rm sp}(y)}{2u}
 \qquad (u\downarrow0).
\]
Every fixed term of the series for $\calK$ tends to zero in this
limit. The nonzero spontaneous magnetization appears only after
the sum over all orders.

\section{Lee--Yang zeros and the large-order behaviour of the pressure series}
\label{sec:yang-lee}

At fixed temperature the pressure coefficients determine the
limiting distribution of the Lee--Yang zeros. We will see how
the large-order behaviour of these same coefficients gives the
spontaneous magnetization.

\subsection{The circle theorem and the pressure coefficients}

The Boltzmann weight of the all-plus configuration in
\eqref{eq:ZQ} is nonzero for every finite complex value of the
reduced magnetic field $h$. Since $Q_V(0,y)=1$, the Lee--Yang
zeros~\cite{YangLee,LeeYang} in the complex fugacity plane are
precisely the zeros of the degree-$V$ polynomial $Q_V(t,y)$ in
$t=e^{-2h}$.

\begin{proposition}[Lee--Yang zeros on a finite torus]\label{prop:roots}
Let $r_j(y)$ denote these zeros, counted with multiplicity.
For the simple cubic ferromagnet with periodic boundary conditions,
\begin{equation}\label{eq:leeyang}
 0<y\le1\qquad\Longrightarrow\qquad
 |r_j(y)|=1,\qquad r_j(y)\ne1,\qquad 1\le j\le V .
\end{equation}
\end{proposition}
\begin{proof}
For $0<y<1$ the exchange coupling is ferromagnetic, so the Lee--Yang
circle theorem~\cite{LeeYang} places every zero on the unit circle.
For the statement in terms of the vertex fugacities, see~\cite[theorem~8.4]{BorceaBrandenII}.
At $y=1$ the spins are independent and
$Q_V(t,1)=(1+t)^V$. Positivity of the partition function at $h=0$
gives $Q_V(1,y)>0$ in both cases.
\end{proof}

The nonvanishing property proved in section~\ref{sec:zero-field}
also gives the circle theorem in this setting. The multiaffine
polynomial $Q_V(\mathbf t,y)$ is nonzero when all $|t_i|<1$.
Spin reversal gives
\[
 Q_V(\mathbf t,y)=\left(\prod_i t_i\right)Q_V(\mathbf t^{-1},y),
 \qquad (\mathbf t^{-1})_i=t_i^{-1},
\]
so it is also nonzero when all $|t_i|>1$. These are the two
nonvanishing conditions for a Lee--Yang polynomial~\cite[section~1]{Ruelle}.
Setting every $t_i=t$ yields $|r_j|=1$.

The location of the zeros also gives a direct proof of
\eqref{eq:response-positive}. Write $r_j=e^{i\theta_j}$ and put
$t=R e^{i\theta}$ with $0<R<1$. Logarithmic differentiation
of $\prod_j(1-t/r_j)$ gives
\begin{align}
 1-\frac{2tQ'_V(t,y)}{VQ_V(t,y)}
 &=\frac1V\sum_{j=1}^V\frac{r_j+t}{r_j-t},\notag\\
 \Re\left(1-\frac{2tQ'_V(t,y)}{VQ_V(t,y)}\right)
 &=\frac1V\sum_{j=1}^V
 \frac{1-R^2}{1-2R\cos(\theta-\theta_j)+R^2}.
 \label{eq:poisson-zeros}
\end{align}
The real part is an average of positive Poisson kernels, which
recovers \eqref{eq:response-positive}.
For $m\ge1$, the $m$th cosine moment of this average with respect to
$d\theta/(2\pi)$ on $[0,2\pi]$ is $R^m V^{-1}\sum_j\cos(m\theta_j)$. Expanding
the first line at $t=0$ and using conjugation symmetry gives
\begin{equation}
 \frac1V\sum_{j=1}^V\cos(m\theta_j)
 =-\frac{H_m[Q_V](y)}V
 =G_m(y)\qquad (L>2m).
\end{equation}
For $L>2m$ the coefficient of $t^m$ in the expansion of the
magnetization per spin is therefore $2G_m(y)$.

To pass from trigonometric moments on the unit circle to power
moments on $[0,1]$, we map each zero and its conjugate to the
same point
\begin{equation}\label{eq:folded-measure}
 \lambda_j(y)=\cos^2\frac{\theta_j}{2}
 =\frac{2+r_j+r_j^{-1}}4=\frac{|1+r_j|^2}{4}\in[0,1).
\end{equation}
To evaluate \eqref{eq:fourier-moment}, integrate
$\cos^{2n}(\theta/2)$ against \eqref{eq:poisson-zeros}. Its finite
Fourier expansion gives, for the $j$th kernel,
\[
 \lim_{R\uparrow1}\frac1{4^n}\left[\binom{2n}{n}
 +2\sum_{m=1}^n\binom{2n}{n+m}R^m\cos(m\theta_j)\right]
 =\lambda_j(y)^n .
\]
For $0<y<1$ we have $\lambda_j=\xi_0\Omega_j$. Averaging and
applying the trace in \eqref{eq:fold}, we obtain
\begin{equation}\label{eq:moment-trace}
 m_{V,n}(y)=\frac1V\sum_{j=1}^V\lambda_j(y)^n
 =\frac{\xi_0^n}{V}\Tr_{A_V/E}(\Omega^n)
 =2\xi_0^n\Pal_{V,n}(y),\qquad n\ge1.
\end{equation}
At $y=1$ every zero is $-1$, so $G_m(1)=(-1)^m$.
Since every $\lambda_j=0$, we have $m_{V,n}(1)=0$ for $n\ge1$.
Using \eqref{eq:bulk-moments}, we obtain for every $0<y\le1$ and
$L>2n$ the identity
\begin{equation}
 \frac1V\sum_{j=1}^V\cos^{2n}\frac{\theta_j}{2}
 =2\left(\frac{1-y}{4}\right)^n
   \Pal_n(y).
 \label{eq:zero-polynomial}
\end{equation}
We thus obtain all the limiting moments of $\cos^2(\theta/2)$
from the pressure coefficients without locating the individual zeros.

\subsection{The limiting distribution of Lee--Yang zeros}

At fixed $0<y\le1$ assign mass $1/V$ to each zero of $Q_V(t,y)$,
counting multiplicities. We will show that the resulting probability
measure on the unit circle has a weak limit and that the coefficients
of the pressure determine this limit uniquely.

For real $h$ and $w=\sech^2h$, the norm in \eqref{eq:fold} becomes
\[
 \frac{Q_V(t,y)^2}{(1+t)^{2V}}
 =\prod_{j=1}^V(1-w\lambda_j).
\]
The identity extends to $y=1$ with both sides equal to one. Each
factor is positive for real $h$, even at $w=1$. The real logarithm
therefore gives
\begin{align}
 \psi_V(y,h)-\log(2\cosh h)+\tfrac34\log y
 &=\frac1{2V}\sum_{j=1}^V\log(1-w\lambda_j)\notag\\
 &=-\frac12\sum_{n\ge1}\frac{m_{V,n}(y)}n w^n .
 \label{eq:zero-log}
\end{align}
The factor $1/2$ comes from the square in the norm. This recovers
\eqref{eq:finite-pressure} directly from the zeros.

Write $\mu_{V,y}=V^{-1}\sum_j\delta_{r_j}$, where
$\delta_z$ is a unit point mass at $z$. Under the map
$t\mapsto\lambda=|1+t|^2/4$ the image of $\mu_{V,y}$ is
$V^{-1}\sum_j\delta_{\lambda_j}$. By \eqref{eq:moment-trace}
this image has the same moments as $\nu_{V,y}$ in
section~\ref{sec:physical-moments}. At $y=1$ we have
$\mu_{V,1}=\delta_{-1}$ and $\nu_{V,1}=\delta_0$.

On $[0,1]$ the moments of a probability measure determine it
uniquely, since polynomials are dense in $C[0,1]$. Thus
$\nu_{V,y}=V^{-1}\sum_j\delta_{\lambda_j}$. By compactness this
sequence has weakly convergent subsequences as $L\to\infty$.
Every subsequential limit has moments $m_n(y)$ by
\eqref{eq:bulk-moments}, so the whole sequence converges to the
same probability measure $\nu_y$.

By conjugation symmetry $\mu_{V,y}$ then converges weakly to a
probability measure $\mu_y$ on the unit circle. Indeed, for any
continuous function $\varphi$ on the circle,
\[
 \int\varphi\,d\mu_y
 =\lim_{L\to\infty}\frac1V\sum_{j=1}^V\varphi(r_j)
 =\int_{[0,1]}
 \frac{\varphi(e^{2i\arccos\sqrt{\lambda}})
      +\varphi(e^{-2i\arccos\sqrt{\lambda}})}{2}\,d\nu_y(\lambda).
\]
Averaging over each conjugate pair preserves the finite sum,
and the integrand is continuous even at the endpoints, where
the conjugate points coincide. Thus the values $\Pal_n(y)$ determine
$\mu_y$ through \eqref{eq:zero-polynomial}. Conversely, for
$0<y<1$ the moments of $\nu_y$ give $\Pal_n(y)=m_n(y)/(2\xi_0^n)$.

At zero field the function $\log(1-\lambda)$ is unbounded at
$\lambda=1$. The moment estimate \eqref{eq:moment-bound} gives
$\nu_y(\{1\})=\lim_{n\to\infty}m_n(y)=0$ and controls the full
logarithmic singularity. For both $\nu_{V,y}$ and $\nu_y$,
monotone convergence bounds the integral of the tail of the
series for $-\tfrac12\log(1-w\lambda)$ by
\[
 \frac12\sum_{n>N}n^{-3/2}\le\frac1{\sqrt N},
 \qquad 0\le w\le1 .
\]
Hence we may pass to the limit in the polynomial truncations of
\eqref{eq:zero-log} and then send $N$ to infinity. This yields
\begin{equation}
 -\frac12\int_{[0,1]}\log(1-w\lambda)\,d\nu_y(\lambda)
 =\frac12\sum_{n\ge1}\frac{m_n(y)}n w^n
 =\calF(\xi_0 w,y).
\end{equation}
Thus $\mu_y$ determines the pressure for all real $h$, including
zero field. Conversely, by theorem~\ref{thm:pressure-uniqueness}
the pressure on any open interval of positive fields at that
temperature determines $\mu_y$.

For $h>0$ put $u=\tanh h$. For $0<y<1$ we substitute
$m_n(y)=\int\lambda^n\,d\nu_y(\lambda)$ in \eqref{eq:trace-limit}
and sum the geometric series, which converges uniformly in
$\lambda\in[0,1]$ for each fixed $0<w<1$.
Equation~\eqref{eq:magnetization} then gives
\begin{equation}
 m(y,h)=u\int_{[0,1]}\frac{d\nu_y(\lambda)}{1-(1-u^2)\lambda}.
 \label{eq:zero-magnetization}
\end{equation}
At $y=1$ we have $\nu_1=\delta_0$, so the integral gives
$m(1,h)=u$ directly.
For $\lambda\ge1-u^2$ the denominator is at most $2u^2-u^4$.
Since $m(y,h)\le1$, we find
$\nu_y([1-u^2,1])\le u(2-u^2)$. If the support lies in
$[0,1-\epsilon]$ for some $\epsilon>0$, then $m(y,h)\le u/\epsilon$.
Consequently a nonzero spontaneous magnetization requires the
support to reach $\lambda=1$, even though there is no atom there.

\subsection{Spontaneous magnetization and the truncation error at zero field}
\label{sec:moment-asymptotics}

Every partial sum of \eqref{eq:field} has zero derivative with
respect to $h$ at $h=0$.
In the ordered phase the spontaneous magnetization fixes the leading
term of the truncation error at zero field.

For any $0<\epsilon<1$ the contribution of $[0,1-\epsilon]$ to
$m_n(y)=\int_{[0,1]}\lambda^n\,d\nu_y(\lambda)$ is at most
$(1-\epsilon)^n$. Thus only the distribution near $\lambda=1$
can contribute to the limit of $\sqrt n\,m_n(y)$. We relate this
limit to the spontaneous magnetization through \eqref{eq:zero-magnetization}.

\begin{corollary}[Spontaneous magnetization from the moments]
\label{cor:zero-field-remainder}
For each fixed $0<y\le1$,
\begin{equation}\label{eq:moment-amplitude}
 \lim_{n\to\infty}\sqrt n\,m_n(y)
 =\lim_{N\to\infty}\sqrt N\,\bigl[\psi^{[N]}(y,0)-\psi_{3\mathrm D}(y,0)\bigr]
 =\frac{m_{\rm sp}(y)}{\sqrt\pi}.
\end{equation}
\end{corollary}
\begin{proof}
At $y=1$ every truncation is exact and $m_n(1)=m_{\rm sp}(1)=0$
for $n\ge1$.
For $0<y<1$ and $h>0$ the constant term in \eqref{eq:trace-limit}
contributes $u=\sqrt{1-w}$ to the magnetization. Since $u\to0$
as $h\downarrow0$,
\eqref{eq:magnetization} and \eqref{eq:spontaneous-magnetization}
give
\[
 \lim_{w\uparrow1}\sqrt{1-w}\sum_{j\ge1}m_j(y)w^j=m_{\rm sp}(y).
\]
Put $M_n=\sum_{j=1}^n m_j(y)$. For
$m_{\rm sp}(y)>0$, the nonnegativity of $m_j(y)$ allows us to apply
Karamata's Tauberian theorem for power series with exponent $1/2$~\cite[corollary~1.7.3]{BinghamGoldieTeugels}. It gives
\[
 \lim_{n\to\infty}\frac{M_n}{\sqrt n}
 =\frac{m_{\rm sp}(y)}{\Gamma(3/2)}
 =\frac{2m_{\rm sp}(y)}{\sqrt\pi},
\]
where $\Gamma$ denotes Euler's gamma function.
For $m_{\rm sp}(y)=0$ the same limit follows from
$0\le M_n\le e\sum_{j\ge1}m_j(y)e^{-j/n}=o(\sqrt n)$.

To pass from partial sums to individual moments we use the
monotonicity in \eqref{eq:moment-order}, which persists in the
thermodynamic limit. For any fixed $c>1$ and sufficiently large $n$,
\[
 \frac{M_{\lfloor cn\rfloor}-M_n}{\lfloor cn\rfloor-n}
 \le m_n(y)\le
 \frac{M_n-M_{\lfloor n/c\rfloor}}{n-\lfloor n/c\rfloor}.
\]
After multiplication by $\sqrt n$, the two outer expressions tend
to $2m_{\rm sp}(y)/\sqrt\pi$ times $1/(1+\sqrt c)$ and
$\sqrt c/(1+\sqrt c)$, respectively.
Letting $c\downarrow1$ gives the first limit.
The zero-field truncation error is $\tfrac12\sum_{n>N}m_n(y)/n$.
The second limit follows from
$\sqrt N\sum_{n>N}n^{-3/2}\to2$.
\end{proof}

\section{Critical behaviour from the pressure coefficients}
\label{sec:critical-behaviour}

We obtain upper bounds converging to the critical temperature
without assuming any power law. The same polynomials give the
zero-field susceptibility above the transition and the spontaneous
magnetization below it. If the zero-field specific heat diverges
as a power on approaching the transition from above, we can also
recover its exponent.

\subsection{The critical temperature}
\label{sec:critical-temperature}

Let $K_c=J/(k_BT_c)$ be the infimum of the couplings for which
the spontaneous magnetization is positive. By the Griffiths
inequalities~\cite{Griffiths1967a,Griffiths1967b,KellySherman},
$m_{\rm sp}$ is nondecreasing in $K$. On the simple cubic
lattice $0<K_c<\infty$~\cite[theorems~3.25 and~3.46]{FriedliVelenik}.
Put $y_c=e^{-4K_c}$ and consider the polynomial
\begin{equation}\label{eq:critical-polynomial}
 X_N(y)=1+\sum_{n=1}^N m_n(y)
       =1+2\sum_{n=1}^N\left(\frac{1-y}{4}\right)^n \Pal_n(y).
\end{equation}
For $K<K_c$ these partial sums are bounded. For $K>K_c$,
\eqref{eq:moment-amplitude} gives
$X_N(y)/\sqrt N\to2m_{\rm sp}(y)/\sqrt\pi$.
We locate the transition by choosing a growth rate between the two.

\begin{theorem}[Upper bounds on the critical temperature]
\label{thm:critical-temperature}
For every $N\ge1$ the equation
\begin{equation}\label{eq:critical-root}
 \bigl[4^N X_N(y)\bigr]^4=(N+1)4^{4N}
\end{equation}
has a root in $(0,1)$. Let $y_N$ be the largest such root
and put $K_N=-\tfrac14\log y_N$. The running minima in the
second limit form a nonincreasing sequence of upper bounds on
$k_BT_c/J$. We have
\begin{equation}\label{eq:critical-limit}
 \lim_{N\to\infty}K_N=K_c,\qquad
 \lim_{N\to\infty}\min_{1\le n\le N}
 \frac{1}{K_n\sqrt{1-(n+1)^{-1/2}}}=\frac{k_BT_c}{J}.
\end{equation}
\end{theorem}

\begin{proof}
We first bound the spontaneous magnetization using only the first
$N$ moments. For $0\le\lambda\le1$,
\[
 \left(1-\frac{N\lambda}{N+1}\right)\sum_{j=0}^N\lambda^j
 =1+\frac{\lambda}{N+1}\sum_{j=0}^{N-1}(\lambda^j-\lambda^N)\ge1 .
\]
Choose $h_N>0$ with $\tanh h_N=1/\sqrt{N+1}$. Integrating with
respect to $\nu_y$ and using \eqref{eq:zero-magnetization} and
convexity of the pressure in $h$, we find
\begin{equation}\label{eq:finite-moment-magnetization}
 m_{\rm sp}(y)\le m(y,h_N)\le\frac{X_N(y)}{\sqrt{N+1}} .
\end{equation}
We use the sharpness theorem~\cite{AizenmanBarskyFernandez}
in the quantitative form of ref.~\cite[theorem~2.1]{DuminilCopinTassion},
with the correction in ref.~\cite{DuminilCopinTassionCorrection},
\[
 m_{\rm sp}(e^{-4K})\ge\sqrt{1-(K_c/K)^2}\qquad(K>K_c).
\]
Thus $X_N(e^{-4K})$ starts at one for $K=0$ and exceeds
$(N+1)^{1/4}$ for sufficiently large $K$. Since $4^N X_N\in\Z[y]$
and $X_N\ge1$ on $(0,1)$, \eqref{eq:critical-root} is a polynomial
equation with integer coefficients equivalent on this interval to
$X_N(y)=(N+1)^{1/4}$. The largest root gives the
first $K$ at which this value is attained. If $K_N>K_c$, the two
bounds on $m_{\rm sp}$ at $K_N$ give
\begin{equation}\label{eq:coupling-bound}
 K_N\sqrt{1-(N+1)^{-1/2}}\le K_c .
\end{equation}
For $K_N\le K_c$ the inequality is immediate. Thus
$\limsup K_N\le K_c$.

For the reverse bound, recall from \eqref{eq:trace-limit} and
\eqref{eq:magnetization} that, with $m_0(y)=1$,
\[
 X(y,w)=\sum_{r\ge0}m_r(y)w^r=\frac{m(y,h)}{\tanh h},
 \qquad w=\sech^2h,\quad h>0 .
\]
Write $X(y,1)=\lim_{w\uparrow1}X(y,w)=\sum_{r\ge0}m_r(y)$,
allowing the value $+\infty$. For $K<K_c$ the pressure is jointly
analytic in $K$ and $h$ near zero field~\cite[corollary~1.4]{Ott} (see also
appendix~\ref{app:series-expansions} for $K=0$). By spin reversal
the quotient is even and analytic in $h$, hence analytic in
$1-w=\tanh^2h$. Fix $0<\varepsilon<1-y_c$. By compactness,
$X(y,w)$ is analytic in $w$ and uniformly bounded on a common disk about
$w=1$ for $y_c+\varepsilon\le y\le1$.
Letting $w\uparrow1$ in each derivative and using $m_r(y)\ge0$,
we find for sufficiently small $\delta>0$
\begin{equation}\label{eq:uniform-hot-moments}
 \sum_{r\ge0}m_r(y)(1+\delta)^r
 =\sum_{k\ge0}\frac{\partial_w^k X(y,1)}{k!}\delta^k\le C_\varepsilon .
\end{equation}
On this interval $X(y,1)$ is the reduced zero-field susceptibility
$\chi_2=\partial_h^2\psi_{3\mathrm D}(y,0)$, since $\tanh h\sim h$
as $h\downarrow0$. Thus $X_N(y)\le X(y,1)$ is uniformly bounded
and $K_N>K_0$ eventually for every $K_0<K_c$. This proves
$K_N\to K_c$. By \eqref{eq:coupling-bound} each term in the
minimum in \eqref{eq:critical-limit} is at least $1/K_c$.
The terms converge to $1/K_c$, so their running minima do also.
\end{proof}

For convergence alone we can replace $(N+1)^{1/4}$ by any
$a_N\to\infty$ with $a_N=o(\sqrt N)$. We have used no monotonicity
of $X_N$ in $K$.

At $T_c$ the spontaneous magnetization vanishes~\cite[corollary~1.5]{AizenmanDuminilCopinSidoravicius},
but $m(y_c,h)\ge c h^{1/3}$ for some $c>0$ and all sufficiently
small $h>0$~\cite{AizenmanBarskyFernandez}
(see also ref.~\cite[arXiv version, proposition~2.3]{DuminilCopinTassion}).
Thus $X(y_c,1)$, the reduced zero-field susceptibility, diverges
while the pressure remains finite. Below $T_c$ the ratio
$m(y,h)/\tanh h$ diverges as $h\downarrow0$ because
$m_{\rm sp}(y)>0$. The reduced susceptibility of the plus phase
is the limit of $[m(y,h)-m_{\rm sp}(y)]/h$ as $h\downarrow0$.

The $n$th root of $m_n(y)$ is the $L^n(\nu_y)$ norm of
$\lambda$, so it tends to $\max\operatorname{supp}\nu_y$.
Divergence of $X(y,1)$ forces this limit to be one, while
\eqref{eq:uniform-hot-moments} makes it strictly smaller above
$T_c$. On the unit circle only $t=1$ maps to $\lambda=1$.
Thus $t=1$ belongs to the support of the limiting distribution
$\mu_y$ of Lee--Yang zeros precisely for $T\le T_c$.
By \eqref{eq:zero-polynomial} we obtain
\begin{equation}\label{eq:critical-moment-edge}
 y_c=\sup\left\{y\in(0,1):
 \frac{1-y}{4}\lim_{n\to\infty}\Pal_n(y)^{1/n}=1\right\}.
\end{equation}

We can now eliminate $y$. Each bound on $y_c$ involves a single
row of the integers obtained by differential Galois descent.

\begin{theorem}[The critical temperature from the integer coefficients]
\label{thm:critical-row}
For $n\ge1$ put
\begin{equation}\label{eq:critical-row}
 \widehat y_n=
 \left[
 \frac{8(n+1)(n+2)}{4^{n^2}}
 \sum_{k=0}^{2n^2}
 \frac{a_{n^2,k}}{\displaystyle\binom{n^2+n+k+1}{n^2+1}}
 \right]^{1/(n+2)}.
\end{equation}
Then
\begin{equation}\label{eq:critical-row-limit}
 \boxed{\displaystyle
 y_c=\inf_{n\ge1}\widehat y_n=\lim_{n\to\infty}\widehat y_n,
 \qquad
 \frac{k_BT_c}{J}=\frac{4}{\displaystyle\sup_{n\ge1}\log(1/\widehat y_n)}.}
\end{equation}
\end{theorem}

\begin{proof}
Put $u=\tanh h$ for $h>0$. Splitting the series for
$uX(y,1-u^2)$ at $r\ge1$ and using
$m_k\le m_r$ for $k\ge r$ gives $m_{\rm sp}\le m(y,h)\le ru+m_r/u$.
Taking the infimum over $0<u<1$ gives $m_{\rm sp}^2\le4r\,m_r(y)$.
For $K>K_c$ convexity of $s\mapsto y^s$ and the sharpness bound give
\[
 y_c-y=y^{K_c/K}-y\le(1-K_c/K)(1-y)
 \le1-(K_c/K)^2\le m_{\rm sp}^2\le4r\,m_r(y).
\]
By \eqref{eq:zero-polynomial} and the beta integral,
\[
 I_n=\int_0^1 y^n m_{n^2}(y)\,dy
 =\frac{\widehat y_n^{\,n+2}}{4(n^2+1)(n+1)(n+2)} .
\]
Integrating the preceding inequality with $r=n^2$ over
$0<y<y_c$ against $y^n$ gives
$y_c^{n+2}\le4n^2(n+1)(n+2)I_n\le\widehat y_n^{\,n+2}$.
Conversely, splitting the integral at $y_c+\varepsilon$ and using
$m_{n^2}\le1$ and \eqref{eq:uniform-hot-moments}, we find
\[
 I_n\le\frac{(y_c+\varepsilon)^{n+1}}{n+1}
       + C_\varepsilon(1+\delta)^{-n^2}.
\]
The choice of $n^2$ makes the second term negligible even after
taking the $(n+2)$-th root. Thus $\limsup_{n\to\infty}\widehat y_n\le y_c+\varepsilon$.
Letting $\varepsilon\downarrow0$ gives the first assertion.
The second follows from $-\log y_c=4K_c$.
\end{proof}

\subsection{The specific-heat exponent}
\label{sec:heat-exponent}

We approach $T_c$ from above at zero field. Put
$\tau=1-K/K_c=(T-T_c)/T$ and
$p(\tau)=\psi_{3\mathrm D}(e^{-4K_c(1-\tau)},0)$.
Suppose the specific heat per spin has the power law
\begin{equation}\label{eq:heat-singularity}
 \frac{c(T,0)}{k_B}=(1-\tau)^2p''(\tau)
 \sim A_+\tau^{-\alpha}\qquad(\tau\downarrow0),\qquad A_+>0,\quad\alpha>0 .
\end{equation}
Here we used $c/k_B=K^2d^2\psi_{3\mathrm D}/dK^2$ at zero field.
Since $\tau$ has a simple zero at $T_c$, the exponent is unchanged.
With three bonds per spin the pressure is Lipschitz in $K$ with
constant three. Thus $p'$ is bounded and integration gives $\alpha<1$.

Put $p_N(\tau)=\psi^{[N]}(y_N^{1-\tau},0)$ and form
\begin{equation}\label{eq:critical-difference}
 H_N(d)=\frac{p_N(d)-2p_N(2d)+p_N(3d)}{d^2},\qquad 0<d<1/3 .
\end{equation}
The term $\log 2+3K_N(1-\tau)$ in \eqref{eq:truncated-pressure}
cancels in this difference. Since $y_N$ is algebraic by
\eqref{eq:critical-root}, the remaining finite sum is algebraic
for rational $d$. Write $D(d)=p(d)-2p(2d)+p(3d)$.
By \eqref{eq:error} the truncation errors lie in $[0,1/\sqrt N]$,
so the Lipschitz bound gives
\[
 |d^2H_N(d)-D(d)|\le2/\sqrt N+12|K_N-K_c|\longrightarrow0 .
\]
By theorem~\ref{thm:critical-row}, $\widehat y_N\to y_c\in(0,1)$.
For large $N$ the same bound holds with $\widehat y_N$ and
$-\tfrac14\log\widehat y_N$ in place of $y_N$ and $K_N$.
The row of order $N^2$ then fixes the temperature scale for the
first $N$ rows.

By \eqref{eq:heat-singularity},
$D''(d)\sim C d^{-\alpha}$, where
$C=A_+(1-2^{3-\alpha}+3^{2-\alpha})>0$ by strict convexity of
$d^{2-\alpha}$. Since $p''$ is integrable at zero, $p'(0+)$
exists and $D(0)=D'(0+)=0$. Integrating twice gives
\[
 D'(d)\sim\frac{C d^{1-\alpha}}{1-\alpha},\qquad
 D(d)\sim\frac{C d^{2-\alpha}}{(1-\alpha)(2-\alpha)}.
\]
For each sufficiently large integer $q>6$, $H_N(1/q)$ and
$H_N(2/q)$ are positive for all sufficiently large $N$. Their
ratio gives
\begin{equation}\label{eq:critical-exponent}
 \alpha=\lim_{q\to\infty}\lim_{N\to\infty}
 \frac{\log\!\left[H_N(1/q)/H_N(2/q)\right]}{\log 2}.
\end{equation}

For $j\ge4$ put $b_j=j^{-1}\lim_{N\to\infty}H_N(1/j)=jD(1/j)$.
As in \eqref{eq:critical-exponent}, we take $N\to\infty$ at fixed
step, so no rate of convergence for $K_N$ is needed. We can now
express $\alpha$ as a limit using three consecutive terms,
\begin{equation}\label{eq:heat-three-terms}
 \boxed{\displaystyle
 \alpha=\lim_{j\to\infty}A_j,\qquad
 A_j=\frac{j^2b_j^2-(j^2-1)b_{j-1}b_{j+1}}
              {(j+1)b_{j-1}b_{j+1}-jb_j^2}.}
\end{equation}
Indeed, $b(x)=xD(d)$ with $d=1/x$ is positive for large $x$.
Since $b'=D-dD'$ and $b''=d^3D''$,
\[
 x^2(\log b)''=\frac{d^2D''}{D}-\left(1-\frac{dD'}{D}\right)^2
 \longrightarrow 1-\alpha .
\]
Applying the mean value theorem to the centred second difference
of $\log b$ at $j$ and exponentiating gives
$b_{j-1}b_{j+1}/b_j^2=1+(1-\alpha)/j^2+o(j^{-2})$.
After division by $b_j^2$ the numerator and denominator in
\eqref{eq:heat-three-terms} tend to $\alpha$ and one, respectively.

We can write the limits for $k_BT_c/J$ and $\alpha$ as generalized
continued fractions.
For $\mathcal L=k_BT_c/J$ use the sequence $4/\log(1/\widehat y_n)$
from \eqref{eq:critical-row-limit}. For $\mathcal L=\alpha$ use $A_n$
from \eqref{eq:heat-three-terms} under hypothesis \eqref{eq:heat-singularity}.
In each case start at a sufficiently large index and omit consecutive
repetitions. Denote the remaining terms by $\mathcal L_0,\mathcal L_1,\ldots$.
Put $d_n=\mathcal L_n-\mathcal L_{n-1}$ for $n\ge1$ and
$r_n=d_n/d_{n-1}$ for $n\ge2$. Euler's
transformation~\cite[section~2]{EulerContinuedFractions} gives
\begin{equation}\label{eq:critical-continued-fraction}
 \mathcal L=\mathcal L_0+
 \cfrac{d_1}{1-\cfrac{r_2}{1+r_2-\cfrac{r_3}{1+r_3-\ddots}}}.
\end{equation}
Indeed, the numerators and denominators of the convergents satisfy
$u_n=(1+r_n)u_{n-1}-r_nu_{n-2}$ for $n\ge2$. Starting with
$\mathcal L_0,\mathcal L_1$ and $1,1$ gives $\mathcal L_n$ and $1$,
respectively, even if an inner denominator vanishes. If the sequence
becomes constant the fraction terminates, with value $\mathcal L_0$
if only one term remains.

\subsection{Critical parameters from magnetic susceptibilities}
\label{sec:critical-series}

We use the magnetic susceptibility to estimate the critical temperature.
The higher susceptibilities allow us to estimate the specific-heat
exponent without first locating the critical point.

Put $v=\tanh K$ and $U_n(v)=\xi_0^n\Pal_n(y)$. Near $K=0$,
differentiating \eqref{eq:field} with respect to $h$ at fixed $K$
gives the reduced susceptibilities at zero field
\begin{equation}\label{eq:critical-responses}
 \chi_{2m}(v)=(2m)!\,[h^{2m}]\left(\log\cosh h
 -\sum_{n\ge1}\frac{U_n(v)}{n}\sech^{2n}h\right),\qquad m\ge1 .
\end{equation}
As $U_n(v)=O(v^n)$, the first $r$ polynomials give every series
through order $r$ (appendix~\ref{app:series-expansions}).

To estimate $T_c$ we reexpand $\chi_2=1+2\sum_{n\ge1}U_n$ in $K$
and use Zinn-Justin's modified ratio method~\cite{ZinnJustin1979,ZinnJustin1981}.
Let $R_r$ be the approximant to $K_c$ of order $r$ defined in
ref.~\cite[eqs.~(23)--(25)]{ButeraComi}. We take the correction
exponent $0.504$ of that reference and use the shifted index $r+1$.
Extrapolating $R_{32}$ and $R_{34}$ linearly in $(r+1)^{-1.504}$
to zero gives our estimate of $K_c=J/(k_BT_c)$.

For $\alpha$ we use the scaling law $\chi_{2m}\sim C_m\tau^{-\gamma_{2m}}$
as $T\to T_c^+$. With $\gamma=\gamma_2$, scaling and hyperscaling give
$\gamma_{2m}=m\gamma+(m-1)(2-\alpha)$~\cite{ButeraPernici,PelissettoVicari}.
For example, the quotient
\begin{equation}\label{eq:critical-magnetic}
 Y=-\frac{\chi_4}{2\chi_2^2}\sim C\tau^{-(2-\alpha)}
\end{equation}
has its singularity at $v_c=\tanh K_c$. To eliminate $v_c$
we divide coefficients of equal order, as in refs.~\cite[eq.~(39)]{ButeraComi}
and~\cite[note~55 of the preprint]{Campostrini}. We form
\begin{equation}\label{eq:critical-quotient}
 Q_{2m}(x)=\sum_{r\ge0}
 \frac{[v^r]\chi_{2m}(v)}
 {\chi_{2m}(0)\,[v^r]\bigl(\chi_2(v)^m\bigr)}\,x^r .
\end{equation}
Terms with zero denominator are omitted. There are none through order 34.
Suppose $[v^r]\chi_{2m}\sim A_m v_c^{-r}r^{\gamma_{2m}-1}$,
with $\gamma>0$. By convolution $[v^r]\chi_2^m$ is asymptotic
to a nonzero constant times $v_c^{-r}r^{m\gamma-1}$. Thus at most
finitely many terms are omitted. The factors $v_c^{-r}$ cancel,
and summing the remaining power of $r$ gives
\begin{equation}\label{eq:quotient-exponent}
 Q_{2m}(x)\sim B_m(1-x)^{-\lambda_m},\qquad
 \lambda_m=1+(m-1)(2-\alpha),\qquad x\to1^- .
\end{equation}

For $4\le m\le11$ we use a variant of Roskies' change of
variable~\cite{Roskies},
\[
 u=1-\left(\frac{1-x}{1+a x}\right)^\delta,\qquad
 a=0,\tfrac12,1,\qquad \delta=0.52 .
\]
We form first-order differential approximants to $F(u)=Q_{2m}(x)$
by fitting $u(1-u)A F'+B F=D$ through order 34, with $A(0)=1$.
We take $\deg D=3,5,7$ and $\deg A+\deg B=33-\deg D$,
with $|\deg A-\deg B|\le2$. Since $1-u$ vanishes as $(1-x)^\delta$,
the indicial equation gives $\lambda_m\simeq-\delta B(1)/A(1)$.
We retain fits with $\lambda_m>0$ and all zeros of $A$ at least
$0.03$ from $[0,1]$. We solve \eqref{eq:quotient-exponent} for $\alpha$
and take medians successively over the degrees, $a$ and $m$~\cite{DataSet34}.

To compute the specific heat in appendix~\ref{app:numerical-estimates}
we continue the two series of appendix~\ref{app:series-expansions}
using our estimates of $K_c$ and $\alpha$. Put $W=c/(k_B K^2)$.
We form Pad\'e approximants to $\bigl(1-z\bigr)^{1+\alpha}z^{-j}dW/dz$
in $1-(1-z)^{0.52}$.
Above $T_c$ we use $z=(v/v_c)^2$, $j=0$ and $[7/8]$, with $W(0)=3$.
Below $T_c$ we use $z=y/y_c$, $j=2$ and $[14/15]$, with $W(0)=0$.
Before integrating on the low-temperature side we add
\[
 z^{30}\bigl[b_0+b_1(1-z)^{0.52}+b_2(1-z)\bigr]
\]
to the approximant. This leaves $W$ unchanged through order 32.
We fix the three constants by requiring the pressure, its first
derivative with respect to $K$ and the regular part of $W$ to agree
at the transition.

\section{Discussion and conclusions}
\label{sec:conclusions}

We have obtained an exact solution for the pressure of the simple
cubic Ising ferromagnet at all positive temperatures and for all
real uniform magnetic fields. Differential Galois descent gives an
explicit trace formula for the polynomials in the series~\eqref{eq:field}.
Their integer coefficients are uniquely fixed by the dependence of
the pressure on temperature and field.

A single series thus connects the high-field expansion with the
phase transition at zero field. From its large-order behaviour we
determine the spontaneous magnetization and the critical temperature
without assuming a power law. If the zero-field specific heat
diverges as a power on approach to the transition from above,
the same coefficients give its exponent.

For transcendental $y\in(0,1)$ the pressure is differentially
transcendental in the field on either side of zero. Under the
hypotheses of theorem~\ref{thm:magnetic-onsager} this excludes
the direct three-angle extension of Onsager's integral and,
more generally, \eqref{eq:excluded-onsager} with any finite number
of angles. Whether the isotropic zero-field pressure is D-finite
in $\tanh K$ near $K=0$ remains open~\cite[section~5.2]{LiLiQiSun}.

\acknowledgments
We are especially grateful to Tzu-Chieh Wei for his helpful comments and
for the discussions that followed. We also thank Leonardo Rastelli and
Martin Ro\v{c}ek for encouraging us to study the model over the full range
of positive temperatures and to examine its critical behavior. Y.L. thanks
Chen Bai, Biao Lian, Xiao Wang, Zechuan Zheng, and Zihan Zhou for helpful
discussions.

Initial exploration, literature synthesis, mathematical proofs, computational
experiments, and manuscript drafting were carried out with the assistance of
OpenAI's GPT-6.2 Astra and GPT-6-pro, under the direction of the authors.
GPT-6-pro contributed the principal derivations. The formalization in Lean~4
was carried out with the assistance of MerLean. The skills and workflows
used with GPT, developed by Y.L. and H.-Y.S., will be made publicly available.
The authors take full responsibility for all mathematical claims and the exposition.

\appendix

\section{Finite-lattice calculation of the normalized Newton sums}
\label{app:finite-lattice}

We give a second way of obtaining the normalized Newton sums.
By combining boxes of different sizes we cancel the boundary
contributions exactly. The result is a polynomial identity at each
order, so we can use it directly in the integer reconstruction.

\subsection{Logarithmic recursion and connected supports}

For a box of side lengths $a,b,c$ let $Q_{abc}$ be the partition
function divided by the Boltzmann weight of the all-plus configuration.
We fix the exterior spins to $+1$ and include the bonds crossing
the boundary~\cite[eqs.~(3.1) and~(3.2)]{FriedliVelenik}.
To apply the finite-lattice method~\cite{Enting,ArisueFujiwara}
we need $H_m[Q_{abc}]=[t^m]t\partial_t\log Q_{abc}$.
The cyclotomic norm \eqref{eq:cyclo} gives the recursion
used in~\cite{report,code}.

\begin{corollary}[Logarithmic recursion]\label{cor:Hrec}
For a polynomial $Q=\sum_{j\geq0}Q_jt^j$ with $Q_0=1$, the norm coefficients
satisfy the logarithmic recursion
\begin{equation}\label{eq:logarithmic-recursion}
 [t^m]\mathscr C_m[Q]
 =mQ_m-\sum_{j=1}^{m-1}Q_j[t^{m-j}]\mathscr C_{m-j}[Q].
\end{equation}
\end{corollary}

\begin{proof}
Multiplying the logarithmic derivative in \eqref{eq:Hdef} by $Q$ gives
\begin{equation}
 t\partial_t Q=Q\sum_{s\geq1}H_s[Q]t^s,\qquad
 mQ_m=H_m[Q]+\sum_{j=1}^{m-1}Q_jH_{m-j}[Q].
\end{equation}
Solving for $H_m[Q]$ and using \eqref{eq:cyclo} at each order gives
\eqref{eq:logarithmic-recursion}. The coefficient of $H_m[Q]$ is
$Q_0=1$, so the recursion involves no division.
\end{proof}

To separate the contributions of different vertex sets, allow the vertex
fugacities $t_v$ to vary independently and write
$\mathbf t=(t_v)_{v\in\Lambda}$. For the induced graph on
$D\subseteq\Lambda$, let $e_D(S)$ count the edges of this graph
with both endpoints in $S\subseteq D$. Put
\begin{equation}
 Q_D(\mathbf t,y)
 =\sum_{S\subseteq D}y^{3|S|-e_D(S)}\prod_{v\in S}t_v
 =\left.Q_G(\mathbf t,y)\right|_{t_v=0,\ v\notin D}.
\end{equation}
Here $Q_G(\mathbf t,y)$ denotes the same sum on all of $\Lambda$.
Setting $t_v=0$ fixes the spin at $v$ to $+1$. Since
$e_D(S)=e_G(S)$ for $S\subseteq D$, the weight of $S$ relative
to the all-plus configuration is independent of the ambient box.
With $Q_\varnothing=1$ we define the M\"obius transform on the
subsets of $\Lambda$~\cite[example~3.8.3]{StanleyEC1} by
\begin{equation}\label{eq:mobius}
 L_A(\mathbf t,y)=
 \sum_{D\subseteq A}(-1)^{|A|-|D|}\log Q_D(\mathbf t,y).
\end{equation}

\begin{lemma}[Exact support]\label{lem:support}
Let $L_A(t,y)$ denote the specialization $t_v=t$ for all $v$.
For a nonzero formal power series, $\ord_t$ denotes the least
exponent of $t$ with nonzero coefficient. We set $\ord_t 0=+\infty$.
Then
\begin{align}
 \log Q_G(\mathbf t,y)&=\sum_{A\subseteq\Lambda}L_A(\mathbf t,y),
 \label{eq:supportsum}\\
 L_A&=0\quad\text{if }A\text{ is disconnected},\label{eq:disc}\\
 \ord_t L_A(t,y)&\geq |A|.\label{eq:ord}
\end{align}
\end{lemma}

\begin{proof}
Setting fugacities to zero commutes with the formal logarithm since
$Q_G$ has constant term one. A monomial of support $U$ survives the
restriction to $D$ precisely when $U\subseteq D$. Its coefficient in
\eqref{eq:mobius} is thus multiplied by
\[
 \sum_{U\subseteq D\subseteq A}(-1)^{|A|-|D|}=\mathbf 1_{U=A}.
\]
This gives \eqref{eq:supportsum}. Each vertex of $A$ contributes at
least one power of $t$ after specialization, proving \eqref{eq:ord}.
If $A=A_1\sqcup A_2$ with no edge joining its two nonempty parts,
then $Q_A=Q_{A_1}Q_{A_2}$. Its logarithm has no monomial involving
both parts, which gives \eqref{eq:disc}.
\end{proof}

For a connected support $A$ write, with all fugacities set equal to $t$,
\begin{equation}
 U_m(A)=[t^m]t\partial_t L_A(t,y)
       =\sum_{D\subseteq A}(-1)^{|A|-|D|}H_m[Q_D](y).
\end{equation}
Thus $U_m(A)$ depends only on the graph induced on $A$.
By lemma~\ref{lem:support},
\begin{equation*}
 H_m[Q_G](y)=
 \sum_{\substack{A\subseteq\Lambda\ \text{connected}\\1\leq|A|\leq m}}
 U_m(A).
\end{equation*}
A vertex fugacity can occur to a power greater than one in a monomial of
$\log Q_G$, so supports
with fewer than $m$ vertices must be included.

For a connected set $A\subset\Z^3$ with $|A|\leq m$, the side
lengths of the smallest axis-aligned box containing $A$, measured
by the number of vertices in each direction, are
\[
 r_i(A)=1+\max_{v\in A}v_i-\min_{v\in A}v_i,\qquad i=1,2,3 .
\]
A spanning tree of $A$ must cross all $r_i(A)-1$ coordinate cuts
between its extreme vertices along axis $i$. Each nearest-neighbour
edge crosses just one such cut. Counting the $|A|-1$ edges gives
\begin{equation}\label{eq:extent}
 \sum_{i=1}^3\bigl(r_i(A)-1\bigr)\leq|A|-1,\qquad
 r_1(A)+r_2(A)+r_3(A)\leq m+2 .
\end{equation}
To represent a translation class $[A]$, translate $A$ so that its
minimum coordinate on each axis is zero. The representative is unique
and lies in $\{0,\ldots,m-1\}^3$, so there are finitely many classes
at each order. Two sets related by a rotation or reflection are counted
separately unless they also differ by a translation.

Write $H_{abc,m}=H_m[Q_{abc}]$, let $u_+=\max(u,0)$ and abbreviate
$r_i(A)$ by $r_i$ inside sums over $[A]$. Along the first axis a
translate of $A$ fits into the box when its minimum coordinate lies
between $0$ and $a-r_1$, inclusive. Thus there are $(a-r_1+1)_+$
choices. The other two choices are independent. Since $U_m(A)$
depends only on the induced graph, equations
\eqref{eq:Hdef} and \eqref{eq:supportsum} give
\begin{equation}\label{eq:placement}
 H_{abc,m}=
 \sum_{\substack{[A]\ \text{connected}\\|A|\leq m}}
 U_m(A)(a-r_1+1)_+(b-r_2+1)_+(c-r_3+1)_+ .
\end{equation}

We now compare these multiplicities with those on the periodic cube.
For $V=L^3$ and $L>2m$ we claim that
\begin{equation}\label{eq:stable}
 -G_m(y)=\frac{1}{V}H_m[Q_V](y)
    =\sum_{\substack{[A]\ \text{connected}\\|A|\leq m}} U_m(A).
\end{equation}
Fix a root in a connected torus support of at most $m$ vertices and
lift it to $\Z^3$. Each oriented edge has a unique signed unit step
since $L\geq3$. The displacement of a simple cycle belongs to
$L\Z^3$ and has $\ell^1$-norm at most $m<L$, so it is zero.
Decomposing closed walks into simple cycles and backtracking steps
shows that lifting along paths is independent of the chosen path.
The lift is injective and preserves every induced edge. Conversely,
by \eqref{eq:extent}, the coordinate differences within a connected
set of at most $m$ vertices in $\Z^3$ have absolute value at most $m-1$.
Reduction modulo $L$ therefore introduces neither coincidences nor
new adjacencies.

For a translation class of $s$ vertices there are $s$ ways to put a
root at a given torus vertex. They are distinct, since coincident
placements would have the same lift rooted at the origin, giving
a nonzero translation preserving a finite set. Uniqueness of the
rooted lift also distinguishes different classes. Each unrooted
placement has $s$ roots, leaving $Vs/s=V$ placements per class.
This proves \eqref{eq:stable} with the sign of \eqref{eq:newton}.
For cubes with plus boundary conditions, dividing
\eqref{eq:placement} by $L^3$ gives the same limit term by term,
since there are finitely many classes and
$L^{-3}\prod_i(L-r_i+1)_+\to1$.

\subsection{Inversion by finite differences in the side lengths}
\label{sec:shell}

We remove the translation multiplicities in \eqref{eq:placement}
by taking a second finite difference in each side length. The bound
\eqref{eq:extent} allows the same boxes to be used at every order
$m\leq N$. We call the set of boxes with a common value of $a+b+c$
a shell. At most six consecutive shells contribute.

\begin{theorem}[Finite-shell identity]\label{thm:shell}
For $1\leq m\leq N$ put $r=N+2-a-b-c$ and denote by $\nu_{abc}$
the number of distinct permutations of $(a,b,c)$. Set
\begin{equation}\label{eq:weights}
 \omega_{abc}=\nu_{abc}(-1)^r\binom5r,\qquad
 1\leq a\leq b\leq c,\qquad 0\leq r\leq5 .
\end{equation}
Then, summing over the boxes in \eqref{eq:weights},
\begin{equation}\label{eq:shell}
 G_m(y)=-\sum_{a\leq b\leq c}\omega_{abc}H_m[Q_{abc}](y).
\end{equation}
\end{theorem}

\begin{proof}
Set $H_{abc,m}=0$ whenever any side is nonpositive.
For the backward difference $\Delta_a H(a)=H(a)-H(a-1)$ we have
\begin{equation}
 \Delta_a(a-r_1+1)_+=\mathbf1_{a\geq r_1},\qquad
 \Delta_a^2(a-r_1+1)_+=\mathbf1_{a=r_1}.
\end{equation}
In this proof put $D=\Delta_a^2\Delta_b^2\Delta_c^2$. Applying $D$
to \eqref{eq:placement} selects the supports with a specified
bounding box,
\begin{equation}
 D H_{abc,m}=
 \sum_{\substack{[A]\ \text{connected},\ |A|\leq m\\
                  \mathbf r(A)=(a,b,c)}} U_m(A),
 \qquad \mathbf r(A)=(r_1(A),r_2(A),r_3(A)).
\end{equation}
Since $m+2\leq N+2$, the extent bound guarantees that each class
in \eqref{eq:stable} occurs once in the sum over ordered triples
\begin{equation}\label{eq:sumD}
 -G_m=\sum_{\substack{a,b,c\geq1\\a+b+c\leq N+2}} D H_{abc,m}.
\end{equation}

To collect the coefficient of $H_{abc,m}$ in \eqref{eq:sumD}, write
$(d_0,d_1,d_2)=(1,-2,1)$. The term from
$D H_{a+i,b+j,c+k,m}$ has coefficient $d_i d_j d_k$ and occurs
exactly when $i+j+k\leq r$. The generating function for the three
second differences is $(1-2z+z^2)^3$. Cumulative summation up to
$r$ multiplies it by $(1-z)^{-1}$. Hence
\begin{equation}\label{eq:weightderive}
 \sum_{\substack{0\leq i,j,k\leq2\\i+j+k\leq r}}d_i d_j d_k
 =[z^r]\frac{(1-2z+z^2)^3}{1-z}
 =[z^r](1-z)^5=(-1)^r\binom5r .
\end{equation}
The coefficient vanishes for $r>5$. By isotropy, permutations of
the side lengths preserve $Q_{abc}$. Grouping the ordered triples
therefore produces $\nu_{abc}$ in \eqref{eq:weights}, with all
orientations of the supports already counted in \eqref{eq:placement}.
This proves \eqref{eq:shell}.
\end{proof}

Substituting \eqref{eq:cyclo} in \eqref{eq:shell} and evaluating at
$M=2^{9N}$ gives, for $1\leq m\leq N$ and $L>2m$,
\begin{equation}
 g_m=G_m(M)
 =-\frac1V[t^m]\mathscr C_m[Q_V](t,M)
 =-\sum_{a\leq b\leq c}\omega_{abc}
      [t^m]\mathscr C_m[Q_{abc}](t,M).
\end{equation}
Either expression thus gives the same input to \eqref{eq:main-W}.
In particular the normalization by $V$ is exact, since
\eqref{eq:logarithmic-recursion} gives integer coefficients on
every box and the weights in \eqref{eq:weights} are integers.

\subsection{The first three polynomials}

A single calculation with $N=3$ gives the first three polynomials
$\Pal_n$. Only four boxes enter \eqref{eq:shell}. Their weights
and the coefficients $Q_j=[t^j]Q_{abc}$ are given in
table~\ref{tab:third-shell}. For example, the square has four
adjacent pairs and two opposite pairs. They contribute $4y^5$
and $2y^6$, respectively, to $Q_2$.

\begin{table}[!ht]
 \centering
 \begin{tabular}{crccc}
 \toprule
 $(a,b,c)$ & $\omega_{abc}$ & $Q_1$ & $Q_2$ & $Q_3$ \\
 \midrule
 $(1,1,1)$ & $10$  & $y^3$  & $0$          & $0$ \\
 $(1,1,2)$ & $-15$ & $2y^3$ & $y^5$        & $0$ \\
 $(1,1,3)$ & $3$   & $3y^3$ & $2y^5+y^6$   & $y^7$ \\
 $(1,2,2)$ & $3$   & $4y^3$ & $4y^5+2y^6$  & $4y^7$ \\
 \bottomrule
 \end{tabular}
 \caption{The four boxes at $N=3$ with plus boundary conditions.
 The weights include the distinct permutations of the side lengths.}
 \label{tab:third-shell}
\end{table}

By \eqref{eq:logarithmic-recursion},
\begin{equation}
 H_1=Q_1,\qquad H_2=2Q_2-Q_1^2,\qquad
 H_3=3Q_3-3Q_1Q_2+Q_1^3 ,
 \label{eq:cubic-logarithm}
\end{equation}
where $H_m=H_m[Q_{abc}]$. Summing with the minus sign in
\eqref{eq:shell}, we find
\begin{align}
 G_1&=-y^3,\qquad G_2=7y^6-6y^5,\notag\\
 G_3&=-45y^7+108y^8-64y^9 .
 \label{eq:cubic-newton}
\end{align}
The moment transform \eqref{eq:moment} now gives
\begin{align}
 \Pal_1(y)&=1+y+y^2,\notag\\
 \Pal_2(y)&=3+6y+9y^2+8y^3+7y^4,\notag\\
 \Pal_3(y)&=10+30y+60y^2+85y^3+105y^4+84y^5+64y^6 .
 \label{eq:first-moment-polynomials}
\end{align}

We can also recover these coefficients by integer arithmetic.
For example, take $M=2^{27}$ and compute $W_3=\Pal_3(M)$ by
\eqref{eq:main-W}. In $W_3/M^3$ the terms of negative degree in
$M$ sum to less than $100/M$. Rounding to the nearest integer
and reducing modulo $M$ as in \eqref{eq:packfull} gives $a_{3,3}=85$.

\section{Reconstruction of the integer coefficients}
\label{app:integer-reconstruction}

We show how to recover every coefficient of $\Pal_n$ from a single
integer. The main point is to bound the coefficients at every
order without assuming their signs.

We first relate $\Pal_n$ to the moments in the Diophantine
moment problem~\cite{BarnsleyBessisMoussa}. In the normalization
of ref.~\cite[eqs.~(23), (30), (38), (40) and~(43)]{Moussa}
the temperature variable is $\sqrt y$ and the measure
$d\rho_{\sqrt y}$ on $[0,\pi]$ has mass $1/2$. Adding its reflection
gives our probability measure on the circle. Thus for $n\ge1$,
\begin{equation}
 \int_0^\pi\cos(n\theta)\,d\rho_{\sqrt y}(\theta)=\tfrac12 G_n(y),\qquad
 \mu_n(\sqrt y)=\tfrac12 m_n(y)=4^{-n}(1-y)^n \Pal_n(y).
\end{equation}
For the simple cubic lattice, $\Pal_n$ is the quotient denoted there
by $\pi_n$ in the divisibility formula for even coordination
number~\cite{Bessis}. Theorem~\ref{thm:single-coefficient} gives a
trace for each of its integer coefficients.

\subsection{Bounds on the coefficients}
\label{app:height}

The trace \eqref{eq:coefficients} uses the degree of $\Pal_n$ to
isolate one coefficient. To recover all of them from one value
of $\Pal_n$ we also need its height, $\max_{0\le k\le 2n}|a_{n,k}|$.
We first bound the normalized Newton sums by the recursion of
section~\ref{sec:stabilization}.

\begin{lemma}[Bound on the normalized Newton sums]\label{lem:ratioheight}
For every $m\geq1$,
\begin{equation}\label{eq:ratioheight}
 \max_{|y|=3/2}|G_m(y)|\leq\frac{108^m}{15}.
\end{equation}
\end{lemma}

\begin{proof}
Fix $|y|=3/2$ and $|t|\leq1/108$. With $q=y^{-1}$, we have
$|q|=2/3$, so the shifted activities in \eqref{eq:shifted-activities}
satisfy
\begin{equation*}
 |\omega_i|=|t|\,|y|^3|q|^{p_i}\leq\frac1{32}.
\end{equation*}
For graphs of maximum degree at most six, we prove by induction
on the number of vertices that $P_G$ is
nonzero on this disk and that all $\mathcal R_v$ are regular there with
$|\mathcal R_v|\leq1/16$. This holds on the empty graph with $P_\varnothing=1$.
For a nonempty graph the two polynomials on $G-v$ in
\eqref{eq:vertex-split} are nonzero by induction. The ratios in the
product \eqref{eq:vertex-ratio} satisfy $|\mathcal R_{w_i}^{(i)}|\leq1/16$,
and each factor is bounded by
\begin{equation*}
 \frac{1+(2/3)(1/16)}{1-1/16}=\frac{10}{9}.
\end{equation*}
As $d_v\leq6$, this gives
\begin{equation*}
 |\mathcal R_v|\leq\frac1{32}\left(\frac{10}{9}\right)^6<\frac1{16}.
\end{equation*}
In particular $1+\mathcal R_v$ is nonzero, and so is
$P_G=P_{G-v}(\boldsymbol{\omega}^{(1)})(1+\mathcal R_v)$.
This proves both assertions.

On any periodic cube, equation~\eqref{eq:torus-ratio} now gives
\begin{equation*}
 \left|\frac1V\frac{DQ_V}{Q_V}\right|
 \leq\frac{1/16}{1-1/16}=\frac1{15}.
\end{equation*}
Cauchy's estimate on $|t|=1/108$ therefore gives
\begin{equation}\label{eq:uniform-newton}
 \frac1V\bigl|H_m[Q_V](y)\bigr|\le\frac{108^m}{15}
 \qquad(L\ge3,\ m\ge1,\ |y|=3/2).
\end{equation}
Taking $L>2m$ and using \eqref{eq:newton} proves \eqref{eq:ratioheight}.
\end{proof}

\begin{theorem}[All-order height bound]\label{thm:height}
For all $n\ge1$ and $0\le k\le2n$,
\begin{equation}\label{eq:height}
 |[y^k]\Pal_n(y)|<227^n(2/3)^k\le227^n<2^{8n}.
\end{equation}
\end{theorem}
\begin{proof}
On $|y|=3/2$ we have $|1-y|\ge1/2$ and, by
lemma~\ref{lem:ratioheight}, $|G_m(y)|\le108^m$.
Applying \eqref{eq:moment} and extending the sum to negative
values of $m$ in the upper bound, we find
\begin{align}
 |\Pal_n(y)|
 &\le 2^n\left(\tfrac12\binom{2n}n
             +\sum_{m=1}^n\binom{2n}{n+m}108^m\right)\notag\\
 &\le 2^n\sum_{m=-n}^n\binom{2n}{n+m}108^m
   =\left[2\left(108+2+\frac1{108}\right)\right]^n<227^n.
\end{align}
By theorem~\ref{thm:integrality} the quotient in \eqref{eq:moment}
is a polynomial, regular also at $y=1$. Cauchy's coefficient
estimate now gives \eqref{eq:height}.
\end{proof}

For the high-temperature expansion in
appendix~\ref{app:series-expansions} we need a bound uniform in $L$.
On a periodic cube of side $L\ge3$ put $s=t/(1+t)^2$, $\kappa^2=y$ and
$U_V=Q_V(t,\kappa^2)/(1+t)^V$. Then \eqref{eq:fold-log} gives
\begin{equation}\label{eq:Cnlog}
 C_{V,n}(\kappa^2):=-\frac nV[s^n]\log U_V=(1-\kappa^2)^n \Pal_{V,n}(\kappa^2).
\end{equation}
By \eqref{eq:trace-to-torus}, $C_{V,n}$ is a polynomial in $y$.
The degree bound in \eqref{eq:euler-degree} implies that the
coefficient of $(y-1)^r$ in $\log U_V$ has degree at most $r$
in $s$. Thus $C_{V,n}$ vanishes to order at least $n$ at $y=1$,
even for $L\le2n$. It follows that $\Pal_{V,n}$ is a polynomial.
Using \eqref{eq:uniform-newton} in place of \eqref{eq:ratioheight}
gives $|\Pal_{V,n}(y)|<227^n$ on $|y|=3/2$.

The domain of convergence obtained in this way need not contain
the physical endpoint $\xi=\xi_0$. To reach it we used the
magnetization bound in sections~\ref{sec:passage-zero}
and~\ref{sec:zero-field}.

\begin{corollary}[Convergence near the origin]\label{cor:germs}
The two generating functions in \eqref{eq:Bndef} converge normally
in a neighbourhood of $(\xi,y)=(0,0)$ and locally uniformly for
$|\xi|<1/227$, $|y|\le3/2$.
\end{corollary}
\begin{proof}
The maximum modulus principle gives $|\Pal_n(y)|\le227^n$ on the closed
disk. In fact \eqref{eq:height} bounds the sum of the absolute values
of the monomials of $\Pal_n$ by $(2n+1)227^n$ there. Multiplication by
$|\xi|^n$ makes this bound summable on each compact subset of the
stated domain.
\end{proof}

\subsection{Kronecker substitution and the balance function}
\label{sec:packing}

We evaluate $\Pal_n$ at a power of two large enough to separate
successive coefficients. Balanced residues allow either sign
in this form of Kronecker substitution~\cite[section~3.1]{Harvey}.
For a common truncation order $N$ and $1\leq n\leq N$, put
\begin{equation}\label{eq:packingnotation}
 M=2^{9N},\qquad R_n=2^{9n},\qquad
 \begin{aligned}
 \remn_R(r)&=r-R\left\lfloor\frac rR\right\rfloor,\\
 \bal_R(r)&=r-R\left\lfloor\frac rR+\frac12\right\rfloor .
 \end{aligned}
\end{equation}
For $r\in\Z$ and an integer $R>0$, $\remn_R(r)$ is the least
nonnegative residue of $r$ modulo $R$. The balance function
$\bal_R$ gives the balanced residue of $r$ modulo $R$, the unique
representative in $[-R/2,R/2)$. For the coefficients in
\eqref{eq:row-polynomial} set
\begin{equation}
 b_{n,k}=\remn_{R_n}(a_{n,k}),\qquad 0\le k\le2n .
\end{equation}
By \eqref{eq:height}, $|a_{n,k}|<2^{8n}\le R_n/2$, so the
residue determines $a_{n,k}$ uniquely. Since $R_n$ divides $M$,
we can extract that residue from the integer
\begin{equation}\label{eq:Wexact}
 W_n=\Pal_n(M)=\sum_{j=0}^{2n}a_{n,j}M^j\in\Z.
\end{equation}

\begin{theorem}[Balanced packing]\label{thm:pack}
For $N\ge n\ge1$, $M=2^{9N}$, $R_n=2^{9n}$ and $0\le k\le2n$,
\begin{equation}\label{eq:packfull}
 a_{n,k}=\bal_{R_n}\!\left(\remn_{R_n}\!\left(
 \left\lfloor\frac{2W_n+M^k}{2M^k}\right\rfloor\right)\right).
\end{equation}
In particular the inner remainder gives the same residue $b_{n,k}$
for every $N\ge n$.
\end{theorem}
\begin{proof}
Dividing \eqref{eq:Wexact} by $M^k$, we have
\begin{equation}
 \frac{W_n}{M^k}=U_k+\delta_k,\qquad
 U_k=\sum_{j=k}^{2n}a_{n,j}M^{j-k},\qquad
 \delta_k=\sum_{j=0}^{k-1}a_{n,j}M^{j-k}.
\end{equation}
Since the coefficients are integers, \eqref{eq:height} gives
\begin{equation}
 |\delta_k|\le(2^{8n}-1)\sum_{\ell=1}^{k}M^{-\ell}
 \le\frac{2^{8n}-1}{M-1}<\frac12 .
\end{equation}
The last inequality follows from $M\ge2^{9n}\ge2^{8n+1}$.
In particular the bound is strict even for $n=N=1$.
Rounding to the nearest integer gives, for either sign of $W_n$,
\begin{equation}
 \left\lfloor\frac{2W_n+M^k}{2M^k}\right\rfloor
 =\left\lfloor U_k+\frac12+\delta_k\right\rfloor=U_k .
\end{equation}
Since $U_k-a_{n,k}$ is divisible by $M$ and $R_n$ divides $M$,
the remainder modulo $R_n$ is $b_{n,k}$. Its unique representative
in $[-R_n/2,R_n/2)$ is $a_{n,k}$ by \eqref{eq:height}.
\end{proof}

It remains to compute $W_n$ from the lattice. We can do so
by evaluating \eqref{eq:bulk-galois} at $y=M$, without
first determining any of the coefficients $a_{n,k}$.

\begin{theorem}[All-order reconstruction]\label{thm:main}
Let $1\le n\le N$ and $0\le k\le2n$. On a single periodic cube
with $L>2N$ and $V=L^3$, form $Q_V$ by the Kummer trace
\eqref{eq:trace}. Then the following finite expressions determine
$b_{n,k}$ and its balanced residue $a_{n,k}$,
\begin{align}
 g_m&=-\frac{H_m[Q_V](M)}{V}
     =-\frac1V[t^m]\mathscr C_m[Q_V](t,M),
     \qquad 1\le m\le n, \label{eq:main-g}\\
 W_n&=\frac{\tfrac12\binom{2n}{n}+\sum_{m=1}^n\binom{2n}{n+m}g_m}
              {(1-M)^n},\label{eq:main-W}\\
 b_{n,k}&=\remn_{R_n}\!\left(
       \left\lfloor\frac{2W_n+M^k}{2M^k}\right\rfloor\right),\qquad
 a_{n,k}=\bal_{R_n}(b_{n,k}).\label{eq:main-b}
\end{align}
The divisions in \eqref{eq:main-g} and \eqref{eq:main-W} are exact,
and
\begin{equation}\label{eq:main-height}
 W_n=\Pal_n(M),\qquad \Pal_n\in\Z[y],\qquad
 \deg \Pal_n\le2n,\qquad |a_{n,k}|<2^{8n}.
\end{equation}
The residue and the signed coefficient are independent of $N$ and
$L$ in the indicated ranges.
\end{theorem}
\begin{proof}
The Kummer trace in \eqref{eq:bulk-galois} gives a polynomial
in $\Z[t,y]$. We can therefore set $y=M$ in each factor of the
cyclotomic norms,
\begin{align}
 \left.\Nm_{E(t)(\zeta_d)/E(t)}Q_V(\zeta_dt,y)\right|_{y=M}
 &=\prod_{j\in(\Z/d\Z)^\times}Q_V(\zeta_d^j t,M)\notag\\
 &=\Nm_{\Q(t)(\zeta_d)/\Q(t)}Q_V(\zeta_dt,M).
 \label{eq:reconstruction-norm}
\end{align}
Specialization also commutes with extraction of the coefficient
of $t^m$. This gives \eqref{eq:main-g} by \eqref{eq:cyclo}.

Since $L>2N$, equations~\eqref{eq:newton} and~\eqref{eq:Gint}
give $g_m=G_m(M)\in\Z$ for $1\le m\le n$. The division by $V$
is exact already in $\Z[y]$. By \eqref{eq:moment} the numerator
in \eqref{eq:main-W} is $(1-M)^n\Pal_n(M)$. The quotient is
an integer by \eqref{eq:degree}. This proves \eqref{eq:main-W}.
The bounds in \eqref{eq:main-height} follow from \eqref{eq:degree}
and \eqref{eq:height}. Theorem~\ref{thm:pack} now gives
\eqref{eq:main-b}, independently of $N$ and $L$ in the stated ranges.
\end{proof}

In particular, taking $N=n$ we recover all the coefficients from
$\Pal_n(2^{9n})$ without computing $\Pal_1,\ldots,\Pal_{n-1}$.

\subsection{Cyclotomic trace for the balance function}

The trace in \eqref{eq:coefficients} extracts the coefficient of
$y^k$ directly. We can also recover the same integer from its
residue in \eqref{eq:main-b} by a sum of cyclotomic traces.

\begin{theorem}[Galois balance identity]\label{thm:balance}
For any even integer $R>0$ and $r\in\Z$,
\begin{equation}\label{eq:baltrace}
 \bal_R(r)=-\frac12-\sum_{\substack{d\mid R\\d>1}}
 \Tr_{\Q(\zeta_d)/\Q}\left(\frac{\zeta_d^{r+R/2}}{1-\zeta_d^{-1}}\right).
\end{equation}
Consequently, the Ising coefficients satisfy
\begin{equation}\label{eq:balcoeff}
 a_{n,k}=-\frac12-\sum_{j=1}^{9n}
 \Tr_{\Q(\zeta_{2^j})/\Q}
 \left(\frac{\zeta_{2^j}^{b_{n,k}+2^{9n-1}}}{1-\zeta_{2^j}^{-1}}\right).
\end{equation}
\end{theorem}
\begin{proof}
Let $\sigma_j X=\zeta_R^j X$ and $\delta=X\partial_X$.
The exponents in $U(X)=\sum_{a=-R/2}^{R/2-1}X^a$ represent all
residue classes exactly once. By character
orthogonality~\cite[corollary~4.2]{ConradCharacters},
\begin{equation}\label{eq:balance-projector}
 \frac1R\sum_{j=0}^{R-1}\zeta_R^{jr}\sigma_{-j}U(X)
   =X^{\bal_R(r)} .
\end{equation}
Applying $\delta$ and setting $X=1$, we obtain
\begin{equation}
 \bal_R(r)=\frac1R\sum_{j=0}^{R-1}\sum_{a=-R/2}^{R/2-1}a\zeta_R^{j(r-a)}.
\end{equation}
At $j=0$ the term $a=-R/2$ is unpaired and gives $-1/2$.
For $1\le j<R$ put $q=\zeta_R^{-j}$. Differentiating the finite
geometric sum before specializing to this root of unity gives
\[
 \sum_{\ell=0}^{R-1}q^\ell=0,\qquad
 \sum_{\ell=0}^{R-1}\ell q^\ell=-\frac R{1-q}.
\]
Putting $a=\ell-R/2$, we therefore find
\begin{equation}
 \frac1R\sum_{a=-R/2}^{R/2-1}a\zeta_R^{-ja}
   =-\frac{\zeta_R^{jR/2}}{1-\zeta_R^{-j}}.
\end{equation}
Restoring the factor $\zeta_R^{jr}$ gives
\begin{equation}
 \bal_R(r)=-\tfrac12-\sum_{j=1}^{R-1}
 \frac{\zeta_R^{j(r+R/2)}}{1-\zeta_R^{-j}}.
\end{equation}
For each divisor $d>1$ of $R$ the roots $\zeta_R^j$ of order $d$
form the Galois orbit of $\zeta_d$ over $\Q$. Grouping the terms by
these orbits proves \eqref{eq:baltrace}. For $R=R_n=2^{9n}$
the nontrivial divisors are $2^j$ with $1\le j\le9n$.
Taking $r=b_{n,k}$ and applying theorem~\ref{thm:pack} gives
\eqref{eq:balcoeff}.
\end{proof}

\section{High- and low-temperature series expansions}
\label{app:series-expansions}

The first $r$ polynomials $\Pal_n$ give the high-temperature expansion
of the zero-field pressure through order $r$. At low temperature
infinitely many terms cancel to give the ground-state limit.
For each positive power of $y$, the inverse moment transform
gives the coefficient as a finite sum.
For the relation between the low-temperature expansion at large
field and the high-temperature expansion at small field
see~\cite{KatsuraYazakiTakaishi}.

\subsection{High-temperature expansion}

Put $v=\tanh K$ as in section~\ref{sec:critical-series}. Since
$y=(1-v)^2/(1+v)^2$ and $\xi_0=v/(1+v)^2$, we have
\begin{equation}\label{eq:thermal-row}
 U_n(v)=\xi_0^n\Pal_n(y)=v^n\sum_{k=0}^{2n}a_{n,k}
 \frac{(1-v)^{2k}}{(1+v)^{2n+2k}} .
\end{equation}
In particular, $U_n(v)=O(v^n)$.

To justify the field derivatives in \eqref{eq:critical-responses},
recall that on a periodic cube $\Pal_{V,n}$ is a polynomial
even for $L\le2n$. By the argument following \eqref{eq:Cnlog},
$|\Pal_{V,n}(y)|\le227^n$ on $|y|=3/2$ and hence throughout the disk.
Near $K=h=0$ we have $|y|<3/2$ and $227|\xi|<1$. Thus the series
\eqref{eq:finite-pressure} defines the analytic continuation of
the pressure to a common complex neighbourhood. Since $\Pal_{V,n}=\Pal_n$
for $L>2n$, the series converge locally uniformly to \eqref{eq:field}.
Cauchy's integral formula gives convergence of the field derivatives.

For $K$ in this high-temperature neighbourhood put
$\chi_j=\partial_h^j\psi_{3\mathrm D}(y,h)|_{h=0}$.
Dividing the $j$th cumulant of the total spin by $V$ and taking
the thermodynamic limit gives $\chi_j$, the connected $j$-spin
correlation function at zero momentum~\cite[eq.~(8)]{ButeraPernici}.
For high-temperature expansions of the higher susceptibilities
see~\cite{ButeraPerniciSuscept}.
Since $\sech^{2n}h=1-nh^2+n(3n+1)h^4/6+O(h^6)$, the
pressure formula \eqref{eq:field} gives
\begin{align}
 \chi_2&=1+2\sum_{n\geq1}\xi_0^n\Pal_n(y)=1+2\calB(\xi_0,y),\label{eq:ht-cumulants}\\
 \chi_4&=-2-4\sum_{n\geq1}(3n+1)\xi_0^n\Pal_n(y)
        =-2\chi_2-12\xi_0\partial_\xi\calB(\xi_0,y).\label{eq:chi4-moments}
\end{align}
For example, the first two polynomials in
appendix~\ref{app:finite-lattice} give
$Y=1+12v+78v^2+O(v^3)$ for the quotient \eqref{eq:critical-magnetic}.

The zero-field pressure through fourth order is
\begin{equation}\label{eq:ht-pressure}
 \psi_{3\mathrm D}(y,0)=\log 2+3\log\cosh K+3\tanh^4 K+O(\tanh^6 K).
\end{equation}
Applying $K^2d^2/dK^2$ gives $c(T,0)/k_B=3v^2+35v^4+O(v^6)$.
We can check \eqref{eq:ht-pressure} by summing over subgraphs
in which every vertex has even degree~\cite[eqs.~(3.44) and~(3.45)]{FriedliVelenik}.
On a periodic cube of even side $L>4$ all cycles have even length.
The shortest are the $3L^3$ elementary squares, which give the
term $3\tanh^4 K$ in the pressure per spin.

\subsection{Low-temperature expansion}

At $y=0$ only the two configurations with no unlike neighbours
contribute, so $Q_V(t,0)=1+t^V$. For $L>2n$ this gives
$G_m(0)=0$ for $1\leq m\leq n$. Hence \eqref{eq:moment} yields
$\Pal_n(0)=\tfrac12\binom{2n}{n}$. Every order therefore contributes
to the constant term of the pressure after subtraction of $3K$.
The uniform bound \eqref{eq:error} allows us to take the limit
$y\downarrow0$ term by term, giving
\begin{equation}
 \lim_{K\to\infty}\bigl[\psi_{3\mathrm D}(y,0)-3K\bigr]
 =\log 2-\frac12\sum_{n\geq1}\frac{1}{n4^n}\binom{2n}{n}=0 .
\end{equation}
The sum follows by integrating the binomial series. The ground-state
energy per spin is $-3J$.

For the higher powers of $y$ we use \eqref{eq:inverse-moment}.
With plus boundary conditions the coefficient of $y^s$ in
$\log Q_{LLL}(t,y)$ is a polynomial in $t$ of degree at most
$(s/3)^{3/2}$, uniformly in $L$, by the proof of
lemma~\ref{lem:magnetic-degree}. We can therefore set $t=1$ in
each coefficient $C_s^*(t)=[y^s]f(t,y)$ of \eqref{eq:layers}.

On a cube of side $L$ the zero-field pressure with plus
boundary conditions is $K(3+3/L)+L^{-3}\log Q_{LLL}(1,y)$.
To justify taking the limit term by term, put $\kappa=e^{-2K}$.
As in ref.~\cite[appendix~B.1]{LiLiQiSun}, the contours are the
connected components of the dual plaquettes separating unlike
spins. Two plaquettes meeting at a vertex belong to the same
component. Thus $Q_{LLL}(1,\kappa^2)$ is the sum over families of
pairwise disjoint contours, each contour $\gamma$ of $|\gamma|$
plaquettes having weight $\kappa^{|\gamma|}$~\cite[eqs.~(5.41)--(5.43)]{FriedliVelenik}. The contours may be nested.

At most $C^s$ connected sets of $s$ plaquettes meet a given
plaquette, for a constant $C$ independent of $L$. Indeed,
the graph of plaquettes joined when
they meet has bounded degree, and a walk of length $2(s-1)$
traverses a spanning tree of each such set. Thus for sufficiently
small $|\kappa|$,
\[
 \sum_{\gamma':\,\gamma'\cap\gamma\ne\varnothing}
      |\kappa|^{|\gamma'|}e^{|\gamma'|}
 \le |\gamma|\sum_{s\ge1}(Ce|\kappa|)^s\le|\gamma|.
\]
The cluster expansion criterion~\cite{KoteckyPreiss} gives absolute
convergence of the series for the logarithm. By the bound on
clusters containing a given contour~\cite[theorem~5.4]{FriedliVelenik}, the absolute sum is at most
$\sum_\gamma (e|\kappa|)^{|\gamma|}=O(L^3)$ by the same count. Thus the
logarithm per spin is locally bounded uniformly in $L$.
Every edge boundary has even size, so the expansion is analytic in
$y=\kappa^2$ at zero. For real $y>0$ in this neighbourhood the
logarithm per spin tends to $\psi_{3\mathrm D}(y,0)-3K$. By Vitali's
theorem~\cite[theorem~B.25]{FriedliVelenik} the
convergence is locally uniform, so Cauchy's integral formula identifies
the limiting Taylor coefficients with those of
$\psi_{3\mathrm D}(y,0)-3K$.
Equation~\eqref{eq:newton} gives
\begin{equation}\label{eq:lt-pressure}
 [y^s]\left(\psi_{3\mathrm D}(y,0)+\tfrac34\log y\right)
 =C_s^*(1)=-\sum_{m=1}^{\lfloor(s/3)^{3/2}\rfloor}
                         \frac{[y^s]G_m(y)}{m},\qquad s\geq1 .
\end{equation}
For example, through order $y^6$ only $G_1=-y^3$ and
$G_2=7y^6-6y^5$ enter, giving
$\psi_{3\mathrm D}(y,0)=3K+y^3+3y^5-\tfrac72 y^6+O(y^7)$.
The terms through $y^5$ agree with the expansion in
ref.~\cite[theorem~5.15]{FriedliVelenik} for $d=3$.

At $s=32$ the upper limit in \eqref{eq:lt-pressure} is 34.
Thus the first 34 polynomials suffice for the low-temperature
expansion through order $y^{32}$ used in
section~\ref{sec:critical-series}.

\section{Numerical results at zero field}
\label{app:numerical-estimates}

The first 34 polynomials give a critical temperature one part per
million below the Monte Carlo estimate (table~\ref{tab:critical-comparisons}).
With $\delta=0.52$ as in section~\ref{sec:critical-series} we find
$\alpha\simeq0.11015$. The choices $\delta=0.49$ and $0.55$ give
$0.11107$ and $0.10892$, respectively.

\begingroup
\setlength{\intextsep}{5pt}
\setlength{\abovecaptionskip}{5pt}
\enlargethispage{2\baselineskip}

\begin{table}[!ht]
\centering
\small
\begin{tabular*}{\linewidth}{@{\extracolsep{\fill}}lcc@{}}
\toprule
Method & $k_BT_c/J$ & $\alpha$ \\
\midrule
Pressure series (order 34, this work) & $4.51151873$ & $0.11015$ \\
Monte Carlo, Ferrenberg et al.\ (constrained fits)~\cite[table~X]{Ferrenberg} & $4.51152326(10)$ & $0.11026(26)$ \\
Monte Carlo, Hasenbusch~\cite[eq.~(40)]{Hasenbusch2021} & --- & $0.11006(15)$ \\
Conformal bootstrap, Chang et al.~\cite[table~1]{Chang} & --- & $0.11008708(35)$ \\
\bottomrule
\end{tabular*}
\caption{Critical temperature and specific-heat exponent. We convert
the reference results using $\alpha=2-3\nu$, with $1/\nu=3-\Delta_\epsilon$
for the bootstrap. Parentheses give propagated uncertainties.}
\label{tab:critical-comparisons}
\end{table}

We compute the specific heat at all 50 temperatures of Feng and
Bl\"ote~\cite[table~III]{FengBlote} without fitting their data
(figure~\ref{fig:heat-comparison}). Our order-34 continuation
$c_{\rm cont}$ lies within the quoted errors at 45 temperatures.
The largest value of $|c_{\rm cont}/c_{\rm MC}-1|$ is $0.6735\%$.

We use the spread among approximants to gauge the
uncertainty~\cite{GuttmannEnting,ButeraPernici}. At fixed $K_c$ we
use the three pairs $(\delta,\alpha)$ given above. Below $T_c$ we
consider five forms of the matching term for each pair. For each
choice we average $(c-c_{\rm cont})^2$ over the Pad\'e approximants.
These averages enter with equal weight.

\begin{figure}[!ht]
\centering
\setlength{\abovecaptionskip}{0pt}
\includegraphics[width=0.85\linewidth]{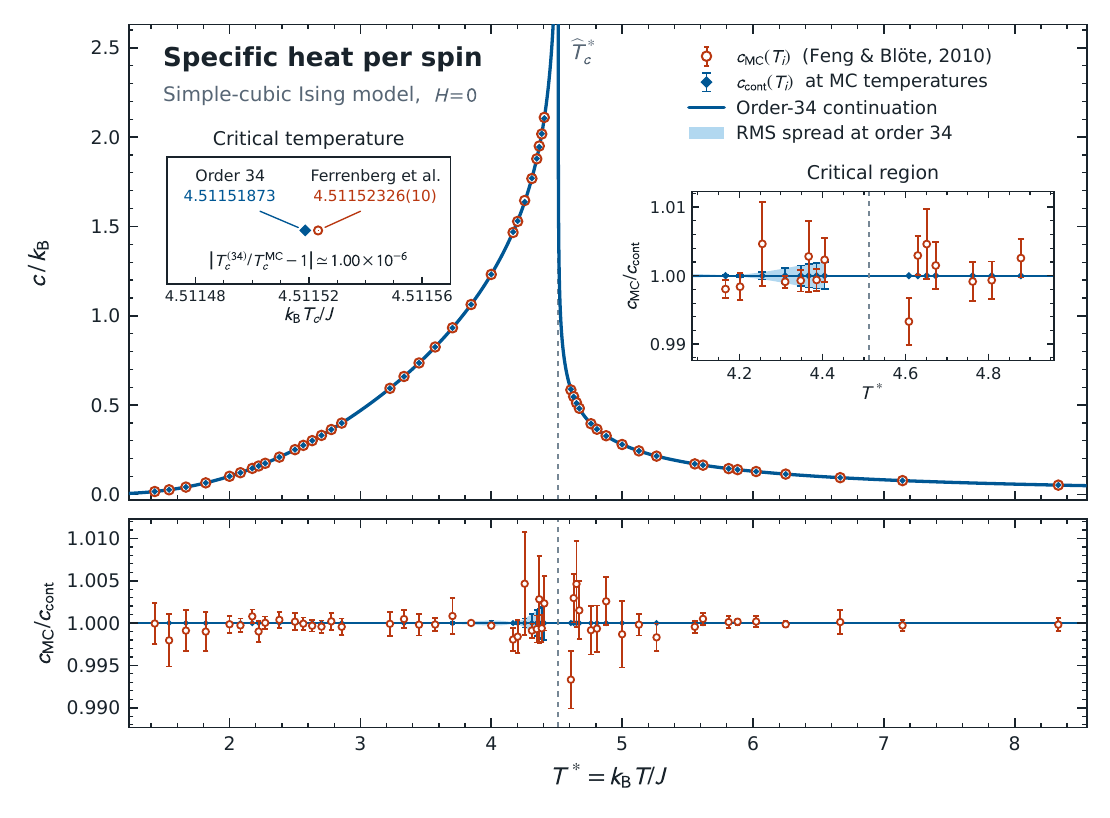}
\caption{Specific heat per spin. The red bars give the Monte Carlo errors.
The blue bars and band show the root-mean-square deviation of the
order-34 continuations from $c_{\rm cont}$.}
\label{fig:heat-comparison}
\end{figure}
\endgroup

\begin{samepage}
\section{Reduction from three to two dimensions}
\label{app:dimensional-reduction}

When the coupling between planes vanishes, the simple cubic Ising
model reduces to independent square lattices. In our solution the
reduction holds for each polynomial separately. We carry out the
reduction with the two couplings in each plane kept independent.
\par\end{samepage}

\subsection{The anisotropic model}

For $d=2,3$ let $J_i\ge0$ be the
finite exchange coupling along axis $i$. For $0<T<\infty$ and
real reduced magnetic field $h$, put
\begin{equation}
 K_i=\frac{J_i}{k_BT}\ge0,\quad y_i=e^{-4K_i},\quad
 Y_d=\prod_{i=1}^dy_i,\quad
 \eta=\frac{t}{(1+t)^2}=\frac1{4\cosh^2h}.
\end{equation}
Here $\mathbf K=(K_1,\ldots,K_d)$, $\mathbf y=(y_1,\ldots,y_d)$
and $t=e^{-2h}$. Thus $0<y_i\le1$, with $y_i=1$ precisely when
$J_i=0$, and $0<\eta\le1/4$, with equality at the upper endpoint
precisely when $h=0$. In the formal expansions we regard $t$ and
the $y_i$ as independent indeterminates.

Let $G=(\Lambda,E_G)$ be the nearest-neighbour graph of a torus
with all side lengths at least three or of a box with plus
boundary conditions. Put $V=|\Lambda|$. For a box, $E_G$ contains
only internal edges. We include the bonds to the fixed exterior
spins when computing the energy.
For a set $S$ of minus spins let $e_i(S)$ count the edges parallel
to axis $i$ with both endpoints in $S$. There are $2|S|$ edge
incidences in this direction, of which $2e_i(S)$ are internal to
$S$. The remaining $2p_i(S)$ cross its boundary, where
$p_i(S)=|S|-e_i(S)$.
Dividing the partition function by the Boltzmann weight of the
all-plus configuration gives the normalized partition function
\begin{equation}\label{eq:directional-Q}
 Q_G^{(d)}(t,\mathbf y)=\sum_{S\subseteq\Lambda}t^{|S|}
 \prod_{i=1}^dy_i^{p_i(S)} .
\end{equation}
Let $E_i$ be the set of edges in $E_G$
parallel to axis $i$, and let $d_v$ be the degree of $v$ in $G$. In the
Kummer trace with generators $z_v$ we replace
the vertex weight $ty^3$ by $tY_d$ and the edge weight $y^{-1}$ by
$y_i^{-1}$,
\begin{equation}
 \Phi_G^{(d)}=\prod_{v\in\Lambda}(1+tY_d z_v^{-d_v})
  \prod_{i=1}^d\prod_{\{v,w\}\in E_i}
  (1+z_v+z_w+y_i^{-1}z_vz_w).
\end{equation}
The constraints in \eqref{eq:constraint} are independent of the
edge directions. Thus the Kummer trace \eqref{eq:trace} again
extracts the constant term, with weight
$t^{|S|}Y_d^{|S|}\prod_i y_i^{-e_i(S)}$ for the set $S$.

In the occupation ratio recursion \eqref{eq:vertex-ratio} the
initial activity is $tY_d$. Deleting an occupied vertex multiplies
the activity of each neighbour in direction $i$ by $y_i^{-1}$.
Every shifted activity is still proportional to $t$. On a torus
with each side greater than $2m$, the ball of radius $m-1$ about
a vertex $o$ agrees with that on the infinite lattice, including
the direction of every edge. Thus lemma~\ref{lem:stabilize} and
proposition~\ref{prop:Gint} give, in terms of the occupation
ratio $\mathcal R_o$ at $o$,
\begin{equation}
 G_m^{(d)}=-[t^m]\frac{\mathcal R_o}{1+\mathcal R_o}
          =-[t^m]\frac{Q^{(d)}_{V,o}}{Q_V^{(d)}}\in\Z[\mathbf y],
\end{equation}
where the numerator on the right restricts the sum to $S\ni o$.
Indeed $Q_V^{(d)}$ has constant term one, so the coefficients of its formal
inverse in $t$ belong to $\Z[\mathbf y]$.

On a torus spin reversal preserves every $p_i(S)$. Thus
$Q_V(t,\mathbf y)/(1+t)^V$, where $Q_V=Q_V^{(d)}$, is invariant
under $t\mapsto t^{-1}$. The invariant $\eta$ is the $s$ of
section~\ref{sec:descent}. Let $r_j$ be the zeros of $Q_V$,
counted with multiplicity. As in the derivation of
\eqref{eq:trace-to-torus}, we find
\begin{align}
 -\frac1V\log\frac{Q_V(t,\mathbf y)}{(1+t)^V}
 &=\sum_{n\ge1}\frac{\eta^n}{n}C_{V,n},\notag\\
 C_{V,n}&=\frac{1}{2V}\sum_{j=1}^V(2+r_j+r_j^{-1})^n .
\end{align}
Expanding the $n$th power and using stabilization for side lengths
greater than $2n$ gives
\begin{equation}\label{eq:directional-C}
 C_n^{(d)}(\mathbf y)
 =-\frac nV[\eta^n]\log\frac{Q_V(t,\mathbf y)}{(1+t)^V}
 =\frac12\binom{2n}{n}+\sum_{m=1}^n\binom{2n}{n+m}G_m^{(d)}(\mathbf y).
\end{equation}
Here $t=\eta+O(\eta^2)$ at the origin. Since $0\le p_i(S)\le |S|$,
the degree in each $y_i$ of $[t^j]Q_G^{(d)}$ is at most $j$.
Each product in $[t^m]\log Q_G^{(d)}$ has indices adding to $m$,
so the same argument gives $\deg_{y_i}G_m^{(d)}\le m$ and hence
$\deg_{y_i}C_n^{(d)}\le n$. The integer transform
\eqref{eq:directional-C} preserves integrality, since
$\tfrac12\binom{2n}{n}=\binom{2n-1}{n-1}$.

The divisibility result of section~\ref{sec:coefficient-reconstruction}
applies on the isotropic diagonal,
\begin{equation}
 C_n^{(3)}(y,y,y)=(1-y)^n\Pal_n(y),\qquad \xi=(1-y)\eta .
\end{equation}
Already $C_1^{(3)}=1-y_1y_2y_3$ need not vanish at $y_3=1$.
We therefore set $y_3=1$ in the multivariate polynomials $C_n^{(3)}$
before any division by a power of $1-y$.

In \eqref{eq:thermal-evolution} we now take
$\kappa=\sqrt{y_i}$ on each bond parallel to axis $i$.
Lemma~\ref{lem:disk} applies to each bond separately, so
$Q_V$ is nonzero when all vertex fugacities have modulus less
than one~\cite[theorem~8.4]{BorceaBrandenII}.
By \eqref{eq:response-positive} and \eqref{eq:fourier-moment},
the coefficients $m_{V,n}=2C_{V,n}/4^n$ for $n\ge1$ are moments
of a probability measure on $[0,1]$. With $w=4\eta$, differentiating
the finite-volume pressure at $h>0$ gives the integral representation
of the magnetization in \eqref{eq:moment-resolvent}, as in
section~\ref{sec:finite-magnetization}. The magnetization per spin
is again bounded above by one. The proof of lemma~\ref{lem:uniform}
therefore gives \eqref{eq:moment-bound} uniformly in the couplings.
The bound passes to $m_n=2C_n^{(d)}/4^n$.

Define $\calF_d(\eta,\mathbf y)=\sum_{n\ge1}C_n^{(d)}(\mathbf y)\eta^n/n$
and $\calB_d=\eta\partial_\eta\calF_d$. On the torus the Boltzmann weight
of the all-plus configuration is $\exp[V(h+\sum_i K_i)]$.
Since $\log(2\cosh h)=-\tfrac12\log\eta$, we retain this term
exactly and truncate only the series for $\calF_d$. For the pressure
$\psi_{d\mathrm D}$ and its approximation $\psi_{d\mathrm D,N}$ at
integer order $N\ge1$, we obtain
\begin{equation}\label{eq:directional-pressure}
 \begin{aligned}
 \psi_{d\mathrm D}(\mathbf K,h)&=\log(2\cosh h)-\tfrac14\log Y_d
 -\calF_d(\eta,\mathbf y),\\
 \psi_{d\mathrm D,N}(\mathbf K,h)&=\log(2\cosh h)-\tfrac14\log Y_d
 -\sum_{n=1}^N\frac{C_n^{(d)}(\mathbf y)}{n}\eta^n,\\
 0&\le\psi_{d\mathrm D,N}-\psi_{d\mathrm D}\le\frac1{\sqrt N}.
 \end{aligned}
\end{equation}

In three dimensions, setting $K_1=K_2=K_3=K$ gives
$\psi_{3\mathrm D}(K,K,K,h)=\psi_{3\mathrm D}(y,h)$
in the notation of \eqref{eq:field}, with $y=e^{-4K}$. Indeed,
$\calF_3(\eta,y,y,y)=\calF((1-y)\eta,y)$ and
$\calB_3(\eta,y,y,y)=\calB((1-y)\eta,y)$ as identities of formal
series. The pressure bound extends the identity for $\calF_3$
to $\eta=1/4$ for all physical $y$.

\subsection{Decoupling the layers}

We now set $K_3=0$ with $K_1,K_2$ and $h$ fixed. Since
$y_3=1$, the vertex weight in the trace becomes $tY_2$ and
each vertical edge contributes $(1+z_v)(1+z_w)$.
If a vertex has $q_v$ vertical
neighbours and $d_v^\parallel=d_v-q_v$ in-plane neighbours, the
product $R(z_v)$ of the remaining edge factors has degree at most
$d_v^\parallel$.
Consequently
\begin{align}
 \CT_{z_v}\!\left[(1+tY_2z_v^{-d_v})(1+z_v)^{q_v}R(z_v)\right]
 &=R(0)+tY_2[z_v^{d_v^\parallel}]R(z_v)\notag\\
 &=\CT_{z_v}\!\left[(1+tY_2z_v^{-d_v^\parallel})R(z_v)\right].
\end{align}
In an $a\times b\times c$ box with plus boundary conditions,
eliminating the vertical factors at every vertex leaves a product of
$c$ independent traces, one for each square lattice. Denoting the
logarithmic derivative coefficients of \eqref{eq:Hdef} for the
box and a single layer by $H_{abc,m}^{(3)}$ and $H_{ab,m}^{(2)}$,
respectively, we obtain
\begin{equation}
 Q_{abc}^{(3)}(t,y_1,y_2,1)=[Q_{ab}^{(2)}(t,y_1,y_2)]^c,\qquad
 H_{abc,m}^{(3)}(y_1,y_2,1)=cH_{ab,m}^{(2)}(y_1,y_2).
\end{equation}
For periodic boundary conditions with $a,b,c\ge3$, put $V_2=ab$ and $V_3=abc$.
The same elimination gives
\[
 Q_{V_3}^{(3)}(t,y_1,y_2,1)=[Q_{V_2}^{(2)}(t,y_1,y_2)]^c .
\]
The factor $c$ cancels on dividing the logarithmic derivative by $V_3$.
After stabilization this gives $G_m^{(3)}(y_1,y_2,1)=G_m^{(2)}(y_1,y_2)$.
By \eqref{eq:directional-C} we obtain the polynomial identity
\begin{equation}\label{eq:cubic-planar}
 C_n^{(3)}(y_1,y_2,1)=C_n^{(2)}(y_1,y_2),\qquad n\ge1 .
\end{equation}

The reduction therefore holds for both generating functions,
\begin{align}
 \calF_3(\eta,y_1,y_2,1)&=\calF_2(\eta,y_1,y_2),\notag\\
 \calB_3(\eta,y_1,y_2,1)&=\calB_2(\eta,y_1,y_2).
\end{align}
For $0<y_1,y_2\le1$ the formal identities hold analytically for
$|\eta|<1/4$ since $C_n^{(d)}=4^nm_n/2$. At $\eta=1/4$ the bound on
$m_n/n$ still makes the series for $\calF_d$ summable. This bound
does not imply convergence of $\calB_d$ there. Thus for every real field
\begin{equation}
 \psi_{3\mathrm D}(K_1,K_2,0,h)=\psi_{2\mathrm D}(K_1,K_2,h).
\end{equation}
Restoring the interactions on the $V$ interlayer edges changes $\log Z_V$
by at most
$VK_3$. Taking the thermodynamic limit shows that
$|\psi_{3\mathrm D}(K_1,K_2,K_3,h)-\psi_{2\mathrm D}(K_1,K_2,h)|\le K_3$,
including at $h=0$.

\subsection{Onsager's solution for the square lattice at zero field}

At zero field we can sum the reduced series by comparing the
pressure with Onsager's solution~\cite{Onsager}. Write
$c_i=\cosh(2K_i)$, $s_i=\sinh(2K_i)$ and
$A(\theta_1,\theta_2)=c_1c_2-s_1\cos\theta_1-s_2\cos\theta_2$.
Equations~\eqref{eq:directional-pressure} and \eqref{eq:cubic-planar}
give the first line below, and the square-lattice solution gives
the second,
\begin{align}
 \psi_{2\mathrm D}(K_1,K_2,0)
 &=\log2+K_1+K_2-\sum_{n\ge1}\frac{C_n^{(3)}(y_1,y_2,1)}{n4^n}\notag\\
 &=\log2+\frac1{8\pi^2}\int_0^{2\pi}\!\!\int_0^{2\pi}
 \log A(\theta_1,\theta_2)\,d\theta_1d\theta_2 .
\end{align}
To compare the two normalizations explicitly, write
\[
 c_i=\frac{1+y_i}{2\sqrt{y_i}},\qquad
 s_i=\frac{1-y_i}{2\sqrt{y_i}},\qquad
 A=\frac{P_2}{4\sqrt{y_1y_2}},
\]
where
\begin{equation}
 P_2=(1+y_1)(1+y_2)-2\sqrt{y_2}(1-y_1)\cos\theta_1
                      -2\sqrt{y_1}(1-y_2)\cos\theta_2 .
\end{equation}
In the angular integral the constant
$-\tfrac12\log(y_1y_2)$ contributes $-\tfrac14\log(y_1y_2)=K_1+K_2$.
After cancelling these terms the identity takes the form
\begin{equation}
 \sum_{n\ge1}\frac{C_n^{(3)}(y_1,y_2,1)}{n4^n}
 =-\frac1{8\pi^2}\int_0^{2\pi}\!\!\int_0^{2\pi}
 \log\!\left(\frac{P_2}{4}\right)d\theta_1d\theta_2 .
\end{equation}
This equality compares the complete sums. The coefficientwise
reduction was obtained above for independent $\eta$ before imposing
the zero-field condition.

For finite positive couplings the trigonometric polynomial $A$ has minimum
\begin{equation}
 \delta=c_1c_2-s_1-s_2=\frac{(1-s_1s_2)^2}{c_1c_2+s_1+s_2}.
\end{equation}
Indeed $c_i^2=1+s_i^2$ gives the second equality by rationalization.
It follows that
$A=\delta+s_1(1-\cos\theta_1)+s_2(1-\cos\theta_2)$ can vanish only
at $\theta_1=\theta_2=0$ modulo $2\pi$, on the critical
curve~\cite{Onsager} (see also~\cite[theorem~1.1]{CimasoniDuminilCopin})
\[
 \sinh(2K_1)\sinh(2K_2)=1
 \quad\Longleftrightarrow\quad (1-y_1)(1-y_2)=4\sqrt{y_1y_2}.
\]
At criticality $A=\tfrac12 s_1\theta_1^2+\tfrac12 s_2\theta_2^2+
O(\|\theta\|^4)$ near the origin. Since
$\int_0^\varepsilon r|\log r|\,dr<\infty$, the logarithm remains
integrable there, in agreement with the zero-field moment bound.

\section{Extension to four dimensions and reduction to three}
\label{app:four-dimensional-model}

The same construction gives the pressure of the Ising ferromagnet
on the four-dimensional hypercubic lattice. Each site now has eight
nearest neighbours, so the Kummer trace requires nine phases.

We use the notation of appendix~\ref{app:dimensional-reduction} with
$d=4$ and four independent couplings $J_i\ge0$. Let $G$ be a torus
with all sides at least three or a box with plus boundary conditions.
Write $\Delta(G)=\max_v d_v$ for the maximum degree. The Laurent
polynomial entering the trace is
\begin{equation}
 \Phi_G^{(4)}=\prod_v(1+tY_4z_v^{-d_v})
 \prod_{i=1}^4\prod_{\{v,w\}\in E_i}
 (1+z_v+z_w+y_i^{-1}z_vz_w).
\end{equation}
For a box the weight $tY_4$ includes the bonds to the fixed
exterior spins.

\begin{samepage}
\begin{theorem}[Minimum uniform order of the Kummer trace]
For an integer $q\ge1$, let $\zeta_q$ be a primitive $q$th root of unity.\label{thm:trace4}
Over $\Q(\zeta_q,t,\mathbf y)$ adjoin the algebraically independent
variables $z_v$ and denote the resulting field and its subfield
generated by the $z_v^q$ by $L_q$ and $E_q$, respectively.
For $T_q=q^{-V}\Tr_{L_q/E_q}$,
\begin{equation}
 T_q\Phi_G^{(4)}=\CT_{\mathbf z}\Phi_G^{(4)}=Q_G^{(4)}
 \qquad(q>\Delta(G)),
\end{equation}
where $\CT_{\mathbf z}$ extracts the constant term in all the $z_v$.
The least such $q$ is $\Delta(G)+1$, hence nine when $G$ has a
vertex of degree eight.
\end{theorem}
\end{samepage}
\begin{proof}
As in theorem~\ref{thm:kummer}, the independent rotations of the
$z_v$ give $q^V$ automorphisms, and
\[
 T_q(\mathbf z^{\mathbf r})
 =\mathbf z^{\mathbf r}\prod_v\mathbf1_{q\mid r_v}.
\]
Since the exponent of $z_v$ has absolute value at most $d_v$,
$q>\Delta(G)$ selects the constant term. For a set $S$ of minus
spins the incident edges must supply $z_v$ at each endpoint
$v\in S$ and none at the other vertices. This gives exactly
\eqref{eq:directional-Q} for $d=4$.

Conversely, set $t=0$ and take the constant term at every vertex
except a vertex $v$ of maximum degree. This leaves $(1+z_v)^{d_v}$.
For $1\le q\le d_v$ the term $\binom{d_v}q z_v^q$ survives the trace.
\end{proof}

On a torus each shifted activity in the occupation ratio recursion
still contains a factor of $t$. Thus the argument of
lemma~\ref{lem:stabilize} applies in four dimensions. For all side
lengths greater than $2n$, spin reversal gives the polynomials
$C_n^{(4)}$ by \eqref{eq:directional-C}. Lemma~\ref{lem:disk}
applies to each bond with $\kappa=\sqrt{y_i}$, and the magnetization
per spin is again bounded above by one. Hence \eqref{eq:directional-pressure},
including the error bound at zero field, holds for $d=4$.

To recover the three-dimensional model, set $K_4=0$, or $y_4=1$,
before imposing isotropy. The torus separates into $\ell$ independent
three-dimensional layers, where $\ell$ is its fourth side length.
With $V_3$ sites per layer and $V_4=\ell V_3$ we have
\[
 Q_{V_4}^{(4)}(t,y_1,y_2,y_3,1)
 =\bigl[Q_{V_3}^{(3)}(t,y_1,y_2,y_3)\bigr]^\ell .
\]
In the logarithm per spin the factor $\ell$ cancels. Thus at every
order
\begin{equation}
 C_n^{(4)}(y_1,y_2,y_3,1)=C_n^{(3)}(y_1,y_2,y_3).
\end{equation}
For $K_1=K_2=K_3=K$, with $y=e^{-4K}$, this gives
$C_n^{(4)}(y,y,y,1)=(1-y)^n\Pal_n(y)$. For every real field,
\begin{equation}
 \psi_{4\mathrm D}(K,K,K,0,h)=\log(2\cosh h)-\tfrac34\log y
 -\calF\!\left(\frac{1-y}{4\cosh^2 h},y\right)=\psi_{3\mathrm D}(y,h).
\end{equation}

\section{Differential transcendence of the magnetic generating functions}
\label{app:differential-transcendence}

Our argument for differential transcendence in the field rests
on a simple geometric fact. Among finite sets on the simple
cubic lattice a cube has the largest possible volume for its
boundary size. We show that its contribution survives in the
logarithm per spin. The resulting degree growth rules out an
algebraic differential equation in the fugacity when the
temperature variable is kept indeterminate.

\subsection{An isoperimetric bound on the degrees of the coefficients}

For a set $S$ of reversed spins, the power of $t$ counts the
spins in $S$ and the power of $y$ counts half the boundary bonds.

It is convenient to impose plus boundary conditions on a cube of
side $L$. At each fixed $m$ the placement formula
\eqref{eq:placement} and \eqref{eq:stable} give
$L^{-3}H_m[Q_{LLL}]\to-G_m(y)$, since each of the finitely many
translation classes contributes with multiplicity
$\prod_i(L-r_i+1)_+/L^3\to1$ after normalization. Thus the
coefficient of $t^m$ in the logarithm per spin has the same limit
$-G_m(y)/m$ as for periodic boundary conditions. We write
\begin{equation}\label{eq:layers}
 f(t,y)=\lim_{L\to\infty}L^{-3}\log Q_{LLL}(t,y)
       =\sum_{s\ge0}C_s^*(t)y^s,\qquad \phi(s)=(s/3)^{3/2}.
\end{equation}
The limit is coefficientwise. The star distinguishes $C_s^*(t)$ from
the numerator $C_n(y)$ of the moment transform.
Here $s$ is a nonnegative integer. We put $\deg_t 0=-\infty$.

\begin{lemma}[Isoperimetric degree bound]\label{lem:magnetic-degree}
The coefficients $C_s^*(t)$ of $y^s$ in $f(t,y)$ are polynomials in
$t$ satisfying
\begin{equation}\label{eq:magnetic-degree}
 \deg_t C_s^*\le\phi(s),\qquad \deg_t C_{3\ell^2}^*=\ell^3\quad(\ell\ge1).
\end{equation}
Here $\ell$ is the integer side length of a cube.
\end{lemma}
\begin{proof}
For a nonempty finite set $S\subset\Z^3$ let $P_i$ be the cardinality
of its projection onto the coordinate plane perpendicular to axis $i$.
Each line parallel to that axis that meets $S$ contributes at
least two edges to the edge boundary of $S$. Hence $p(S)=3|S|-e(S)\ge
P_1+P_2+P_3$, where $e(S)$
counts the edges with both endpoints in $S$. We use the three-dimensional
discrete Loomis--Whitney inequality~\cite{LoomisWhitney}, which
follows directly here.
For the projection indicators $A(j,k),B(i,k),C(i,j)$ put
$a_j=\sum_k A(j,k)$ and $b_i=\sum_k B(i,k)$. Cauchy--Schwarz gives
\[
 |S|\le\sum_{i,j,k}A(j,k)B(i,k)C(i,j)
 \le\sum_{i,j}C(i,j)\sqrt{a_jb_i}\le\sqrt{P_1P_2P_3}.
\]
The arithmetic--geometric mean inequality gives $p(S)\ge3|S|^{2/3}$,
the three-dimensional edge bound~\cite[theorem~6]{EllisEtAl}
used for spin droplets in~\cite[supplement, section~S4]{LuoTian1}.
In the expansion of $\log Q_{LLL}$ in powers of $Q_{LLL}-1$,
a product of the weights of $r$ nonempty sets $S_j$ has $y$-degree
$s=\sum_j p(S_j)$ and $t$-degree at most
$\sum_j\phi(p(S_j))\le\phi(s)$. The last inequality is strict
for $r\ge2$. Since each $p(S_j)\ge3$, only $r\le s/3$
contribute. The degree bound is uniform in $L$ and passes to the
coefficientwise limit.
At $s=3\ell^2$, only the linear term in $Q_{LLL}-1$ can attain
degree $\ell^3$. All its contributions are positive. The translates
of a cube alone contribute $(L-\ell+1)^3/L^3\to1$ after normalization.
\end{proof}

In ref.~\cite[eqs.~(3.1)--(3.4)]{LiLiQiSun} we assigned separate
weights $Q=e^{-4K_1}$ and $V=e^{-4K_2}$ to the longitudinal and
transverse directions at zero field, with $K_2=K_3$. There $V$
denotes a bond variable. The two exponents add to $p(S)$. For
equal couplings $Q=V=y$. Subtracting the ground-state contribution
$3K$ from the zero-field pressure gives the formal low-temperature
identity
\[
 f(1,y)=\mathscr F_{\mathrm{LT}}(y,y).
\]
The degree bound \eqref{eq:magnetic-degree} permits us to set $t=1$
coefficientwise in $y$, as in \eqref{eq:lt-pressure}. Keeping $t$
independent distinguishes droplets of equal boundary size by their
volume.

\subsection{Degree growth and differential transcendence}
\label{app:degree-growth}

The point is that even a nonlinear differential equation would
give a fixed linear operator on each coefficient of sufficiently
high order.
Its action on the leading term is incompatible with the degree
growth in \eqref{eq:magnetic-degree}. We adapt the argument
of~\cite[lemma~3.7]{LiLiQiSun} to differentiation in the fugacity.

\begin{lemma}[Degree growth of polynomial coefficients]\label{lem:degreegap}
Let $g=\sum_{s\ge0}C_s(t)y^s$ with $C_s\in\C[t]$ and
$\deg_t C_s\le\phi(s)$ for a nondecreasing convex function
$\phi:[0,\infty)\to[0,\infty)$ with $\phi(0)=0$. If equality
holds on an unbounded subsequence along
which $\phi(s)-\phi(s-1)\to\infty$, then $g$ is differentially
transcendental in $t$ over $\C((y))(t)$.
\end{lemma}
\begin{proof}
Suppose that $g$ satisfies an algebraic differential equation in $t$.
Clear denominators and negative powers of $y$. Choose a nonzero
relation $P(Jg)=0$ of minimal total degree in
$Jg=(g,\partial_tg,\ldots,\partial_t^rg)$, with
$P\in\C[[y]][t,Y_0,\ldots,Y_r]$.
The identity now lies in $\C[t][[y]]$, so we may compare powers
of $y$. Here $r$ is the order of the equation, $Y_j$ stands for the $j$th
derivative of $g$ and $P_{Y_j}$ denotes $\partial P/\partial Y_j$.
Put $S_j=P_{Y_j}(Jg)$. At least one $P_{Y_j}$ is nonzero since
the characteristic is zero and $P$ involves at least one $Y_j$.
Its degree in the $Y_i$ is smaller than that of $P$, so the
corresponding $S_j$ is nonzero by minimality.
We denote by $\ord_y$ the least exponent of $y$ with nonzero
coefficient. Set
\[
 h_0=\min_{S_j\ne0}\ord_y S_j,\qquad
 A_j(t)=[y^{h_0}]S_j,\qquad
 \mathcal L=\sum_{j=0}^r A_j(t)\partial_t^j\ne0.
\]
Write $g_{<s}=\sum_{i<s}C_i(t)y^i$ and $R_s=g-g_{<s}$.
All $t$-derivatives of $R_s$ vanish to order at least $s$ in $y$.
Expanding $P(Jg-JR_s)$ about $Jg$ and using $P(Jg)=0$ gives
\[
 P(Jg_{<s})=-\sum_j S_j\partial_t^jR_s+O(y^{2s}).
\]
For $s>h_0$ only the term $C_s(t)y^s$ of $R_s$ can contribute to
the coefficient of $y^{s+h_0}$, so
\begin{equation}\label{eq:truncate}
 \mathcal LC_s=-[y^{s+h_0}]P(Jg_{<s}).
\end{equation}
Put $e=\max_{A_j\ne0}(\deg A_j-j)$.
For a polynomial $C$ of degree $d\ge r$, differentiation $j$ times
lowers the degree by $j$ for $0\le j\le r$. In the sum over $j$ the
largest possible degree is $d+e$. Its coefficient in $\mathcal LC$ is
\begin{equation}
 \operatorname{lc}(C)
 \sum_{\deg A_j-j=e}\operatorname{lc}(A_j)(d)_j,\qquad
 (d)_j=d(d-1)\cdots(d-j+1).
\end{equation}
Here $\operatorname{lc}$ denotes the leading coefficient in $t$
and $(d)_0=1$.
The falling factorials are monic of distinct degrees, so the sum
is a nonzero polynomial in $d$. It has at most finitely many integer
roots. Along the subsequence where equality holds, $\phi(s)\to\infty$.
For all sufficiently large $s$ on that subsequence we therefore have
\begin{equation}\label{eq:degreeL}
 \deg_t(\mathcal LC_s)=\deg_t C_s+e=\phi(s)+e .
\end{equation}

The coefficients of $P$ in $Y_0,\ldots,Y_r$ have a common finite
$t$-degree bound $D$ because they lie in $\C[[y]][t]$. Each product
on the right of \eqref{eq:truncate} involves coefficients $C_{s_i}$
and their derivatives with
$0\le s_i\le s-1$ and $\sum_i s_i\le s+h_0$. Differentiation cannot
increase $\deg_t C_{s_i}$. Thus the product has degree
at most $D+\sum_i\phi(s_i)$. By convexity, transferring one unit
from a positive index to another at least as large, up to the cap
$s-1$, cannot decrease this sum. For $s\ge h_0+2$ we have
$\sum_i s_i\le s+h_0\le2(s-1)$. Filling one index first leaves
at most $h_0+1$ units for a second. Monotonicity and $\phi(0)=0$
then give
\begin{equation}
 \deg_t [y^{s+h_0}]P(Jg_{<s})\le D+\phi(s-1)+\phi(h_0+1).
\end{equation}
Comparing with \eqref{eq:degreeL} forces
$\phi(s)-\phi(s-1)\le D+\phi(h_0+1)-e$ along the given subsequence,
contradicting the gap hypothesis.
\end{proof}

\begin{lemma}[Extension of constants and specialization]
\label{lem:magnetic-specialization}
Let $G\in\Q[y][[x]]$ be differentially transcendental in $x$
over $\C(y)(x)$. The same holds over $E'(x)$ for every
extension $E'\supseteq\C(y)$ of constants for $\partial_x$.
For every $y_0\in\C$ transcendental over $\Q$, the specialized series
$G(x,y_0)$ is differentially transcendental over $\C(x)$.
\end{lemma}
\begin{proof}
We keep $x$ as the variable of differentiation and specialize $y$.
After clearing denominators, any proposed equation would give a
linear dependence among finitely many distinct monomials
\begin{equation}\label{eq:monomials}
 x^j\prod_{i=0}^r(\partial_x^iG)^{\beta_i},
 \qquad j,\beta_i\in\Z_{\ge0}.
\end{equation}
For a list of $N$ such monomials, take their coefficients in
successive powers of $x$ as the rows of a matrix. Its entries
belong to $\Q[y]$. The columns are independent over $\C(y)$ by
hypothesis, so the rows span $\C(y)^N$. Choosing $N$ independent
rows gives a nonzero determinant $\Delta(y)\in\Q[y]$,
as in~\cite[eqs.~(S17) and~(S18)]{LuoTian1}
and~\cite[appendix~B.2]{LiLiQiSun}. It remains nonzero in $E'$. Each entry involves only finitely many
coefficients of $G$, so evaluation commutes with its formation.
Since $\Delta(y_0)\ne0$, the specialized columns are independent
even over $\C$.
\end{proof}

In the proof of theorem~\ref{thm:magnetic-transcendence} we apply
the lemma to $f$ with $x=t$. We specialize its polynomial
coefficients, which requires no evaluation of an arbitrary Laurent
series in $y$. The formal result for $\calF$ and $\calB$ over
$\C((y))(\xi)$ gives the hypothesis of the lemma for these two
functions as well, since $\C(y)\subset\C((y))$ and
$\Pal_n(y)\in\Z[y]$ by \eqref{eq:degree}. Thus both remain
differentially transcendental at every complex $y_0$
transcendental over $\Q$. By \eqref{eq:height},
\[
 |\Pal_n(y_0)|\le(2n+1)227^n\max(1,2|y_0|/3)^{2n},
\]
so both series define holomorphic germs at $\xi=0$.

The formal specialization $y=0$ corresponds to the limit
$K\to+\infty$. At $y=0$ the degree bound and
$f(0,y)=0$ give $f(t,0)=0$. Solving $\xi=t/(1+t)^2$ on the branch
$t=0$ at $\xi=0$ gives $1+t=2/(1+\sqrt{1-4\xi})$. Thus
\eqref{eq:ftransform} and the Euler derivative $\xi\partial_\xi$ give
\begin{equation}
 \calF(\xi,0)=\log\frac{2}{1+\sqrt{1-4\xi}},\qquad
 \calB(\xi,0)=\frac{1}{2\sqrt{1-4\xi}}-\frac12 .
\end{equation}
These two germs are differentially algebraic.
At the other endpoint, $y=1$, the map
$\xi=(1-y)t/(1+t)^2$ is identically zero for $t\ne-1$ and has
no local inverse at $t=0$.

\subsection{The logarithm at finite volume}
\label{app:finite-logarithm}

The differential transcendence of $\calF$ emerges in the
thermodynamic limit. To see what changes in taking this limit,
fix a periodic cube and put $E=\Q(y)$, with $\partial_\xi y=0$.
By \eqref{eq:fold-log},
\[
 \calF_V(\xi,y)=-\frac1V\log\frac{Q_V(t,y)}{(1+t)^V},
 \qquad \xi=\frac{(1-y)t}{(1+t)^2}.
\]
The derivative $\partial_\xi\calF_V=\calB_V/\xi$ is rational
by \eqref{eq:Bresolvent}. Thus $\calF_V$ occurs in a fundamental
matrix for a system of two linear equations,
\begin{equation}\label{eq:logarithm-pv}
 Y=\begin{pmatrix}1&\calF_V\\0&1\end{pmatrix},\qquad
 \partial_\xi Y=
 \begin{pmatrix}0&\calB_V/\xi\\0&0\end{pmatrix}Y,\qquad Y(0)=I .
\end{equation}
Here $I$ is the $2\times2$ identity matrix. The polynomial
$\Nm(1-\xi\Omega)$ is nonconstant, since by
\eqref{eq:one-spin-normalization} and \eqref{eq:fold} its expansion
in $t$ has linear coefficient $2V(y^3-1)$. At a zero of
multiplicity $e$ in $\overline E$, its logarithmic derivative
has residue $e$. By \eqref{eq:Fnorm} the residue of $\calB_V/\xi$
there is $-e/(2V)$. The derivative of a rational function has
zero residue at every finite pole. Hence $\calB_V/\xi$ has no
rational primitive.

If $\calF_V$ were algebraic, averaging its conjugates over $E(\xi)$
would give such a primitive. Indeed, in characteristic zero the
derivation extends uniquely to algebraic
extensions~\cite[section~1.1]{vanDerPutSinger2003} and commutes
with each embedding over $E(\xi)$. Every conjugate would therefore
have derivative $\calB_V/\xi$. This proves transcendence.

The entries of \eqref{eq:logarithm-pv} generate the field
$E(\xi)(\calF_V)$. It lies in the field of formal Laurent series
$E((\xi))$, whose constants are $E$, and hence is a
Picard--Vessiot extension of $E(\xi)$. A differential automorphism
fixing $E(\xi)$ must preserve $\partial_\xi\calF_V$, so it acts by
\[
 \calF_V\longmapsto\calF_V+c,\qquad c\in E .
\]
Conversely, transcendence ensures that every such translation
defines an automorphism. The residue argument remains valid after
extending the constants. The differential Galois group is therefore
the additive group $\mathbb G_a$~\cite[example~1.18]{vanDerPutSinger2003}.
The condition $\calF_V(0,y)=0$ fixes the integration constant
in the series \eqref{eq:trace-log}.

Thus at each finite volume $\partial_\xi\calF_V=\calB_V/\xi$
is rational in $\xi$. In the coefficientwise limit the same
identity gives $\partial_\xi\calF=\calB/\xi$, whose right-hand
side is differentially transcendental by theorem~\ref{thm:magnetic-transcendence}.

\subsection{Restrictions on integral representations}
\label{app:periods}

At the temperatures covered by theorem~\ref{thm:magnetic-onsager}
we exclude logarithmic integrals of the stated form for any
finite number of angles. We prove this by eliminating the angular
variables from the differential equations for the integrand.
The argument applies to jointly D-finite integrands, in
particular to algebraic ones.\footnote{For related restrictions
for the isotropic model at fixed reduced field and for the
anisotropic model at zero field
see~\cite[supplement, section~S3]{LuoTian1}
and~\cite[corollary~6.4]{Tu2026}, respectively.}

Let $E'$ be a field of constants for $\partial_\xi$. For
indeterminate $y$ take $E'\supseteq\C(y)$, and for a fixed
transcendental value of $y$ take $E'=\C$. Write
$\operatorname{DA}_\xi(E'(\xi))$ for the functions differentially
algebraic over $E'(\xi)$. For any positive integer $m$ put
\begin{equation}
 \langle\Phi\rangle_m=\int_{\mathbb T^m}\Phi(\xi,y,\mathbf z)
 \prod_{j=1}^m\frac{dz_j}{2\pi i z_j},\qquad
 \mathbf z=(z_1,\ldots,z_m),\quad z_j=e^{i\theta_j}.
\end{equation}
For analytic germs $\mathbb T^m$ is a fixed product of positively
oriented unit circles.
We require the integrands, including the logarithms, to have
single-valued branches holomorphic jointly in $\xi$ and $\mathbf z$
near the torus. In the formal case we require the integrands,
again including the logarithms, to belong to
$E'((z_1))\cdots((z_m))((\xi))$. The angular average then means
the constant term in the $z_j$, taken coefficientwise in $\xi$.
Both prescriptions allow differentiation in $\xi$ and integration
by parts in each $z_j$.

Motivated by Onsager's formula~\cite{Onsager}, we consider the
class of logarithmic integrals
\begin{equation}
 \mathscr O=\left\{A(\xi,y)+\sum_{\ell=1}^N c_\ell
                    \langle\log P_\ell\rangle_{m_\ell}\right\},
\end{equation}
where $A$ is D-finite in $\xi$, $c_\ell\in E'$ and $P_\ell$ is
algebraic over $E'(\xi,\mathbf z)$. The positive integers $N$
and $m_\ell$ are arbitrary. Theorem~\ref{thm:magnetic-onsager}
also allows a differentially algebraic $A$.

For the two more general classes consider the periods
\begin{equation}\label{eq:periods}
 I_\ell=\langle\Phi_\ell\rangle_{m_\ell},\qquad
 \dim_{E'(\xi,\mathbf z)}\operatorname{span}
 \{\partial_\xi^i\partial_{\mathbf z}^{\gamma}\Phi_\ell\}<\infty .
\end{equation}
This finite-dimensionality is what we mean by joint D-finiteness.
For $m=m_\ell$ the index $i$ and the components of
$\gamma=(\gamma_1,\ldots,\gamma_m)$ are nonnegative integers.
We use $\partial_{\mathbf z}^{\gamma}=\prod_j\partial_{z_j}^{\gamma_j}$,
$|\gamma|=\sum_j\gamma_j$ and $\gamma!=\prod_j\gamma_j!$.

The class $\mathscr G_H$ consists of finite sums and products of
these periods with coefficients in $E'(\xi)$. To form
$\mathscr G_{\rm DA}$ we start with the periods and $E'(\xi)$
and allow finitely many field operations, adjunctions of algebraic
elements, differentiations, antidifferentiations and compositions
wherever defined. We apply these operations after integration over
the angles. Constants of integration may depend on $y$.

\begin{lemma}[D-finiteness of the torus integrals]\label{lem:period}
Each period in \eqref{eq:periods} is D-finite over $E'(\xi)$.
\end{lemma}
\begin{proof}
We adapt the elimination argument of refs.~\cite{Lipshitz,Zeilberger}
to integration over a fixed torus. Absorb the angular measure into
$g=\Phi/(z_1\cdots z_m)$ and put $I=\Res_{\mathbf z}g$.
Here $\Res_{\mathbf z}$ extracts the coefficient of
$z_1^{-1}\cdots z_m^{-1}$ in the Laurent expansion, taken on a
product of annuli about the unit circles in the analytic case.
The rational factor leaves the mixed derivative span
finite-dimensional. Choose a basis $\mathbf g$ of this span. For each
$v\in\{\xi,z_1,\ldots,z_m\}$ differentiation acts on the basis by a
matrix $M_v$ with entries in $E'(\xi,\mathbf z)$,
$\partial_v\mathbf g=M_v\mathbf g$.

Fix $m$ and choose a common polynomial denominator $D$ for all
the $M_v$ and the coordinates of $g$. After $k$ differentiations
we can use denominator $D^{k+1}$ and numerators of degree $O(k+1)$.
Indeed, differentiating $p/D^{k+1}$ replaces its numerator by
$D\partial_v p-(k+1)p\partial_v D$, and differentiating the basis
introduces the polynomial matrix $DM_v$. In either case the
numerator degree increases by at most a fixed amount.

For a positive integer $q$, consider the family
\[
 \xi^a\partial_\xi^b\partial_{\mathbf z}^{\gamma}g,\qquad
 0\le a,b,\gamma_1,\ldots,\gamma_m\le q.
\]
Multiplying by $D^{1+(m+1)q}$ gives polynomial coordinates of
degree $O(q)$ in $m+1$ variables. Their span over $E'$ thus has
dimension $O(q^{m+1})$. There are $(q+1)^{m+2}$ indices, so for
large $q$ there is a nontrivial dependence. Cancelling the common
denominator and grouping by $\gamma$ gives
\begin{equation}
 \sum_\gamma L_\gamma(\xi,\partial_\xi)
       \partial_{\mathbf z}^\gamma g=0,\qquad
 L_\gamma\in E'[\xi]\langle\partial_\xi\rangle ,
\end{equation}
with at least one nonzero operator, since the monomials
$\xi^a\partial_\xi^b$ are linearly independent as operators.
In the analytic case the identity extends across the zeros of $D$
near the torus by holomorphy.

Choose a componentwise minimal $\beta$ among the indices with
$L_\beta\ne0$.
Here $\beta\in\Z_{\ge0}^m$ is an angular multi-index and
$\mathbf z^\beta=\prod_{j=1}^m z_j^{\beta_j}$.
Multiply by
$\mathbf z^\beta$ and take residues. Integration by parts gives
\begin{align}
 \Res_{\mathbf z}\big(\mathbf z^\beta\partial_{\mathbf z}^\gamma g\big)
 &=(-1)^{|\gamma|}\Res_{\mathbf z}
   \big((\partial_{\mathbf z}^\gamma\mathbf z^\beta)g\big).
\end{align}
For each other retained $\gamma$ some $\gamma_i>\beta_i$, so the
derivative of $\mathbf z^\beta$ vanishes. For $\gamma=\beta$ the
result is $(-1)^{|\beta|}\beta! I$. Since the angular residues commute
with the $L_\gamma$, we obtain $L_\beta I=0$.
\end{proof}

\begin{lemma}[Closure under differential and algebraic operations]\label{lem:closure}
The operations defining $\mathscr G_{\rm DA}$ preserve differential
algebraicity.
\end{lemma}
\begin{proof}
Put $L_{-1}=E'(\xi)$ and $L_j=L_{j-1}(f^{(j)})$ for $j\ge0$.
If $f$ is differentially algebraic, let $r$ be the least index
for which $f^{(r)}$ is algebraic over $L_{r-1}$. Differentiate
its minimal polynomial over $L_{r-1}$. The derivatives of the
coefficients belong to $L_r$, and the coefficient of $f^{(r+1)}$
is nonzero by separability. Hence $f^{(r+1)}\in L_r$, and $L_r$
is closed under differentiation. Thus the field generated by
$f$ and all its derivatives has finite transcendence degree over
$E'(\xi)$. The converse follows from algebraic dependence~\cite[lemma~3.4]{AitElManssour}.

Finitely many such functions and their derivatives still generate
a differential field $L$ of finite transcendence degree. If $w$ is
algebraic over $L$, the same separability argument gives
$\partial_\xi w\in L(w)$. If $\partial_\xi w\in L$, adjoining
$w$ increases the transcendence degree by at most one. This takes
care of all the operations except composition.

For differentially algebraic $f$ and $g$, the chain rule expresses
all derivatives of $f(g)$ in terms of the derivatives of $g$ and
the functions $f^{(j)}(g)$. For nonconstant $g$ the substitution
$x\mapsto g$ embeds $E'(x)$ into the field generated by $g$ and
its derivatives. The algebraic relations for the derivatives of
$f$ over $E'(x)$ therefore give the same finite bound on the
transcendence degree of the $f^{(j)}(g)$ over this field.
For constant $g$ the composite is constant. This proves the
claim~\cite[propositions~3.6 and~3.7, lemma~3.11]{AitElManssour}.
\end{proof}

In the next two theorems we differentiate in $\xi$ at fixed $y$
and consider formal series or germs at $\xi=0$. The passage to
intervals away from the origin is made in
theorem~\ref{thm:magnetic-onsager}.

\begin{onsagertheorem}[Onsager-type logarithmic integrals at fixed $y$]\label{thm:A}
Let $y$ be indeterminate or fixed and transcendental over $\Q$.
For $G=\calF$ or $\calB$ we have $G\notin\mathscr O$.
\end{onsagertheorem}
\begin{proof}
Differentiation gives
\[
 \partial_\xi\langle\log P_\ell\rangle_{m_\ell}
 =\left\langle\frac{\partial_\xi P_\ell}{P_\ell}\right\rangle_{m_\ell}.
\]
The integrand on the right is algebraic. All its mixed derivatives
lie in a finite algebraic extension of the rational function field,
by implicit differentiation in characteristic zero. Hence
lemma~\ref{lem:period} gives a nonzero linear differential operator $L_\ell$ with polynomial coefficients annihilating this
average. The operator $L_\ell\partial_\xi$ then annihilates the
logarithmic integral. Finite sums of D-finite functions are D-finite,
since their derivatives lie in the sum of the corresponding
finite-dimensional spaces.
The conclusion follows from
theorem~\ref{thm:magnetic-transcendence} and
lemma~\ref{lem:magnetic-specialization}.
\end{proof}

\begin{onsagertheorem}[Operations on angular integrals at fixed $y$]\label{thm:B}
Let $y$ be indeterminate or fixed and transcendental over $\Q$.
For $G=\calF$ or $\calB$ we have
$G\notin\mathscr G_H$ and $G\notin\mathscr G_{\rm DA}$.
\end{onsagertheorem}
\begin{proof}
The derivatives of each period span a finite-dimensional vector
space over $E'(\xi)$. For a product of periods the Leibniz rule puts
every derivative in the span of the products of basis elements of
the individual spaces. Hence every element of $\mathscr G_H$ is
D-finite. Lemma~\ref{lem:closure} gives differential algebraicity
for the larger collection of operations. Thus
\[
 \mathscr G_H\subseteq\operatorname{DA}_\xi(E'(\xi)),\qquad
 \mathscr G_{\rm DA}\subseteq\operatorname{DA}_\xi(E'(\xi)).
\]
Theorem~\ref{thm:magnetic-transcendence} and
lemma~\ref{lem:magnetic-specialization} therefore exclude both
generating functions from each class.
\end{proof}

\paragraph*{The isotropic zero-field restriction.}
At zero field \eqref{eq:zero-free-energy} gives the convergent
series $S(y)=\calF(\xi_0(y),y)$ with $\xi_0(y)=(1-y)/4$. Differential
transcendence in $\xi$ at fixed $y$ does not determine the
differential properties of this restriction. For example,
$(\xi-\xi_0(y))\calF(\xi,y)$ is still differentially transcendental
in $\xi$ at every transcendental $y$ in $(0,1)$, yet its restriction
vanishes identically.

For the isotropic high-temperature expansion of
ref.~\cite[eq.~(4.1)]{LiLiQiSun} put $z=\tanh K$ (the $v$ of
section~\ref{sec:critical-series}), so $y=((1-z)/(1+z))^2$.
The full pressure $P(z)$
and the reduced pressure $F(z)=P(z)-\log2-3\log\cosh K$
of that reference satisfy
\begin{equation}\label{eq:pressure-comparison}
 P(z)=\psi_{3\mathrm D}(y,0),\qquad
 F(z)=3\log(1+z)-S(y).
\end{equation}
Indeed, \eqref{eq:zero-free-energy} gives $P(z)=\log2+3K-S(y)$
and $3K+\tfrac32\log(1-z^2)=3\log(1+z)$. In
ref.~\cite[theorems~4.1 and~4.4]{LiLiQiSun} we proved that the
partition function per site $e^{P(z)}$ is not D-finite and that
$P,P',P''$ are algebraically independent over $\C(z)$. These
results leave open the possibility that $P(z)$ satisfies a linear
differential equation of higher order with polynomial coefficients.

\phantomsection
\addcontentsline{toc}{section}{References}
\bibliographystyle{JHEP}
% Keep the final reference with the rest of the bibliography.
{\linespread{1.08}\selectfont
\bibliography{references}}

@article{LiLiQiSun,
 author = {Li, Jinzheng and Li, Yuqi and Qi, Yidi and Sun, Hao-Yu},
 title = {Differential Transcendence and Non-Holonomicity of the Three-Dimensional {Ising} Model},
 eprint = {2612.02396v1}, archiveprefix = {arXiv}, primaryclass = {hep-th}, year = {2026}
}

@article{Onsager,
 author = {Onsager, Lars},
 title = {Crystal statistics. {I. A} two-dimensional model with an order-disorder transition},
 journal = {Phys. Rev.}, volume = {65}, pages = {117--149}, year = {1944},
 doi = {10.1103/PhysRev.65.117}
}

@article{Bessis,
 author = {Bessis, J. D. and Drouffe, J. M. and Moussa, P.},
 title = {Positivity constraints for the {Ising} ferromagnetic model},
 journal = {J. Phys. A}, volume = {9}, pages = {2105--2124}, year = {1976},
 doi = {10.1088/0305-4470/9/12/015}
}

@article{Moussa,
 author = {Moussa, P.},
 title = {Probl\`eme diophantien des moments et mod\`ele d'{Ising}},
 journal = {\href{https://www.numdam.org/item/AIHPA_1983__38_4_309_0.pdf}{Ann. Inst. H. Poincar\'e Phys. Th\'eor.}},
 volume = {38}, number = {4}, pages = {309--348}, year = {1983},
 url = {https://www.numdam.org/item/AIHPA_1983__38_4_309_0/}
}

@article{Enting,
 author = {Enting, I. G.},
 title = {Some algebraic techniques for obtaining low-temperature series expansions},
 journal = {Aust. J. Phys.}, volume = {31}, pages = {515--522}, year = {1978},
 doi = {10.1071/PH780515}
}

@article{LeeYang,
 author = {Lee, T. D. and Yang, C. N.},
 title = {Statistical theory of equations of state and phase transitions. {II. Lattice} gas and {Ising} model},
 journal = {Phys. Rev.}, volume = {87}, pages = {410--419}, year = {1952},
 doi = {10.1103/PhysRev.87.410}
}

@article{YangLee,
 author = {Yang, C. N. and Lee, T. D.},
 title = {Statistical theory of equations of state and phase transitions. {I. Theory} of condensation},
 journal = {Phys. Rev.}, volume = {87}, pages = {404--409}, year = {1952},
 doi = {10.1103/PhysRev.87.404}
}

@article{ButeraPernici,
 author = {Butera, P. and Pernici, M.},
 title = {Free energy in a magnetic field and the universal scaling equation of state for the three-dimensional {Ising} model},
 journal = {Phys. Rev. B}, volume = {83}, pages = {054433}, year = {2011},
 doi = {10.1103/PhysRevB.83.054433}, eprint = {1012.5004}, archiveprefix = {arXiv}
}

@article{PelissettoVicari,
 author = {Pelissetto, A. and Vicari, E.},
 title = {Critical phenomena and renormalization-group theory},
 journal = {Phys. Rep.}, volume = {368}, pages = {549--727}, year = {2002},
 doi = {10.1016/S0370-1573(02)00219-3}, eprint = {cond-mat/0012164}, archiveprefix = {arXiv}
}

@book{BinghamGoldieTeugels,
 author = {Bingham, N. H. and Goldie, C. M. and Teugels, J. L.},
 title = {Regular Variation}, publisher = {Cambridge University Press},
 address = {Cambridge}, year = {1987}, doi = {10.1017/CBO9780511721434}
}

@book{FriedliVelenik,
 author = {Friedli, S. and Velenik, Y.},
 title = {Statistical Mechanics of Lattice Systems: A Concrete Mathematical Introduction},
 publisher = {Cambridge University Press}, address = {Cambridge}, year = {2017},
 doi = {10.1017/9781316882603}
}

@article{Lipshitz,
 author = {Lipshitz, L.},
 title = {The diagonal of a {D}-finite power series is {D}-finite},
 journal = {J. Algebra}, volume = {113}, pages = {373--378}, year = {1988},
 doi = {10.1016/0021-8693(88)90166-4}
}

@article{Zeilberger,
 author = {Zeilberger, D.},
 title = {A holonomic systems approach to special functions identities},
 journal = {J. Comput. Appl. Math.}, volume = {32}, pages = {321--368}, year = {1990},
 doi = {10.1016/0377-0427(90)90042-X}
}

@article{AitElManssour,
 author = {{Ait El Manssour}, R. and Sattelberger, A.-L. and {Teguia Tabuguia}, B.},
 title = {{D}-algebraic functions},
 journal = {J. Symbolic Comput.}, volume = {128}, pages = {102377}, year = {2025},
 doi = {10.1016/j.jsc.2024.102377}, eprint = {2301.02512}, archiveprefix = {arXiv}
}

@article{ArisueFujiwara,
  author = {Arisue, H. and Fujiwara, T.},
  title = {Algorithm of the finite-lattice method for high-temperature expansion of the {Ising} model in three dimensions},
  journal = {Phys. Rev. E}, volume = {67}, pages = {066109}, year = {2003},
  doi = {10.1103/PhysRevE.67.066109}, eprint = {hep-lat/0209002}
}

@article{ArisueScaling,
 author={Arisue, Hiroaki and Fujiwara, Toshiaki and Tabata, K.},
 title={Higher orders of the high-temperature expansion for the {Ising} model in three dimensions},
 journal={Nucl. Phys. B Proc. Suppl.}, volume={129--130}, pages={774--776}, year={2004},
 eprint={hep-lat/0309158}, doi={10.1016/S0920-5632(03)02709-9}, archiveprefix={arXiv}
}

@article{Roskies,
  author = {Roskies, R. Z.},
  title = {Reconciliation of high-temperature series and renormalization-group results by suppressing confluent singularities},
  journal = {Phys. Rev. B}, volume = {24}, pages = {5305--5317}, year = {1981},
  doi = {10.1103/PhysRevB.24.5305}
}

@article{Ferrenberg,
  author = {Ferrenberg, A. M. and Xu, J. and Landau, D. P.},
  title = {Pushing the limits of {Monte Carlo} simulations for the three-dimensional {Ising} model},
  journal = {Phys. Rev. E}, volume = {97}, pages = {043301}, year = {2018},
  doi = {10.1103/PhysRevE.97.043301}, eprint = {1806.03558}, archiveprefix = {arXiv}
}

@article{Chang,
  author = {Chang, C.-H. and Dommes, V. and Erramilli, R. S. and Homrich, A. and Kravchuk, P. and Liu, A. and Mitchell, M. S. and Poland, D. and Simmons-Duffin, D.},
  title = {Bootstrapping the 3d {Ising} stress tensor},
  journal = {JHEP}, volume = {03}, pages = {136}, year = {2025},
  doi = {10.1007/JHEP03(2025)136}, eprint = {2411.15300}, archiveprefix = {arXiv}
}

@article{Campostrini,
  author = {Campostrini, M. and Pelissetto, A. and Rossi, P. and Vicari, E.},
  title = {25th-order high-temperature expansion results for three-dimensional {Ising}-like systems on the simple-cubic lattice},
  journal = {Phys. Rev. E}, volume = {65}, pages = {066127}, year = {2002},
  doi = {10.1103/PhysRevE.65.066127}, eprint = {cond-mat/0201180}
}

@article{LuoTian1,
 author = {Luo, Ran and Tian, Jiahua},
 title = {Droplets obstruct {Onsager}-type solutions of the {Ising} model in a magnetic field},
 eprint = {2610.20569}, archiveprefix = {arXiv}, year = {2026}
}

@article{LuoTian2,
 author = {Luo, Ran and Tian, Jiahua},
 title = {{Galois} conjugation, droplet growth, and the differential transcendence of the {Ising} model in nonzero field},
 eprint = {2611.08033}, archiveprefix = {arXiv}, year = {2026}
}

@article{ButeraComi,
  author = {Butera, P. and Comi, M.},
  title = {Critical universality and hyperscaling revisited for {Ising} models of general spin using extended high-temperature series},
  journal = {Phys. Rev. B}, volume = {65}, pages = {144431}, year = {2002},
  doi = {10.1103/PhysRevB.65.144431}, eprint = {hep-lat/0112049}, archiveprefix = {arXiv}
}

@article{Hasenbusch2021,
  author = {Hasenbusch, M.},
  title = {Restoring isotropy in a three-dimensional lattice model: The {Ising} universality class},
  journal = {Phys. Rev. B}, volume = {104}, pages = {014426}, year = {2021},
  doi = {10.1103/PhysRevB.104.014426}, eprint = {2105.09781}, archiveprefix = {arXiv}
}

@article{FengBlote,
  author = {Feng, X. and Bl{\"o}te, H. W. J.},
  title = {Specific heat of the simple-cubic {Ising} model},
  journal = {Phys. Rev. E}, volume = {81}, pages = {031103}, year = {2010},
  doi = {10.1103/PhysRevE.81.031103}, eprint = {0912.1467}, archiveprefix = {arXiv}
}

@misc{DataSet34,
  key = {Order-34 Ising data},
  title = {Simple-cubic {Ising} pressure coefficients through order 34 and analysis of the higher susceptibilities},
  howpublished = {Computational archive, revision \texttt{652fb329}}, year = {2026}
}

@article{Ruelle,
  author = {Ruelle, David},
  title = {Characterization of {Lee--Yang} polynomials},
  journal = {Ann. Math.}, volume = {171}, pages = {589--603}, year = {2010},
  doi = {10.4007/annals.2010.171.589}
}

@misc{report,
 key = {Ising computational report},
 title = {Determination of the critical exponent {$\alpha$} from the all-temperature {Ising} pressure},
 howpublished = {Computational report, pp.~1--4, eqs.~(1)--(8)},
 month = dec, year = {2026}
}

@misc{code,
 key = {Ising coefficient generator},
 title = {Exact coefficient generator \texttt{ising\_bnk\_fast.py}},
 howpublished = {Source code distributed with the computational report},
 month = dec, year = {2026}
}

@book{vanDerPutSinger2003,
  author = {van der Put, Marius and Singer, Michael F.},
  title = {{Galois} Theory of Linear Differential Equations},
  series = {Grundlehren der mathematischen Wissenschaften},
  volume = {328}, year = {2003},
  publisher = {Springer}, address = {Berlin, Heidelberg},
  doi = {10.1007/978-3-642-55750-7}
}

@article{CrespoHajtoMohseni2021,
 author = {Crespo, Teresa and Hajto, Zbigniew and Mohseni, Rouzbeh},
 title = {Real {Liouvillian} extensions of partial differential fields},
 journal = {SIGMA}, volume = {17}, pages = {095}, year = {2021},
 doi = {10.3842/SIGMA.2021.095}, eprint = {2104.09548}, archiveprefix = {arXiv}
}

@article{BorceaBrandenII,
 author = {Borcea, Julius and Br{\"a}nd{\'e}n, Petter},
 title = {The {Lee--Yang} and {P{\'o}lya--Schur} programs. {II. Theory} of stable polynomials and applications},
 journal = {Commun. Pure Appl. Math.}, volume = {62}, pages = {1595--1631}, year = {2009},
 doi = {10.1002/cpa.20295}, eprint = {0809.3087}, archiveprefix = {arXiv}
}

@book{MayerMayer,
 author = {Mayer, Joseph E. and Mayer, Maria Goeppert},
 title = {Statistical Mechanics},
 publisher = {John Wiley and Sons}, address = {New York}, year = {1940}
}

@article{PulvirentiTsagkarogiannis,
 author = {Pulvirenti, Elena and Tsagkarogiannis, Dimitrios},
 title = {Cluster expansion in the canonical ensemble},
 journal = {Commun. Math. Phys.}, volume = {316}, pages = {289--306}, year = {2012},
 doi = {10.1007/s00220-012-1576-y}, eprint = {1105.1022}, archiveprefix = {arXiv}
}

@article{JansenKunaTsagkarogiannis,
 author = {Jansen, Sabine and Kuna, Tobias and Tsagkarogiannis, Dimitrios},
 title = {Virial inversion and density functionals},
 journal = {J. Funct. Anal.}, volume = {284}, pages = {109731}, year = {2023},
 doi = {10.1016/j.jfa.2022.109731}, eprint = {1906.02322}, archiveprefix = {arXiv}
}

@article{Bethe1935,
 author = {Bethe, H. A.},
 title = {Statistical theory of superlattices},
 journal = {Proc. Roy. Soc. Lond. A}, volume = {150}, pages = {552--575}, year = {1935},
 doi = {10.1098/rspa.1935.0122}
}

@article{RushbrookeScoins1955,
 author = {Rushbrooke, G. S. and Scoins, H. I.},
 title = {On the {Ising} problem and {Mayer}'s cluster sums},
 journal = {Proc. Roy. Soc. Lond. A}, volume = {230}, pages = {74--90}, year = {1955},
 doi = {10.1098/rspa.1955.0113}
}

@article{RushbrookeScoins1962,
 author = {Rushbrooke, G. S. and Scoins, H. I.},
 title = {Cluster sums for the {Ising} model},
 journal = {J. Math. Phys.}, volume = {3}, pages = {176--184}, year = {1962},
 doi = {10.1063/1.1703776}
}

@article{RushbrookeScoinsErratum,
 author = {Rushbrooke, G. S. and Scoins, H. I.},
 title = {Errata: {Cluster} sums for the {Ising} model},
 journal = {J. Math. Phys.}, volume = {4}, pages = {998}, year = {1963},
 doi = {10.1063/1.1704026}
}

@article{IkedaNisizima,
 author = {Ikeda, K. and Nisizima, K.},
 title = {Volume-dependent cluster sums for lattice gases. {I}: {Calculation} of the {Temperley} coefficients},
 journal = {Prog. Theor. Phys.}, volume = {53}, pages = {326--348}, year = {1975},
 doi = {10.1143/PTP.53.326}
}

@article{Harvey,
 author = {Harvey, David},
 title = {Faster polynomial multiplication via multipoint {Kronecker} substitution},
 journal = {J. Symbolic Comput.}, volume = {44}, pages = {1502--1510}, year = {2009},
 doi = {10.1016/j.jsc.2009.05.004}, eprint = {0712.4046}, archiveprefix = {arXiv}
}

@article{ScottSokal,
  author = {Scott, Alexander D. and Sokal, Alan D.},
  title = {The repulsive lattice gas, the independent-set polynomial, and the {Lov{\'a}sz} local lemma},
  journal = {J. Stat. Phys.}, volume = {118}, pages = {1151--1261}, year = {2005},
  doi = {10.1007/s10955-004-2055-4}, eprint = {cond-mat/0309352}, archiveprefix = {arXiv}
}

@article{ButeraPerniciLT,
 author = {Butera, P. and Pernici, M.},
 title = {{Ising} low-temperature polynomials and hard-sphere gases on cubic lattices of general dimension},
 journal = {Physica A}, volume = {444}, pages = {220--234}, year = {2016},
 doi = {10.1016/j.physa.2015.09.103}, eprint = {1510.06172}, archiveprefix = {arXiv}
}

@article{LiuSinclairSrivastava,
 author = {Liu, J. and Sinclair, A. and Srivastava, P.},
 title = {The {Ising} partition function: zeros and deterministic approximation},
 journal = {J. Stat. Phys.}, volume = {174}, pages = {287--315}, year = {2019},
 doi = {10.1007/s10955-018-2199-2}, eprint = {1704.06493}, archiveprefix = {arXiv}
}

@article{SinclairSrivastava,
 author = {Sinclair, A. and Srivastava, P.},
 title = {{Lee--Yang} theorems and the complexity of computing averages},
 journal = {Commun. Math. Phys.}, volume = {329}, pages = {827--858}, year = {2014},
 doi = {10.1007/s00220-014-2036-7}, eprint = {1211.2376}, archiveprefix = {arXiv}
}

@misc{MilneFT,
  author = {Milne, James S.},
  title = {{Fields and Galois Theory}},
  howpublished = {\href{https://www.jmilne.org/math/CourseNotes/FT.pdf}{Lecture notes, version 5.10}},
  year = {2022}
}

@misc{ConradCharacters,
  author = {Conrad, Keith},
  title = {{Characters of Finite Abelian Groups}},
  howpublished = {\href{https://kconrad.math.uconn.edu/blurbs/grouptheory/charthy.pdf}{University of Connecticut, expository notes}}
}

@incollection{Hinkkanen,
 author = {Hinkkanen, A.},
 title = {{Schur} products of certain polynomials},
 booktitle = {Lipa's Legacy}, series = {Contemporary Mathematics}, volume = {211},
 publisher = {American Mathematical Society}, address = {Providence, RI},
 pages = {285--295}, year = {1997}, doi = {10.1090/conm/211/02826}
}

@article{AizenmanBarskyFernandez,
 author = {Aizenman, M. and Barsky, D. J. and Fern{\'a}ndez, R.},
 title = {The phase transition in a general class of {Ising}-type models is sharp},
 journal = {J. Stat. Phys.}, volume = {47}, pages = {343--374}, year = {1987},
 doi = {10.1007/BF01007515}
}

@article{DuminilCopinTassion,
 author = {Duminil-Copin, H. and Tassion, V.},
 title = {A new proof of the sharpness of the phase transition for {Bernoulli} percolation and the {Ising} model},
 journal = {Commun. Math. Phys.}, volume = {343}, pages = {725--745}, year = {2016},
 doi = {10.1007/s00220-015-2480-z}, eprint = {1502.03050}, archiveprefix = {arXiv}
}

@article{AizenmanDuminilCopinSidoravicius,
 author = {Aizenman, M. and Duminil-Copin, H. and Sidoravicius, V.},
 title = {Random currents and continuity of {Ising} model's spontaneous magnetization},
 journal = {Commun. Math. Phys.}, volume = {334}, pages = {719--742}, year = {2015},
 doi = {10.1007/s00220-014-2093-y}, eprint = {1311.1937}, archiveprefix = {arXiv}
}

@book{StanleyEC1,
 author = {Stanley, Richard P.},
 title = {Enumerative Combinatorics, Vol.~1},
 edition = {2nd}, publisher = {Cambridge University Press},
 address = {Cambridge}, year = {2012}, doi = {10.1017/CBO9781139058520}
}

@book{StanleyEC2,
 author = {Stanley, Richard P.},
 title = {Enumerative Combinatorics, Vol.~2},
 publisher = {Cambridge University Press}, address = {Cambridge},
 year = {1999}, doi = {10.1017/CBO9780511609589}
}

@article{ZinnJustin1979,
 author = {Zinn-Justin, J.},
 title = {Analysis of {Ising} model critical exponents from high temperature series expansion},
 journal = {J. Phys. France}, volume = {40}, pages = {969--975}, year = {1979},
 doi = {10.1051/jphys:019790040010096900}
}

@article{ZinnJustin1981,
 author = {Zinn-Justin, J.},
 title = {Analysis of high temperature series of the spin {S} {Ising} model on the body-centred cubic lattice},
 journal = {J. Phys. France}, volume = {42}, pages = {783--792}, year = {1981},
 doi = {10.1051/jphys:01981004206078300}
}

@article{EllisEtAl,
  author = {Ellis, David and Friedgut, Ehud and Kindler, Guy and Yehudayoff, Amir},
  title = {Geometric stability via information theory},
  journal = {Discrete Anal.}, volume = {2016}, pages = {10}, year = {2016},
  doi = {10.19086/da.784}, eprint = {1510.00258}, archiveprefix = {arXiv}
}

@article{LoomisWhitney,
  author = {Loomis, L. H. and Whitney, H.},
  title = {An inequality related to the isoperimetric inequality},
  journal = {Bull. Amer. Math. Soc.}, volume = {55}, pages = {961--962}, year = {1949},
  doi = {10.1090/S0002-9904-1949-09320-5}
}

@article{CimasoniDuminilCopin,
  author = {Cimasoni, David and Duminil-Copin, Hugo},
  title = {The critical temperature for the {Ising} model on planar doubly periodic graphs},
  journal = {Electron. J. Probab.}, volume = {18}, pages = {44}, numpages = {18}, year = {2013},
  doi = {10.1214/EJP.v18-2352}, eprint = {1209.0951}, archiveprefix = {arXiv}
}

@article{ForsgardEtAl,
  author = {Forsg{\aa}rd, Jens and Matusevich, Laura Felicia and Mehlhop, Nathan and de Wolff, Timo},
  title = {Lopsided approximation of amoebas},
  journal = {Math. Comp.}, volume = {88}, number = {315}, pages = {485--500}, year = {2019},
  doi = {10.1090/mcom/3323}, eprint = {1608.08663}, archiveprefix = {arXiv}
}

@article{PatelRegts,
  author = {Patel, Viresh and Regts, Guus},
  title = {Deterministic polynomial-time approximation algorithms for partition functions and graph polynomials},
  journal = {SIAM J. Comput.}, volume = {46}, number = {6}, pages = {1893--1919}, year = {2017},
  doi = {10.1137/16M1101003}, eprint = {1607.01167}, archiveprefix = {arXiv}
}

@incollection{CoxEigenvalue,
  author = {Cox, David A.},
  title = {{Stickelberger} and the {Eigenvalue Theorem}},
  editor = {Peeva, Irena}, booktitle = {Commutative Algebra},
  publisher = {Springer}, address = {Cham}, pages = {283--298}, year = {2021},
  doi = {10.1007/978-3-030-89694-2_8}, eprint = {2007.12573}, archiveprefix = {arXiv}
}

@article{SimonOPUC,
  author = {Simon, Barry},
  title = {{OPUC} on one foot},
  journal = {Bull. Amer. Math. Soc.}, volume = {42}, number = {4}, pages = {431--460}, year = {2005},
  doi = {10.1090/S0273-0979-05-01075-X}, eprint = {math/0502485}, archiveprefix = {arXiv}
}

@article{JoyceMahal1991,
 author = {Joyce, G. S. and Mahal, S. S.},
 title = {Asymptotic behaviour of the {Mayer} cluster sums for the {Ising} model in the {Bethe} approximation},
 journal = {Philos. Trans. Roy. Soc. Lond. A}, volume = {336}, pages = {571--593}, year = {1991},
 doi = {10.1098/rsta.1991.0100}
}

@article{MontanariRizzo2005,
 author = {Montanari, Andrea and Rizzo, Tommaso},
 title = {How to compute loop corrections to the {Bethe} approximation},
 journal = {J. Stat. Mech.}, number = {10}, pages = {P10011}, year = {2005},
 doi = {10.1088/1742-5468/2005/10/P10011}, eprint = {cond-mat/0506769}, archiveprefix = {arXiv}
}

@article{Tu2026,
 author = {Tu, Z. C.},
 title = {Cyclotomic Resonances and Generic Non-{D}-finiteness of the Three-Dimensional {Ising} Model},
 eprint = {2611.37518}, archiveprefix = {arXiv}, primaryclass = {cond-mat.stat-mech}, year = {2026}
}

@article{Ising,
 author = {Ising, E.},
 title = {{Beitrag zur Theorie des Ferromagnetismus}},
 journal = {Z. Phys.}, volume = {31}, pages = {253--258}, year = {1925},
 doi = {10.1007/BF02980577}
}

@article{Peierls,
 author = {Peierls, R.},
 title = {On {Ising}'s model of ferromagnetism},
 journal = {Math. Proc. Cambridge Philos. Soc.}, volume = {32}, pages = {477--481}, year = {1936},
 doi = {10.1017/S0305004100019174}
}

@article{KramersWannier,
 author = {Kramers, H. A. and Wannier, G. H.},
 title = {Statistics of the two-dimensional ferromagnet. {Part I}},
 journal = {Phys. Rev.}, volume = {60}, pages = {252--262}, year = {1941},
 doi = {10.1103/PhysRev.60.252}
}

@article{Kaufman,
 author = {Kaufman, B.},
 title = {Crystal statistics. {II. Partition} function evaluated by spinor analysis},
 journal = {Phys. Rev.}, volume = {76}, pages = {1232--1243}, year = {1949},
 doi = {10.1103/PhysRev.76.1232}
}

@article{KacWard,
 author = {Kac, M. and Ward, J. C.},
 title = {A combinatorial solution of the two-dimensional {Ising} model},
 journal = {Phys. Rev.}, volume = {88}, pages = {1332--1337}, year = {1952},
 doi = {10.1103/PhysRev.88.1332}
}

@article{YangMagnetization,
 author = {Yang, C. N.},
 title = {The spontaneous magnetization of a two-dimensional {Ising} model},
 journal = {Phys. Rev.}, volume = {85}, pages = {808--816}, year = {1952},
 doi = {10.1103/PhysRev.85.808}
}

@article{Wegner,
 author = {Wegner, F. J.},
 title = {Duality in generalized {Ising} models and phase transitions without local order parameters},
 journal = {J. Math. Phys.}, volume = {12}, pages = {2259--2272}, year = {1971},
 doi = {10.1063/1.1665530}
}

@article{McCoyMaillard,
 author = {McCoy, B. M. and Maillard, J.-M.},
 title = {The importance of the {Ising} model},
 journal = {Prog. Theor. Phys.}, volume = {127}, pages = {791--817}, year = {2012},
 doi = {10.1143/PTP.127.791}, eprint = {1203.1456}, archiveprefix = {arXiv}
}

@incollection{DuminilCopinICM,
 author = {Duminil-Copin, H.},
 title = {100 years of the (critical) {Ising} model on the hypercubic lattice},
 booktitle = {Proceedings of the International Congress of Mathematicians 2022},
 volume = {1}, publisher = {EMS Press}, pages = {164--210}, year = {2023},
 doi = {10.4171/ICM2022/204}, eprint = {2208.00864}, archiveprefix = {arXiv}
}

@article{Viswanathan,
 author = {Viswanathan, G. M. and Portillo, M. A. G. and Raposo, E. P. and da Luz, M. G. E.},
 title = {What does it take to solve the {3D Ising} model? {Minimal} necessary conditions for a valid solution},
 journal = {Entropy}, volume = {24}, pages = {1665}, year = {2022},
 doi = {10.3390/e24111665}, eprint = {2205.12357}, archiveprefix = {arXiv}
}

@article{SykesGaunt,
 author = {Sykes, M. F. and Essam, J. W. and Gaunt, D. S.},
 title = {Derivation of low-temperature expansions for the {Ising} model of a ferromagnet and an antiferromagnet},
 journal = {J. Math. Phys.}, volume = {6}, pages = {283--298}, year = {1965},
 doi = {10.1063/1.1704279}
}

@article{SykesHT,
 author = {Sykes, M. F. and Gaunt, D. S. and Roberts, P. D. and Wyles, J. A.},
 title = {High temperature series for the susceptibility of the {Ising} model. {II. Three} dimensional lattices},
 journal = {J. Phys. A}, volume = {5}, pages = {640--652}, year = {1972},
 doi = {10.1088/0305-4470/5/5/005}
}

@article{SykesLT,
 author = {Sykes, M. F. and Gaunt, D. S. and Essam, J. W. and Elliott, C. J.},
 title = {Derivation of low-temperature expansions for {Ising} model. {VI. Three}-dimensional lattices-temperature grouping},
 journal = {J. Phys. A}, volume = {6}, pages = {1507--1516}, year = {1973},
 doi = {10.1088/0305-4470/6/10/009}
}

@article{GuttmannEnting,
 author = {Guttmann, A. J. and Enting, I. G.},
 title = {Series studies of the {Potts} model. {I. The} simple cubic {Ising} model},
 journal = {J. Phys. A}, volume = {26}, pages = {807--821}, year = {1993},
 doi = {10.1088/0305-4470/26/4/010}, eprint = {hep-lat/9212032}, archiveprefix = {arXiv}
}

@article{ButeraPerniciSuscept,
 author = {Butera, P. and Pernici, M.},
 title = {High-temperature expansions of the higher susceptibilities for the {Ising} model in general dimension $d$},
 journal = {Phys. Rev. E}, volume = {86}, pages = {011139}, year = {2012},
 doi = {10.1103/PhysRevE.86.011139}
}

@article{Griffiths1967a,
 author = {Griffiths, R. B.},
 title = {Correlations in {Ising} ferromagnets. {I}},
 journal = {J. Math. Phys.}, volume = {8}, pages = {478--483}, year = {1967},
 doi = {10.1063/1.1705219}
}

@article{Griffiths1967b,
 author = {Griffiths, R. B.},
 title = {Correlations in {Ising} ferromagnets. {II. External} magnetic fields},
 journal = {J. Math. Phys.}, volume = {8}, pages = {484--489}, year = {1967},
 doi = {10.1063/1.1705220}
}

@article{KellySherman,
 author = {Kelly, D. G. and Sherman, S.},
 title = {General {Griffiths}' inequalities on correlations in {Ising} ferromagnets},
 journal = {J. Math. Phys.}, volume = {9}, pages = {466--484}, year = {1968},
 doi = {10.1063/1.1664600}
}

@article{Fisher1967,
 author = {Fisher, M. E.},
 title = {Critical temperatures of anisotropic {Ising} lattices. {II. General} upper bounds},
 journal = {Phys. Rev.}, volume = {162}, pages = {480--485}, year = {1967},
 doi = {10.1103/PhysRev.162.480}
}

@article{FroehlichSimonSpencer,
 author = {Fr{\"o}hlich, J. and Simon, B. and Spencer, T.},
 title = {Infrared bounds, phase transitions and continuous symmetry breaking},
 journal = {Commun. Math. Phys.}, volume = {50}, pages = {79--95}, year = {1976},
 doi = {10.1007/BF01608557}
}

@article{Qiu2026,
 author = {Qiu, Z.},
 title = {Upper and lower bounds for the critical point of the three-dimensional {Ising} model},
 eprint = {2611.31872}, archiveprefix = {arXiv}, primaryclass = {cond-mat.stat-mech}, year = {2026}
}

@article{ElShowk,
 author = {El-Showk, S. and Paulos, M. F. and Poland, D. and Rychkov, S. and Simmons-Duffin, D. and Vichi, A.},
 title = {Solving the {3D Ising} model with the conformal bootstrap},
 journal = {Phys. Rev. D}, volume = {86}, pages = {025022}, year = {2012},
 doi = {10.1103/PhysRevD.86.025022}, eprint = {1203.6064}, archiveprefix = {arXiv}
}

@article{Kos,
 author = {Kos, F. and Poland, D. and Simmons-Duffin, D. and Vichi, A.},
 title = {Precision islands in the {Ising} and {$O(N)$} models},
 journal = {JHEP}, volume = {08}, pages = {036}, year = {2016},
 doi = {10.1007/JHEP08(2016)036}, eprint = {1603.04436}, archiveprefix = {arXiv}
}

@article{StanleyDF,
 author = {Stanley, R. P.},
 title = {Differentiably finite power series},
 journal = {Eur. J. Combin.}, volume = {1}, pages = {175--188}, year = {1980},
 doi = {10.1016/S0195-6698(80)80051-5}
}

@article{KoteckyPreiss,
 author = {Koteck{\'y}, R. and Preiss, D.},
 title = {Cluster expansion for abstract polymer models},
 journal = {Commun. Math. Phys.}, volume = {103}, pages = {491--498}, year = {1986},
 doi = {10.1007/BF01211762}
}

@article{Ott,
 author = {Ott, S.},
 title = {Weak mixing and analyticity of the pressure in the {Ising} model},
 journal = {Commun. Math. Phys.}, volume = {377}, pages = {675--696}, year = {2020},
 doi = {10.1007/s00220-019-03606-1}, eprint = {1905.12928}, archiveprefix = {arXiv}
}

@article{GuttmannEnting96,
 author = {Guttmann, A. J. and Enting, I. G.},
 title = {Solvability of some statistical mechanical systems},
 journal = {Phys. Rev. Lett.}, volume = {76}, pages = {344--347}, year = {1996},
 doi = {10.1103/PhysRevLett.76.344}
}

@article{BhanotCreutzLacki,
 author = {Bhanot, G. and Creutz, M. and Lacki, J.},
 title = {Low temperature expansion for the {Ising} model},
 journal = {Phys. Rev. Lett.}, volume = {69}, pages = {1841--1844}, year = {1992},
 doi = {10.1103/PhysRevLett.69.1841}
}

@article{KatsuraYazakiTakaishi,
 author = {Katsura, S. and Yazaki, N. and Takaishi, M.},
 title = {The high temperature -- low field expansion of the {Ising} model from the low temperature -- high field expansion},
 journal = {Can. J. Phys.}, volume = {55}, pages = {1648--1653}, year = {1977},
 doi = {10.1139/p77-210}
}

@article{Kasteleyn,
 author = {Kasteleyn, P. W.},
 title = {Dimer statistics and phase transitions},
 journal = {J. Math. Phys.}, volume = {4}, pages = {287--293}, year = {1963},
 doi = {10.1063/1.1703953}
}

@article{FisherDimer,
 author = {Fisher, M. E.},
 title = {On the dimer solution of planar {Ising} models},
 journal = {J. Math. Phys.}, volume = {7}, pages = {1776--1781}, year = {1966},
 doi = {10.1063/1.1704825}
}

@article{ReggeZecchina,
 author = {Regge, T. and Zecchina, R.},
 title = {Combinatorial and topological approach to the {3D Ising} model},
 journal = {J. Phys. A}, volume = {33}, pages = {741--761}, year = {2000},
 doi = {10.1088/0305-4470/33/4/308}, eprint = {cond-mat/9909168}, archiveprefix = {arXiv}
}

@article{LoeblZdeborova,
 author = {Loebl, M. and Zdeborov{\'a}, L.},
 title = {The {3D} dimer and {Ising} problems revisited},
 journal = {Eur. J. Combin.}, volume = {29}, pages = {966--978}, year = {2008},
 doi = {10.1016/j.ejc.2007.11.013}, eprint = {cond-mat/0505384}, archiveprefix = {arXiv}
}

@article{LayerTensor,
 author = {Nishino, T. and Okunishi, K. and Hieida, Y. and Maeshima, N. and Akutsu, Y.},
 title = {Self-consistent tensor product variational approximation for {3D} classical models},
 journal = {Nucl. Phys. B}, volume = {575}, pages = {504--512}, year = {2000},
 doi = {10.1016/S0550-3213(00)00133-4}, eprint = {cond-mat/0001083}, archiveprefix = {arXiv}
}

@article{LYApplications,
 author = {Fr{\"o}hlich, J. and Rodriguez, P.-F.},
 title = {Some applications of the {Lee--Yang} theorem},
 journal = {J. Math. Phys.}, volume = {53}, pages = {095218}, year = {2012},
 doi = {10.1063/1.4749391}, eprint = {1205.6643}, archiveprefix = {arXiv}
}

@article{Isakov1984,
 author = {Isakov, S. N.},
 title = {Nonanalytic features of the first order phase transition in the {Ising} model},
 journal = {Commun. Math. Phys.}, volume = {95}, pages = {427--443}, year = {1984},
 doi = {10.1007/BF01210832}
}

@article{FriedliPfister2004,
 author = {Friedli, S. and Pfister, C.-E.},
 title = {On the singularity of the free energy at a first order phase transition},
 journal = {Commun. Math. Phys.}, volume = {245}, pages = {69--103}, year = {2004},
 doi = {10.1007/s00220-003-1003-5}, eprint = {cond-mat/0212015}, archiveprefix = {arXiv}
}

@book{Barvinok,
 author = {Barvinok, A.},
 title = {Combinatorics and Complexity of Partition Functions},
 series = {Algorithms and Combinatorics}, volume = {30},
 publisher = {Springer}, address = {Cham}, year = {2016},
 doi = {10.1007/978-3-319-51829-9}
}

@article{LYTensor,
 author = {Garc{\'i}a-Saez, A. and Wei, T.-C.},
 title = {Density of {Yang--Lee} zeros in the thermodynamic limit from tensor network methods},
 journal = {Phys. Rev. B}, volume = {92}, pages = {125132}, year = {2015},
 doi = {10.1103/PhysRevB.92.125132}, eprint = {1508.07751}, archiveprefix = {arXiv}
}

@article{LYRatio,
 author = {Wada, T. and Kitazawa, M. and Kanaya, K.},
 title = {{Lee--Yang}-zero ratio method in three-dimensional {Ising} model},
 journal = {J. Phys. Soc. Jpn.}, volume = {95}, pages = {024002}, year = {2026},
 doi = {10.7566/JPSJ.95.024002}, eprint = {2508.20422}, archiveprefix = {arXiv}
}

@article{DuminilCopinTassionCorrection,
 author = {Duminil-Copin, H. and Tassion, V.},
 title = {Correction to: A new proof of the sharpness of the phase transition for {Bernoulli} percolation and the {Ising} model},
 journal = {Commun. Math. Phys.}, volume = {359}, pages = {821--822}, year = {2018},
 doi = {10.1007/s00220-018-3118-8}
}

@article{DombSykes1957,
 author = {Domb, C. and Sykes, M. F.},
 title = {On the susceptibility of a ferromagnetic above the {Curie} point},
 journal = {Proc. Roy. Soc. Lond. A}, volume = {240}, pages = {214--228}, year = {1957},
 doi = {10.1098/rspa.1957.0078}
}

@article{WilsonFisher,
 author = {Wilson, K. G. and Fisher, M. E.},
 title = {Critical exponents in 3.99 dimensions},
 journal = {Phys. Rev. Lett.}, volume = {28}, pages = {240--243}, year = {1972},
 doi = {10.1103/PhysRevLett.28.240}
}

@article{Cimasoni2010,
 author = {Cimasoni, D.},
 title = {A generalized {Kac--Ward} formula},
 journal = {J. Stat. Mech.}, number = {07}, pages = {P07023}, year = {2010},
 doi = {10.1088/1742-5468/2010/07/P07023}, eprint = {1004.3158}, archiveprefix = {arXiv}
}

@article{HurstGreen,
 author = {Hurst, C. A. and Green, H. S.},
 title = {New solution of the {Ising} problem for a rectangular lattice},
 journal = {J. Chem. Phys.}, volume = {33}, pages = {1059--1062}, year = {1960},
 doi = {10.1063/1.1731333}
}

@article{Kasteleyn1961,
 author = {Kasteleyn, P. W.},
 title = {The statistics of dimers on a lattice},
 journal = {Physica}, volume = {27}, pages = {1209--1225}, year = {1961},
 doi = {10.1016/0031-8914(61)90063-5}
}

@article{EntingOitmaa,
 author = {Enting, I. G. and Oitmaa, J.},
 title = {High-field expansions for the anisotropic {Ising} model},
 journal = {J. Phys. A}, volume = {10}, pages = {1151--1166}, year = {1977},
 doi = {10.1088/0305-4470/10/7/013}
}

@article{Zenine2006,
 author = {Zenine, N. and Boukraa, S. and Hassani, S. and Maillard, J.-M.},
 title = {Beyond series expansions: mathematical structures for the susceptibility of the square lattice {Ising} model},
 journal = {J. Phys. Conf. Ser.}, volume = {42}, pages = {281--299}, year = {2006},
 doi = {10.1088/1742-6596/42/1/025}, eprint = {hep-th/0509187}, archiveprefix = {arXiv}
}

@article{Boukraa2014,
 author = {Boukraa, S. and Hassani, S. and Maillard, J.-M.},
 title = {The {Ising} model and special geometries},
 journal = {J. Phys. A}, volume = {47}, pages = {225204}, year = {2014},
 doi = {10.1088/1751-8113/47/22/225204}, eprint = {1402.6291}, archiveprefix = {arXiv}
}

@article{BarnsleyBessisMoussa,
 author = {Barnsley, M. and Bessis, D. and Moussa, P.},
 title = {The {Diophantine} moment problem and the analytic structure in the activity of the ferromagnetic {Ising} model},
 journal = {J. Math. Phys.}, volume = {20}, pages = {535--546}, year = {1979},
 doi = {10.1063/1.524121}
}

@article{KYLY,
 author = {Kortman, P. J. and Griffiths, R. B.},
 title = {Density of zeros on the {Lee--Yang} circle for two {Ising} ferromagnets},
 journal = {Phys. Rev. Lett.}, volume = {27}, pages = {1439--1442}, year = {1971},
 doi = {10.1103/PhysRevLett.27.1439}
}

@article{CumulantsLY,
 author = {Deger, A. and Brange, F. and Flindt, C.},
 title = {{Lee--Yang} theory, high cumulants, and large-deviation statistics of the magnetization in the {Ising} model},
 journal = {Phys. Rev. B}, volume = {102}, pages = {174418}, year = {2020},
 doi = {10.1103/PhysRevB.102.174418}, eprint = {2006.15125}, archiveprefix = {arXiv}
}

@article{EulerContinuedFractions,
 author = {Euler, L.},
 title = {De fractionibus continuis observationes},
 journal = {Comment. Acad. Sci. Petrop.}, volume = {11}, pages = {32--81}, year = {1750},
 report = {(English translation by A.~Aycock)},
 eprint = {1808.07006}, archiveprefix = {arXiv}
}

@inproceedings{Lean4,
 author = {de Moura, Leonardo and Ullrich, Sebastian},
 title = {The {Lean}~4 Theorem Prover and Programming Language},
 booktitle = {Automated Deduction -- {CADE} 28}, series = {Lecture Notes in Computer Science},
 volume = {12699}, publisher = {Springer}, pages = {625--635}, year = {2021},
 doi = {10.1007/978-3-030-79876-5_37}
}

@inproceedings{Mathlib,
 author = {{The mathlib Community}},
 title = {The {Lean} Mathematical Library},
 booktitle = {Proceedings of the 9th {ACM SIGPLAN} International Conference on Certified Programs and Proofs},
 publisher = {ACM}, pages = {367--381}, year = {2020},
 doi = {10.1145/3372885.3373824}
}

@article{zhu2026maximizingalgebraicconnectivity2n2,
 author = {Zhu, Zeru and Li, Jinzheng and Ren, Yuanjie and Liu, Ji},
 title = {Maximizing Algebraic Connectivity with $2(n-2)$ Edges: The Large Vertex Number Case},
 eprint = {2608.07360}, archiveprefix = {arXiv}, primaryclass = {math.CO}, year = {2026}
}
\end{document}